%% file: main.tex
\pdfoutput=1
\documentclass[acmsmall,nonacm]{acmart}

\input{preamble}

\makeatletter
\AtBeginDocument{%
  \let\ACM@origsection\section
  \let\arxiv@writetocindents\@writetocindents
  \let\@writetocindents\relax
  \AddToHook{enddocument/afterlastpage}{\arxiv@writetocindents}}
\makeatother

\begin{document}

\input{metadata-arxiv}
\input{sections/abstract}

\maketitle

\input{sections/introduction-v2}

\input{sections/preliminaries}
\input{sections/conditional-recoupling}

\input{sections/separator-inequalities}
\input{sections/staged-evaluation}

\input{sections/acyclic-equal}
\input{sections/endpoint-paths}

\input{sections/conclusion}

\bibliographystyle{ACM-Reference-Format}
\bibliography{acyclic-query-certificates}

\newpage
\appendix
\input{sections/related-work}
\input{sections/appendix-entropic}

\input{sections/appendix-acyclic-tightness}
\input{sections/appendix-circuits}

\end{document}

%% file: preamble.tex
\usepackage{microtype}
\usepackage{tikz}
\usepackage{placeins}
\usepackage{array}
\usepackage{colortbl}
\usepackage{eucal}
\usetikzlibrary{arrows.meta,backgrounds,calc,decorations.pathreplacing,fit,
  positioning}
\usepackage{pgfplots}
\pgfplotsset{compat=1.18}
\usepgfplotslibrary{groupplots,fillbetween}

\definecolor{FigInk}{HTML}{344054}
\definecolor{FigLine}{HTML}{667085}
\definecolor{FigGrayFill}{HTML}{F2F4F7}
\definecolor{FigBlue}{HTML}{2F6B9A}
\definecolor{FigBlueFill}{HTML}{E7F0F7}
\definecolor{FigGreen}{HTML}{2E7D5B}
\definecolor{FigGreenFill}{HTML}{E4F3EC}
\definecolor{FigGold}{HTML}{A66B00}
\definecolor{FigGoldFill}{HTML}{FFF0C2}
\colorlet{FigPaper}{white}

\colorlet{PlanA}{FigBlue}
\colorlet{PlanB}{FigGold}
\colorlet{PlanC}{FigGreen}
\definecolor{CutInk}{HTML}{4F46E5}
\newcommand{\partD}{D}
\definecolor{CutRed}{HTML}{DC2626}
\definecolor{HubInk}{HTML}{334155}
\definecolor{NoteMuted}{HTML}{64748B}
\newcommand*{\cterm}[1]{#1}

\definecolor{InkBlue}{HTML}{2563EB}
\definecolor{InkGreen}{HTML}{059669}
\definecolor{InkAmber}{HTML}{D97706}

\makeatletter
\appto\@secfont{\MakeUppercase}
\renewcommand*{\@parfont}{\bfseries\upshape}

\NewCommandCopy{\paper@normalfont}{\normalfont}
\newif\ifpaper@statement
\DeclareRobustCommand{\normalfont}{%
  \paper@normalfont\ifpaper@statement\itshape\fi}
\AddToHook{env/theorem/begin}{\paper@statementtrue}
\AddToHook{env/conjecture/begin}{\paper@statementtrue}
\AddToHook{env/proposition/begin}{\paper@statementtrue}
\AddToHook{env/lemma/begin}{\paper@statementtrue}
\AddToHook{env/corollary/begin}{\paper@statementtrue}
\pretocmd{\@outputpage}{\paper@statementfalse}{}{}
\renewcommand*{\@acmplainindent}{\z@}
\let\@acmdefinitionindent\@acmplainindent
\renewcommand*{\@acmplainheadfont}{\paper@normalfont\bfseries}
\let\@acmdefinitionheadfont\@acmplainheadfont
\let\@acmplainnotefont\paper@normalfont
\let\@acmdefinitionnotefont\paper@normalfont
\makeatother
\newcommand*{\stepskip}{\par\addvspace{\smallskipamount}}

\usepackage[appendix=append,bibliography=common]{apxproof}

\renewcommand{\appendixprelim}{\let\appendix\relax}
\makeatletter
\AtEndPreamble{%
  \theoremstyle{acmplain}%
  \newtheoremrep{theorem}{Theorem}[section]%
  \newtheoremrep{lemma}[theorem]{Lemma}%
  \newtheoremrep{proposition}[theorem]{Proposition}%
  \newtheoremrep{corollary}[theorem]{Corollary}%
  \AddToHook{env/corollaryrep/begin}{\paper@statementtrue}%
  \AddToHook{env/axp@corollaryrp/begin}{\paper@statementtrue}%
  \AddToHook{env/propositionrep/begin}{\paper@statementtrue}%
  \AddToHook{env/axp@propositionrp/begin}{\paper@statementtrue}%
  \AddToHook{env/theoremrep/begin}{\paper@statementtrue}%
  \AddToHook{env/axp@theoremrp/begin}{\paper@statementtrue}%
  \AddToHook{env/lemmarep/begin}{\paper@statementtrue}%
  \AddToHook{env/axp@lemmarp/begin}{\paper@statementtrue}%
}
\makeatother

\tikzset{
  figBox/.style={
    draw=FigLine,
    fill=FigGrayFill,
    rounded corners=2pt,
    inner xsep=5pt,
    inner ysep=3pt,
    minimum height=6.5mm,
    font=\scriptsize,
    text=FigInk,
    line width=.75pt,
    align=center
  },
  figEdge/.style={
    draw=FigLine,
    line width=.75pt,
    line cap=round,
    line join=round
  },
  figFlow/.style={
    -{Stealth[length=1.9mm,width=1.5mm]},
    draw=FigLine,
    line width=.9pt,
    line cap=round,
    line join=round
  },
  figTitle/.style={font=\footnotesize,text=FigInk},
  figNote/.style={font=\scriptsize,text=NoteMuted},
  pview/.style={draw=#1, fill=#1!7, rounded corners=2.5pt, line width=.8pt,
    inner xsep=3pt, inner ysep=2pt, font=\footnotesize, text=FigInk},
  pbag/.style={draw=#1, fill=#1!7, rounded corners=2pt, line width=.6pt,
    inner xsep=3pt, inner ysep=2.2pt, font=\scriptsize, text=FigInk},
  pinput/.style={draw=NoteMuted!45, fill=FigPaper, rounded corners=2pt,
    line width=.5pt, inner xsep=3pt, inner ysep=2.2pt, font=\scriptsize,
    text=FigInk},
  pord/.style={circle, draw=#1, fill=FigPaper, text=#1, line width=.5pt,
    inner sep=0pt, minimum size=7.5pt,
    font=\sffamily\bfseries\fontsize{5pt}{5pt}\selectfont},
  prel/.style={font=\scriptsize, text=NoteMuted},
  ptree/.style={line width=.6pt, draw=FigInk!40},
  ptitle/.style={fill=#1, text=white, rounded corners=2pt, inner xsep=4pt,
    inner ysep=2pt, font=\sffamily\scriptsize},
  qout/.style={circle, fill=#1, text=white, minimum size=14pt, inner sep=0pt,
    font=\footnotesize},
  qvar/.style={circle, draw=#1, fill=FigPaper, text=FigInk, line width=.8pt,
    minimum size=14pt, inner sep=0pt, font=\footnotesize},
  qhub/.style={circle, fill=HubInk, text=white, minimum size=14pt,
    inner sep=0pt, font=\footnotesize},
  qedge/.style={line width=1.2pt, draw=#1!55},
  mt/.style={rounded corners=1.2pt, minimum size=8pt, inner sep=0pt,
    font=\sffamily\bfseries\fontsize{5pt}{5.5pt}\selectfont},
  mt b/.style={mt, fill=#1!30, draw=#1, line width=.5pt, text=#1!60!black},
  mt h/.style={mt, fill=FigPaper, draw=#1, line width=1.1pt, text=#1},
  mt n/.style={mt, fill=FigPaper, draw=NoteMuted!40, line width=.4pt,
    text=NoteMuted!60},
  mt a/.style={rounded corners=.5pt, minimum size=4pt, inner sep=0pt,
    fill=NoteMuted!30, draw=none},
  mt edge/.style={line width=.5pt, draw=FigInk!28},
  mt moved/.style={fill=#1!7, draw=#1!35, line width=.5pt,
    rounded corners=2.5pt},
  partbox/.style={draw=NoteMuted!40, fill=FigPaper, rounded corners=3pt,
    line width=.5pt},
  figLabel/.style={
    font=\scriptsize,
    text=FigInk,
    fill=FigPaper,
    inner sep=1pt
  }
}

\newcommand{\N}{\mathsf{N}}
\newcommand{\OUT}{\mathsf{OUT}}

\newcommand{\Edges}{\mathcal{E}}
\newcommand{\Attrs}{\mathsf{X}}
\newcommand{\OutputVars}{\mathsf{F}}
\newcommand{\Unif}{\mathrm{Unif}}

\newcommand{\supp}{\operatorname{supp}}
\newcommand{\defeq}{\mathrel{:=}}
\newcommand{\bigjoin}{\mathop{\Join}\nolimits}
\newcommand{\Peq}{P^{=}}
\newcommand{\outvar}[1]{\underline{#1}}
\NewDocumentCommand{\recoup}{m e{_^}}{%
  \vphantom{\tilde{#1}\IfValueT{#2}{_{#2}}\IfValueT{#3}{^{#3}}}%
  \smash{\widetilde{#1}\IfValueT{#2}{_{#2}}\IfValueT{#3}{^{#3}}}}

%% file: metadata-arxiv.tex
\title{Output-sensitive Entropic Inequalities and Algorithms}

\author{Hangdong Zhao}
\affiliation{%
  \institution{Gray Systems Lab, Microsoft}
  \city{Redmond}
  \state{Washington}
  \country{USA}
}
\email{hangdongzhao@microsoft.com}

\author{Shaleen Deep}
\affiliation{%
  \institution{Gray Systems Lab, Microsoft}
  \city{Madison}
  \state{Wisconsin}
  \country{USA}
}
\email{shaleen.deep@microsoft.com}

\author{Simon Frisk}
\affiliation{%
  \institution{University of Wisconsin--Madison}
  \city{Madison}
  \state{Wisconsin}
  \country{USA}
}
\email{simon.frisk@wisc.edu}

\author{Paraschos Koutris}
\affiliation{%
  \institution{University of Wisconsin--Madison}
  \city{Madison}
  \state{Wisconsin}
  \country{USA}
}
\email{paris@cs.wisc.edu}


\ccsdesc[500]{Theory of computation~Database query processing and optimization (theory)}
\ccsdesc[300]{Mathematics of computing~Information theory}

%% file: sections/abstract.tex
\begin{abstract}

Entropic inequalities are a standard tool for bounding the worst-case size of
join results and the intermediate results of query execution. For
queries with projections, the output size \(\OUT\) adds an output
inequality: the output variables carry at most \(\log\OUT\) bits. However, existing entropic frameworks cannot fully exploit the constraint to obtain output-sensitive evaluation algorithms.

In this paper, we introduce \emph{recoupling}, which uses the structure of the join query and given a fixing of the join variables (the separators), makes the two sides of a separation conditionally independent given their shared variables. Combined with tree decompositions, recoupling yields the \emph{cut inequalities}, which are simple linear constraints that hold for every conjunctive query. By choosing the set of variables and tree decomposition(s) carefully, we obtain a hierarchy of recouplings that give increasingly tight bounds on the output size. We show that cut inequalities give tight bounds for acyclic queries when the input relations have equal cardinalities. More generally, applying the output bound to every way of re-pairing the input tuples determines the exponent of the tightest worst-case bound. We organize the inequalities into a strict hierarchy of five levels, and show that even the strongest level defined by Shannon inequalities can overestimate the worst case, even for an acyclic query.

Guided by the cut inequalities, we present a novel algorithm for evaluation of acyclic queries where the input can have unequal relation sizes. Our algorithm recovers the output-optimal bounds for acyclic queries with equal relation input sizes up to polylogarithmic factors, and is able to obtain provable improvements for queries (such as the four-cycle query with diagonal variables as the output) over the state-of-the-art.
\end{abstract}

%% file: sections/introduction-v2.tex
\section{Introduction}
\label{sec:introduction}

A conjunctive query with projections returns only its \emph{output
variables} \(\OutputVars\), so its full join \(J\) can be far larger than its \(\OUT\)
answers. For faster evaluation of queries where \(\OUT\) is small, \emph{output-sensitive} algorithms are desirable; their cost depends on how large the intermediate results of an evaluation can be, as a function of the input sizes and of \(\OUT\).
A standard way to measure this work is through \emph{disjunctive
rules}~\cite{AboKhamisNgoSuciu2017}: a rule lists several \emph{heads},
each a set of variables, and a \emph{model} stores one table per head so
that every witness (tuple) of \(J\) has its projection in at least one table.
The largest table of the smallest model is the cost of the best
evaluation that materializes these heads.

\emph{Entropic bounds} are a standard tool to bound the size of a model. They take a
distribution \(P\) supported on \(J\) and bound its entropy function
\(h_P\) by linear inequalities that hold for every such \(P\): each input
relation \(R_e\), over the variables \(e\), gives \(h_P(e)\le\log|R_e|\).
When only input sizes are constrained, the bound obtained by maximizing
over all entropy functions determines the worst-case model size up to
lower-order terms~\cite[Thm.~1.5]{AboKhamisNgoSuciu2017}. Replacing
entropy functions by polymatroids, which satisfy only the Shannon
inequalities, gives a computable upper bound. However, under
projections, the output size adds an \emph{output inequality}
\(h_P(\OutputVars)\le\log\OUT\), which existing frameworks cannot directly exploit since no relation guards it. Output-sensitive algorithms for acyclic
queries are known~\cite{DeepZhaoFanKoutris2024,Hu2025, Yannakakis1981}, and when all
relations have the same size \(\N\), the optimal running time is
\(\widetilde O(\N\cdot\OUT^{1-1/\ell})+O(\OUT)\)\footnote{The \(\widetilde O\) notation hides multiplicative \(\mathrm{polylog}\,\N\) factors.}, where \(\ell\) depends
on how many atoms are needed to cover the
output variables~\cite{Hu2025}. Beyond this setting,
with unequal sizes or cyclic bodies, we lack a framework that tells us
what the right bound is. This paper asks:
\begin{center}
\fbox{\begin{tabular}{@{\enspace}c@{\enspace}}
  Which entropic inequalities must an entropic bound use\\
  to capture the worst case of conjunctive queries with projections?
\end{tabular}}
\end{center}

Consider the two-path query: $\varphi(x,z)\;:\!-\;R(x,y)\wedge S(y,z)$. Pick the uniform distribution \(P\) on the triples \((x,y,z)\) with \(x\in[q]\), \(y\in[n]\), and let us set \(z=x\). Each atom sees \(qn\) input pairs, and \(P\) shows only \(q\) answers since $x$ and $z$ are perfectly correlated, so it satisfies the input and output inequalities with \(\N=qn\) and \(\OUT=q\). Yet every instance on which \(P\) is supported contains \([q]\times[n]\) in \(R\) and \([n]\times[q]\) in \(S\), and therefore has all \(q^2\) answers. The distribution correlates \(x\) and \(z\) through the join variable \(y\), which no join instance can enforce. Thus, we need stronger inequalities that take the join structure into account and go beyond the input and the output sizes.

\subsection{Our contribution}

Our first main contribution is a new framework to construct entropic inequalities that capture the join structure of a query and the output size. We introduce \emph{recoupling}, which redraws a distribution \(P\) on the full join so that, once the shared join variables are fixed, the variables on each side become independent. It keeps the marginal on every atom, so the recoupled distribution is still supported on the full join. %
Continuing the example, recoupling \(P\) along the bags \(\{x,y\}\) and
\(\{y,z\}\) keeps the marginals on \(R\) and \(S\) but redraws \(z\)
independently of \(x\) given \(y\). The recoupled distribution therefore
still lies in the join, so its output entropy is at most \(\log\OUT\). By
the chain rule, it is also at least \(h_P(x)+h_P(z\mid y)\), so every \(P\)
supported on the join satisfies
\[
  h_P(x)+h_P(z\mid y)\ \le\ \log\OUT ,
\]
which rules out the distribution above whenever \(\OUT<q^2\). By using recouplings along the tree decompositions of a query, we obtain a hierarchy of \emph{cut inequalities}. As the level in the hierarchy increases, the inequalities become stronger and use recouplings along more variables and tree decompositions. We show that the hierarchy is strict, and that even for acyclic queries its levels defined by Shannon inequalities are not tight: for an acyclic query with unequal input sizes, the non-Shannon inequality of Zhang and Yeung~\cite{ZhangYeung1998} gives a strictly better bound (App.~\ref{app:acyclic-tightness}). This is in contrast to path queries, where Shannon inequalities suffice (Thm.~\ref{thm:path-evaluation}).
Our bounds on models are also bounds on circuits: by the results of Fan, Koutris, and Zhao~\cite{FanKZ24}, the worst-case model size of the rules that choose one bag from each free-connex tree decomposition determines the size of tropical circuits for the query. Thus our upper bounds yield circuits, and our lower bounds hold for tropical and counting circuits (App.~\ref{app:circuits}).

Our second main contribution is a novel algorithm for acyclic queries that uses the cut inequalities to guide its evaluation. The algorithm builds relations bottom-up along multiple trees at once and partitions them by degree, using cuts whose entropy terms involve only relations already built (i.e., they are guarded). When all input relations have the same size, it evaluates every acyclic query in time \(\widetilde O(\N\cdot\OUT^{1-1/\ell})+O(\OUT)\), recovering prior results~\cite{Hu2025} up to polylogarithmic factors, now derived from the inequalities. For paths of length \(k\) whose endpoints are the outputs, with input relations of unequal sizes, we obtain the optimal exponent of the model size and an algorithm whose running time matches it. We also show that the approach extends beyond acyclic queries: for the four-cycle with two opposite vertices as outputs, we combine our algorithm with \textsf{PANDA}~\cite{AboKhamisNgoSuciu2017}, which makes the query acyclic, and obtain a running time of \(\widetilde O(\N^{3/2}+\N^{4/3}\OUT^{1/3}+\OUT)\), improving on the prior bound of \(\widetilde O(\N^{3/2}+\N^{3/2}\OUT^{1/2}+\OUT)\)~\cite{DeepZhaoFanKoutris2024}.

\noindentparagraph*{Organization.}
Section~\ref{sec:join-results} defines disjunctive rules, entropic bounds,
and query width. Section~\ref{sec:recoupling} introduces atom-equivalent
distributions and recoupling.
Section~\ref{sec:separator-inequalities} derives the cut inequalities and
the hierarchy. Section~\ref{sec:general-acyclic} presents the algorithm,
and Section~\ref{sec:applications} shows
its applications to three cases. Appendix~\ref{app:related-work} contains the related work. The proofs and additional examples are in the appendix with pointers to the relevant section in the main text.

%% file: sections/preliminaries.tex
\section{Joins, Disjunctive Rules, and Entropic Bounds}
\label{sec:join-results}

\subsection{Joins and Disjunctive Rules}

In this paper, we assume all relations and domains are finite, relations use set semantics,
\(\log\) denotes the base-two logarithm, and
\([m]\defeq\{1,\ldots,m\}\). A \emph{natural join} query is written as
\[
  \varphi(x_{\OutputVars})
  \;:\!-\;
  \bigwedge_{e\in\Edges}R_e(x_e),
\]
where \(\Edges\) is the set of labeled hyperedges, one per atom
occurrence. The symbol \(e\) denotes its variable set, \(x_e\) its tuple, \(R_e\) its
relation, and \(\OutputVars\) the output-variable set.
Let \(\Attrs\defeq\bigcup_{e\in\Edges}e\) be the set of all query
variables.
As usual, the query is safe: \(\OutputVars\subseteq\Attrs\).
For a fixed instance \(\mathcal I\defeq(R_e)_{e\in\Edges}\), the
\emph{full join} is \(J\defeq\bigjoin_{e\in\Edges}R_e\), a relation over
\(\Attrs\) whose tuples are the \emph{witnesses}.
For a tuple \(\mathbf t\) over \(\Attrs\) and \(S\subseteq\Attrs\), the
\emph{restriction} \(\mathbf t_S\) is the tuple over \(S\) that agrees
with \(\mathbf t\) on \(S\), and the \emph{projection} of a relation \(R\)
is \(\Pi_SR\defeq\{\mathbf t_S:\mathbf t\in R\}\).
The output of the query is
\(J_{\OutputVars}\defeq\Pi_{\OutputVars}J\).
Let $ \N\defeq\max_{e\in\Edges}|R_e|$ and $\OUT\defeq|J_{\OutputVars}|$.
A \emph{disjunctive rule}~\cite{AboKhamisNgoSuciu2017} over the body of
\(\varphi\) is
\[
  \bigvee_{B\in\mathcal B}T_B(x_B)
  \quad\leftarrow\quad
  \bigwedge_{e\in\Edges}R_e(x_e),
\]
where \(\mathcal B\) is a nonempty finite family of \emph{heads}, each
\(B\subseteq\Attrs\).
A \emph{model} of the rule is a family \((T_B)_{B\in\mathcal B}\) of
relations such that for all tuples $\mathbf t\in J$, there exists $B\in\mathcal B:\ \mathbf t_B\in T_B$.
The \emph{size} of a model is \(\max_{B\in\mathcal B}|T_B|\).
The full projections \(T_B\defeq\Pi_BJ\) are always a model, but a model
can be much smaller, because different witnesses may use different heads.

\subsection{Distributions and Entropy}

Now we turn to probability distributions over finite domains.
For a distribution \(P\) on \(\Attrs\)-tuples, write
\(\supp(P)\defeq\{\mathbf t:P(\mathbf t)>0\}\).
We say that \(P\) is \emph{supported on} a relation \(R\) when
\(\supp(P)\subseteq R\): every tuple outside \(R\) has probability zero,
but a tuple inside \(R\) may also have probability zero.
The distribution has \emph{full support} on \(R\) when \(\supp(P)=R\),
meaning that every tuple in \(R\) has positive probability.
Write \(P_S\) for the \(S\)-marginal and define its entropy by
\[
  h_P(S)
    \defeq
  -\sum_{\mathbf s\in\supp(P_S)}
     P_S(\mathbf s)\log P_S(\mathbf s)
  \qquad(S\subseteq\Attrs).
\]
For an atom \(e\in\Edges\), we call \(P_e\) the \emph{atom marginal} of
\(P\) on \(e\): the distribution of the tuples of \(R_e\) that \(P\) uses.
The set function \(h_P:2^{\Attrs}\to\mathbb R_{\ge0}\) is the
\emph{entropy function} of \(P\). Its joint entropy is \(h_P(\Attrs)\).
When the underlying \(P\) is obvious, we simply write \(h=h_P\), and juxtaposition abbreviates sets
of variables, for example \(h(xy)=h(\{x,y\})\).
For any set function \(g\) on \(\Attrs\) and arbitrary
\(S,T,W\subseteq\Attrs\), which need not be disjoint, write
\[
  g(S\mid T)\defeq g(S\cup T)-g(T),
  \qquad
  I_g(S;T\mid W)\defeq g(S\mid W)+g(T\mid W)-g(S\cup T\mid W).
\]
For \(g=h_P\) these are the conditional entropy \(h_P(S\mid T)\) and the
conditional mutual information \(I_P(S;T\mid W)\defeq I_{h_P}(S;T\mid W)\).
A \emph{polymatroid} is a normalized, monotone, submodular set function, and
every entropy function is a polymatroid~\cite{CoverThomas2006}.
For polymatroids, the \emph{Shannon inequalities} \(g(S\mid T)\ge0\) and
\(I_g(S;T\mid W)\ge0\) hold, and \(g(S\mid T)\) does not increase when
\(T\) grows.
Finally, write
\[
  D_{\mathrm{KL}}(Q\Vert P)
    \defeq
  \sum_{\mathbf t\in\supp(Q)}
    Q(\mathbf t)\log\frac{Q(\mathbf t)}{P(\mathbf t)},
\]
used only when \(\supp(Q)\subseteq\supp(P)\).
We use the standard finite-distribution identities and nonnegativity
results for conditional mutual information and relative entropy
\cite[Secs.~2.3--2.6]{CoverThomas2006}.

\subsection{Entropic Bounds}
\label{sec:entropic-bounds}

A linear inequality \(\sum_{S\subseteq\Attrs}a_S\,h(S)\le b\) is
\emph{valid for \(J\)} if \(h=h_P\) satisfies it for every distribution
\(P\) supported on \(J\).
The marginals of such a \(P\) are supported on \(R_e\) and on
\(J_{\OutputVars}\), and an entropy is at most the logarithm of its support
size, so the \emph{input inequalities} and the \emph{output inequality}
\[
  h(e)\le\log|R_e|\le\log\N\quad(e\in\Edges),
  \qquad
  h(\OutputVars)\le\log|J_{\OutputVars}|\le\log\OUT
\]
are valid for \(J\).
For a family \(\Gamma\) of set functions on \(\Attrs\), the
\emph{entropic bound} of a rule is
\[
  \omega(\mathcal B,\Gamma)
    \defeq
  \sup_{h\in\Gamma}\ \min_{B\in\mathcal B}h(B).
\]
Typically, \(\Gamma\) is the set of polymatroids, or of entropy
functions, that satisfy a chosen list of inequalities valid for \(J\).
Strictly, \(\omega(\mathcal B,\Gamma)\) is a \emph{polymatroid bound} in
the first case and an entropic bound in the second. We use the latter name
for both.

\begin{lemmarep}[Entropic packing bound]
\label{lem:packing}
\normalfont
Let a disjunctive rule have heads \(\mathcal B\) and nonempty full join \(J\).
If \(\Gamma\) contains the entropy function of every distribution supported
on \(J\), then the rule has a model of size at most \(2^{\omega(\mathcal B,\Gamma)}\).
\end{lemmarep}

\begin{appendixproof}
This is the packing argument of
\textsf{PANDA}~\cite[Thm.~1.5(i)]{AboKhamisNgoSuciu2017}, stated there for
entropy functions under degree constraints.
It scans \(J\) and keeps a witness only if all its head projections are
new.
Set \(T_B\defeq\Pi_BW\), where \(W\) is the kept set.
Every rejected witness shares a head projection with a kept witness, so
these relations form a model.
Every head projection is injective on \(W\), hence \(|T_B|=|W|\), and
the uniform distribution on \(W\) has \(h(B)=\log|W|\) for every
\(B\in\mathcal B\).
That distribution is supported on \(J\), so its entropy function lies in
\(\Gamma\), and the argument applies unchanged.
\end{appendixproof}

We call the uniform distribution \(\Unif(W)\) on the packed set \(W\) the
\emph{packing distribution}.
Next, we give an example of the lemma's application to a query with projection, and show that the natural entropic bound obtained is not tight.

\begin{example}[Three-path: output inequalities are not enough]
\label{ex:three-path}
Consider the query
\(\varphi(x,w)\mathrel{:\!-}R_1(x,y)\wedge R_2(y,z)\wedge R_3(z,w)\), with
\(\OutputVars=\{x,w\}\) and \(J\defeq R_1\Join R_2\Join R_3\), and the
disjunctive rule
\[
  T_1(x,y,z)\lor T_2(y,z,w)
  \quad\leftarrow\quad
  R_1(x,y)\wedge R_2(y,z)\wedge R_3(z,w).
\]
\begin{center}
  \input{figures/entropy-three-path}
\end{center}

First, we establish a lower bound. For integers \(1\le q\le n\), let \(R_1\defeq[q]\times[n]\),
\(R_2\defeq[n]\times[q]\), and \(R_3\defeq[q]\times[q]\).
Then \(\N=qn\), \(\OUT=q^2\), and
\(J=[q]\times[n]\times[q]\times[q]\).
Every tuple of \(T_1\) extends to at most \(q\) witnesses, one per value
of \(w\), and every tuple of \(T_2\) to at most \(q\) witnesses, one per
value of \(x\).
A model covers \(J\), so \(q(|T_1|+|T_2|)\ge q^3n\), and every model has
size \(\max\{|T_1|,|T_2|\}\ge q^2n/2=\N\,\OUT^{1/2}/2\).

Lemma~\ref{lem:packing} bounds the model size by
\(2^{\omega(\mathcal B,\Gamma)}\), with
\(\mathcal B=\{\{x,y,z\},\{y,z,w\}\}\).
The natural choice of \(\Gamma\) is the set of entropy functions that
satisfy the input inequalities \(h(xy),h(yz),h(zw)\le\log\N\) and the
output inequality \(h(xw)\le\log\OUT\).
This choice does not give an accurate bound.
Assume \(\OUT^2\le\N\), let \(x\), \(y\), \(z\) be independent and
uniform on sets of sizes \(\OUT\), \(\N/\OUT\), \(\OUT\), and set
\(w\defeq x\).
Its entropy function satisfies
\[
  h(xy)=h(yz)=\log\N,
  \qquad
  h(zw)=\log\OUT^2\le\log\N,
  \qquad
  h(xw)=\log\OUT,
\]
so it meets every input and output inequality.
Yet both heads have \(h(xyz)=h(yzw)=\log(\N\,\OUT)\).
Hence \(\omega(\mathcal B,\Gamma)\ge\log(\N\,\OUT)\): any bound on the
rule derived only from these inequalities certifies no bound better than
\(\N\,\OUT\), a factor \(\OUT^{1/2}\) above the true model size, as we will see later.

\end{example}

\subsection{Tree Decompositions and Query Width}
\label{sec:query-width}

A \emph{tree decomposition} of the body of \(\varphi\) is a finite tree
\(\mathcal T\) whose nodes carry sets of variables \(B\subseteq\Attrs\),
called \emph{bags}. Each atom is contained in a bag, and for each variable
the bags containing it form a connected subtree (the \emph{running
intersection} property). When the atoms themselves can be arranged in
such a tree, it is called a \emph{join tree} and the query is \emph{acyclic}.
For width, we call a decomposition
\emph{free-connex} if some bag contains all the output variables
\(\OutputVars\). This is stronger than requiring that the bags together
with \(\OutputVars\) as an extra bag can be arranged in a join tree.
A decomposition is \emph{nonredundant} if no bag is contained in another.
Let \(\mathfrak T\) be the family of nonredundant free-connex
decompositions of \(\varphi\). For width only the bag sets matter, so
\(\mathfrak T\) is finite.

Choose one bag \(B_{\mathcal T}\) from each \(\mathcal T\in\mathfrak T\).
These bags form the heads \(\mathcal B=\{B_{\mathcal T}:\mathcal T\in\mathfrak T\}\)
of a disjunctive rule over the body of \(\varphi\), called a \emph{width
rule}. For a family \(\Gamma\) of set functions on \(\Attrs\), as in
Sec.~\ref{sec:entropic-bounds}, the \emph{width of the query} relative
to \(\Gamma\) is
the largest entropic bound of any such rule:
\begin{equation}
  \label{eq:query-width}
  W_\Gamma(\varphi)
    \defeq \max_{\mathcal B\text{ a width rule}}\omega(\mathcal B,\Gamma)
    = \sup_{h\in\Gamma}\ \min_{\mathcal T\in\mathfrak T}\
      \max_{B\in\mathcal T} h(B).
\end{equation}
For fixed \(h\), the best choice of heads takes a bag of largest entropy
from each tree. The smallest selected head then has the cost of the
cheapest tree~\cite{AboKhamisNgoSuciu2017}.
In listing width rules it suffices to use the \emph{minimal}
decompositions in \(\mathfrak T\): a decomposition refines another if
each of its bags lies in a bag of the other, and a minimal decomposition
has no proper refinement in \(\mathfrak T\). Refining cannot increase
the largest bag entropy, so the minimum in~\eqref{eq:query-width} is
unchanged.

%% file: figures/entropy-three-path.tex
\begin{tikzpicture}
  \node[qout=FigGreen] (x) at (0,0) {$x$};
  \node[qvar=FigInk] (y) at (1.7,0) {$y$};
  \node[qvar=FigInk] (z) at (3.4,0) {$z$};
  \node[qout=FigGreen] (w) at (5.1,0) {$w$};
  \draw[figEdge] (x) -- (y) node[midway,above,figLabel] {$R_1$};
  \draw[figEdge] (y) -- (z) node[midway,above,figLabel] {$R_2$};
  \draw[figEdge] (z) -- (w) node[midway,above,figLabel] {$R_3$};
  \draw[InkBlue,line width=.9pt]
    (0,.5) -- (0,.65) -- (3.4,.65) -- (3.4,.5);
  \node[font=\scriptsize,text=InkBlue,fill=FigPaper,inner sep=2pt] at (1.7,.65)
    {head $T_1$: $xyz$};
  \draw[InkAmber,line width=.9pt]
    (1.7,-.5) -- (1.7,-.65) -- (5.1,-.65) -- (5.1,-.5);
  \node[font=\scriptsize,text=InkAmber,fill=FigPaper,inner sep=2pt] at (3.4,-.65)
    {head $T_2$: $yzw$};
  \node[font=\scriptsize,text=FigLine,anchor=west] at (5.65,0)
    {filled: outputs};
\end{tikzpicture}

%% file: sections/conditional-recoupling.tex
\section{Atom-Equivalent Distributions and Recoupling}
\label{sec:recoupling}

We obtain strong entropic inequalities that yield tighter bounds on model size.

\subsection{Atom-Equivalent Distributions}
\label{sec:couplings}

\begin{definition}[Atom-equivalent distributions]
\label{def:atom-coupling}
A distribution \(\Peq\) on \(\Attrs\)-tuples is \emph{atom-equivalent} to a
distribution \(P\) on \(\Attrs\)-tuples if \(\Peq_e=P_e\) for every
\(e\in\Edges\).
\end{definition}

We write \(\mathcal M(P)\) for the set of distributions atom-equivalent to
\(P\).
The atoms cannot tell \(\Peq\) from \(P\): each atom has the same
distribution of tuples, not just the same support or entropy.
The next lemma tells us that any distribution atom-equivalent to $P$ constrains
the output, not just $P$ itself.

\begin{lemmarep}[Atom-equivalent distributions stay in the join]
\label{lem:coupling-join}
\normalfont
Let \(P\) be a distribution supported on \(J\), and let
\(\Peq\in\mathcal M(P)\).
Then \(\Peq\) is supported on \(J\), and \(h_{\Peq}(S)\le\log|\Pi_SJ|\) for
every \(S\subseteq\Attrs\).
In particular, \(h_{\Peq}(\OutputVars)\le\log|J_{\OutputVars}|\).
\end{lemmarep}

\begin{appendixproof}
Let \(\mathbf t\in\supp(\Peq)\).
For every atom \(e\), \(P_e(\mathbf t_e)=\Peq_e(\mathbf t_e)>0\), so
\(\mathbf t_e\in\Pi_e\supp(P)\subseteq R_e\).
Hence \(\mathbf t\in J\).
Every tuple in the support of \(\Peq_S\) is then the restriction of a tuple
of \(J\), and an entropy is at most the logarithm of the support size.
\end{appendixproof}

We can now  bound the largest output entropy over
\(\mathcal M(P)\),
\[
  \Phi(P)\defeq\max_{\Peq\in\mathcal M(P)}h_{\Peq}(\OutputVars),
\]
where the maximum exists since \(\mathcal M(P)\) is a compact set of
distributions on a finite set.
By Lemma~\ref{lem:coupling-join}, every \(P\) supported on \(J\) satisfies
\(\Phi(P)\le\log|J_{\OutputVars}|\le\log\OUT\).

We are now ready to state the main result of this subsection. Let
\(\Gamma_{\mathcal M}\), for \(\N\ge2\) and \(\OUT\ge1\), be the set of
entropy functions \(h_P\) of uniform distributions \(P\) on finite sets of
\(\Attrs\)-tuples, where
\[
  h_P(e)\le\log\N\quad(e\in\Edges)
  \qquad\text{and}\qquad
  \Phi(P)\le\log\OUT.
\]

\begin{theoremrep}[Exact output-aware bound]
\label{thm:realizable}
\normalfont
Fix a disjunctive rule with heads \(\mathcal B\), and let \(\N\ge2\) and
\(\OUT\ge1\).
\((i)\) every instance with \(|R_e|\le\N\) for every \(e\in\Edges\) and
\(|J_{\OutputVars}|\le\OUT\) has a model \((T_B)_{B\in\mathcal B}\) with
\[
  \log|T_B|\le\omega(\mathcal B,\Gamma_{\mathcal M})
  \qquad(B\in\mathcal B),
\]
\((ii)\) conversely, for every fixed \(\theta\ge0\) and
\(\OUT=\N^\theta\), there is such an instance on which every model
\((T_B)_{B\in\mathcal B}\) has a head \(B\) with
\[
  \log|T_B|\ge\omega(\mathcal B,\Gamma_{\mathcal M})-o(\log\N)
  \qquad(\N\to\infty).
\]
\end{theoremrep}

\begin{appendixproof}
\((i)\) If \(J=\varnothing\), empty heads is a model.
Otherwise, every uniform \(P\) supported on \(J\) has
\(h_P\in\Gamma_{\mathcal M}\): its atom marginals are supported on the
relations, so \(h_P(e)\le\log|R_e|\le\log\N\), and
\(\Phi(P)\le\log\OUT\) as noted above.
The packing distribution is such a \(P\), so the proof of
Lemma~\ref{lem:packing} applies with \(\Gamma=\Gamma_{\mathcal M}\).
\((ii)\) We turn a distribution into an instance.
Let \(P\) be uniform on \(m\) tuples, and let \(t\) be a multiple of \(m\).
In the new instance, each value is a sequence of \(t\) old values, so each
tuple is a sequence of \(t\) old tuples.
Let \(R_e\) contain every sequence of \(t\) tuples over \(e\) in which each
tuple occurs exactly \(t\) times its probability under \(P_e\).
A sequence of \(t\) tuples over \(\Attrs\) is then a witness exactly when
its empirical distribution, given by the frequencies of its tuples, lies
in \(\mathcal M(P)\); this is why the output constraint must hold for
every atom-equivalent distribution.
Counting sequences with given
frequencies~\cite[Sec.~11.1]{CoverThomas2006} shows that, up to
factors polynomial in \(t\):
\begin{itemize}
  \item each relation \(R_e\) has at most \(2^{t\cdot h_P(e)}\) tuples;
  \item the join has at most \(2^{t\cdot\Phi(P)}\) outputs;
  \item every model has a head with at least \(2^{t\cdot\min_Bh_P(B)}\)
    tuples, since it must cover the sequences with empirical distribution
    \(P\) itself, which are spread evenly over the values of each head.
\end{itemize}
On a logarithmic scale, the instance thus behaves like \(t\) copies of
\(P\).
Finally, fix \(\varepsilon>0\) and, among all \(\nu>0\) and uniform \(P\)
with \(h_P(e)\le\nu\) and \(\Phi(P)\le\theta\cdot\nu\), pick one whose
ratio \(\min_Bh_P(B)/\nu\) is within \(\varepsilon\) of the best; at
\(\nu=\log\N\), the best ratio is
\(\omega(\mathcal B,\Gamma_{\mathcal M})/\log\N\).
The instances built from this \(P\), with \(\log\N=t\cdot\nu+O(\log t)\),
give~\((ii)\) as \(t\to\infty\) and then \(\varepsilon\to0\).
\end{appendixproof}

If \(\OutputVars=\varnothing\) the
theorem recovers the asymptotic tightness of the entropic bound for
disjunctive rules under input-size
constraints~\cite[Thm.~1.5(ii)]{AboKhamisNgoSuciu2017}.

The width \(W_{\Gamma_{\mathcal M}}(\varphi)\) of~\eqref{eq:query-width},
the largest \(\omega(\mathcal B,\Gamma_{\mathcal M})\) over width rules,
also governs circuit size.
By the per-instance arguments of Fan, Koutris, and Zhao~\cite{FanKZ24},
every tropical or counting circuit that evaluates \(\varphi\) on an
instance contains a model of every width rule, and tropical circuits can
be built from such models.
Hence the worst-case size of tropical circuits for \(\varphi\) is
\(\N^{W_{\Gamma_{\mathcal M}}(\varphi)\pm o(1)}\), and
\(W_{\Gamma_{\mathcal M}}(\varphi)\) is a lower bound on the exponent for
counting circuits (App.~\ref{app:circuits}).

Theorem~\ref{thm:realizable} shows that
using all atom-equivalent distributions is sufficient to characterize the size of models.
However, finding the specific atom-equivalent distribution that achieves \(\Phi(P)\) is generally difficult.
We will therefore focus on constructing multiple classes of atom-equivalent distributions that approximate \(\Phi(P)\),
which are sufficient for different classes of queries.

\subsection{Recoupling}
\label{sec:recoupling-sub}

A \emph{tree of variable sets} \(\mathcal T\) is similar to a tree decomposition (Sec.~\ref{sec:query-width}),
but it does not need to cover every atom; its bags need
only cover \(\Attrs\) and satisfy the running intersection property.
Removing a tree edge \(\tau\) splits the bags into two components. Let
\(U_\tau\) and \(V_\tau\) be the unions of their bags.
By running intersection, the \emph{separator}
\(K_\tau\defeq U_\tau\cap V_\tau\) is the intersection of the two bags
joined by \(\tau\).

\begin{definition}[Recoupling]
\label{def:recoupling}
The \emph{recoupling} of a distribution \(P\) on \(\Attrs\) along a tree of
variable sets \(\mathcal T\) is the function
\[
  \recoup{P}(\mathbf t)\defeq
  \begin{cases}
    \dfrac{\prod_{B}P_B(\mathbf t_B)}
          {\prod_{\tau}P_{K_\tau}(\mathbf t_{K_\tau})},
      &P_B(\mathbf t_B)>0\text{ for every bag }B,\\[1ex]
    0,&\text{otherwise,}
  \end{cases}
\]
where \(B\) ranges over the bags and \(\tau\) over the tree edges.
A pair \((B_0,B_1)\) with \(B_0\cup B_1=\Attrs\) is a tree with two bags.
With \(K\defeq B_0\cap B_1\), its recoupling
\(\recoup{P}(\mathbf t)=P_{B_0}(\mathbf t_{B_0})\,
P_{B_1}(\mathbf t_{B_1})/P_K(\mathbf t_K)\) is the
\emph{recoupling of \(P\) across \((B_0,B_1)\)}.
\end{definition}

Every separator \(K_\tau\) lies in a bag, so the denominators are positive
whenever the numerators are.
Root \(\mathcal T\) at any bag \(B_r\). Each tree edge then joins a
non-root bag \(B\) to its parent, with separator \(K_B\), so every factor
\(P_B/P_{K_B}\) in the definition is a conditional probability.
Hence \(\recoup{P}\) draws the root bag from \(P_{B_r}\) and then, going
down the tree, the variables of each bag outside \(K_B\) from \(P\) given
\(K_B\). We now establish three important properties of recoupling that will be useful later.

\begin{propositionrep}
\label{prop:recoupling}
\normalfont
Let \(P\) be any distribution on \(\Attrs\), and let \(\recoup{P}\) be its
recoupling along a tree of variable sets \(\mathcal T\).
Then the following statements hold.
\begin{enumerate}
  \item[\textup{(1)}]
    \(\recoup{P}\) is a distribution with \(\recoup{P}_B=P_B\) for every
    bag \(B\), under which \(I_{\recoup{P}}(U_\tau;V_\tau\mid K_\tau)=0\)
    for every tree edge \(\tau\). Moreover,
    \begin{equation}
      h_{\recoup{P}}(\Attrs)=\sum_B h_P(B)-\sum_\tau h_P(K_\tau).
    \label{eq:recoupled-entropy}
    \end{equation}

  \item[\textup{(2)}]
    The support of \(\recoup{P}\) is the join of the bag supports:
    $
      \supp(P)
        \subseteq
      \supp(\recoup{P})
        =
      \bigjoin_{B}\supp(P_B).
    $

  \item[\textup{(3)}]
    \(\recoup{P}\) is the unique maximum-entropy distribution \(Q\) with
    \(Q_B=P_B\) for every bag \(B\).
    More precisely, every such \(Q\) satisfies
    \(\supp(Q)\subseteq\supp(\recoup{P})\) and
    \[
      h_{\recoup{P}}(\Attrs)-h_Q(\Attrs)
        =
      \sum_B h_Q(B)-\sum_\tau h_Q(K_\tau)-h_Q(\Attrs)
        =
      D_{\mathrm{KL}}(Q\Vert \recoup{P})
        \ge0,
    \]
    where the equality holds if and only if \(Q=\recoup{P}\).
    For two bags the middle term is \(I_Q(B_0;B_1\mid K)\). In
    particular \(h_{\recoup{P}}(\Attrs)=h_P(\Attrs)+I_P(B_0;B_1\mid K)\).
\end{enumerate}
\end{propositionrep}

\begin{appendixproof}
\noindent\textup{(1)}
Orient the bags from the root \(B_r\) down, every parent before its
children.
For a non-root bag \(B\), the earlier bags lie outside the subtree below
\(B\), so by the subtree property every variable they share with \(B\)
lies in the parent of \(B\), hence in \(K_B\).
Thus, when the sampler reaches \(B\), the values on \(K_B\) are already
drawn and those on \(B\setminus K_B\) are not: each step draws only new
variables.

Along this order, the values drawn on each bag \(B\) have law \(P_B\).
At the root, this is the first draw.
At a non-root bag \(B\), the values on \(K_B\) are among those on its
parent, so by induction they have law \(P_{K_B}\).
In particular, they have positive probability under \(P\), so drawing
\(B\setminus K_B\) from \(P\) given them is well defined, and the values
on \(B\) then have law \(P_B\).
Since each step draws only new variables, the sampler outputs
\(\mathbf t\) with probability equal to the product of its step
probabilities, which is the rooted product \(\recoup{P}(\mathbf t)\)
(both are zero unless \(P_B(\mathbf t_B)>0\) for every bag \(B\)).
Hence \(\recoup{P}\) is a distribution, and \(\recoup{P}_B=P_B\) for every
bag \(B\).

The rooted product also gives the independence.
Fix a tree edge \(\tau\).
Each factor of the rooted product depends only on the restriction
\(\mathbf t_B\) of \(\mathbf t\) to one bag \(B\), and each bag lies on one
side of \(\tau\).
Let \(f\) be the product of the factors of the bags on the \(U_\tau\)
side, and \(g\) that of the others; then
\(\recoup{P}(\mathbf t)=f(\mathbf t_{U_\tau})\cdot g(\mathbf t_{V_\tau})\).
Since \(U_\tau\cap V_\tau=K_\tau\), this product form means that
\(U_\tau\) and \(V_\tau\) are independent given \(K_\tau\).

For the entropy, let \(Q\) be any distribution with the bag marginals of
\(P\); part~\textup{(3)} reuses this step.
If \(Q(\mathbf t)>0\), then \(P_B(\mathbf t_B)=Q_B(\mathbf t_B)>0\) for
every bag \(B\), so \(\supp(Q)\subseteq\supp(\recoup{P})\).
On \(\supp(\recoup{P})\), \(-\log\recoup{P}(\mathbf t)\) is a sum of terms
\(-\log P_B(\mathbf t_B)\) minus a sum of terms
\(-\log P_{K_\tau}(\mathbf t_{K_\tau})\).
Each term depends only on the values on one bag, so it has the same
expectation under \(Q\) as under \(P\):
\begin{equation}
  \mathbb E_Q[-\log\recoup{P}]
    =\sum_Bh_P(B)-\sum_\tau h_P(K_\tau).
\label{eq:cross-entropy}
\end{equation}
For \(Q=\recoup{P}\), the left-hand side is \(h_{\recoup{P}}(\Attrs)\),
which proves~\eqref{eq:recoupled-entropy}.
As the tree edges correspond to the non-root bags, the right-hand side
also equals \(h_P(B_r)+\sum_{B\ne B_r}h_P(B\mid K_B)\): each step of the
sampler adds the entropy of its new draw.

\stepskip
\noindent\textup{(2)}
By definition, \(\recoup{P}(\mathbf t)>0\) if and only if
\(P_B(\mathbf t_B)>0\), that is, \(\mathbf t_B\in\supp(P_B)\), for every
bag \(B\); this is the support identity.
Every tuple in \(\supp(P)\) has all its bag marginals positive.

\stepskip
\noindent\textup{(3)}
Let \(Q\) have the bag marginals of \(P\).
By part~\textup{(1)}, \(\supp(Q)\subseteq\supp(\recoup{P})\), and
by~\eqref{eq:cross-entropy} and~\eqref{eq:recoupled-entropy},
\[
  D_{\mathrm{KL}}(Q\Vert\recoup{P})
    =\mathbb E_Q[-\log\recoup{P}]-h_Q(\Attrs)
    =h_{\recoup{P}}(\Attrs)-h_Q(\Attrs).
\]
Since \(Q\) and \(P\) agree on every bag, \(h_{\recoup{P}}(\Attrs)\) also
equals \(\sum_Bh_Q(B)-\sum_\tau h_Q(K_\tau)\), which gives the middle
term.
Gibbs' inequality gives \(D_{\mathrm{KL}}(Q\Vert\recoup{P})\ge0\), with
equality only when \(Q=\recoup{P}\)~\cite{CoverThomas2006}.
For two bags, the middle term is
\(h_Q(B_0)+h_Q(B_1)-h_Q(K)-h_Q(\Attrs)=I_Q(B_0;B_1\mid K)\), and \(Q=P\)
gives the last identity.
\end{appendixproof}

Parts~\textup{(2)} and~\textup{(3)} in the proposition say that a
relation \(R\) decomposes losslessly along \(\mathcal T\), that is,
\(R=\bigjoin_B\Pi_BR\), exactly when the middle term of
part~\textup{(3)} vanishes for the uniform distribution on \(R\).

\begin{theoremrep}[Recoupling inside a join]
\label{thm:recoupling-join}
\normalfont
Let \(\mathcal T\) be a tree decomposition of the body, assume
\(J\ne\varnothing\), let \(P\) be a distribution supported on \(J\), and
let \(\recoup{P}\) be its recoupling along \(\mathcal T\).
Then \(\recoup{P}\) is atom-equivalent to \(P\) and supported on \(J\), which
agrees with \(P\) on every bag, so \(h_{\recoup{P}}(S)=h_P(S)\) for every
\(S\) inside a bag, and \(I_{\recoup{P}}(U_\tau;V_\tau\mid K_\tau)=0\) for
every tree edge \(\tau\).
In particular, \(h_{\recoup{P}}(S)\le\log|\Pi_SJ|\) for every
\(S\subseteq\Attrs\).
\end{theoremrep}

\begin{appendixproof}
Every atom \(e\) lies in some bag \(B\), and
\(\recoup{P}_B=P_B\) by Prop.~\ref{prop:recoupling}\textup{(1)},
so \(\recoup{P}_e=P_e\).
Lemma~\ref{lem:coupling-join} gives the support and the support bounds, and
Prop.~\ref{prop:recoupling}\textup{(1)} gives the rest.
\end{appendixproof}

For \(S=\OutputVars\), the theorem gives the output inequality for
\(\recoup{P}\):
$h_{\recoup{P}}(\OutputVars)\le\log|J_{\OutputVars}|\le\log\OUT.$
This can be much stronger than the output inequality for \(P\).
Recoupling may produce output tuples that \(P\) never uses, and these are
outputs of the instance too, since they lie in \(J_{\OutputVars}\).

%% file: sections/separator-inequalities.tex
\section{Cut Inequalities}
\label{sec:separator-inequalities}

In this section, we use the recoupling of \(P\) on a tree decomposition of the body of a disjunctive rule to turn its output entropy into explicit linear inequalities
on \(h_P\), which we call \emph{cuts}.
All different types of cuts that we will discuss follow one pattern that we demonstrate here for two bags.
Let \(B_0\) and \(B_1\) be the two bags of a tree decomposition of the
body, let \(K\defeq B_0\cap B_1\), and let \(\recoup{P}\) be the
recoupling of \(P\) across \((B_0,B_1)\).
Then
\[
  \cterm{h_P(\OutputVars\cap B_0)+h_P(\OutputVars\cap B_1\mid K)}
    \ \overset{{(i)}}{\le}\ h_{\recoup{P}}(\OutputVars)
    \ \overset{(ii)}{\le}\ \log|J_{\OutputVars}|.
\]
$(i)$ is the chain rule for \(\recoup{P}\), which agrees with \(P\) on
\(B_0\) and on \(B_1\) and makes them independent given \(K\). Inequality $(ii)$ is an application of
Thm.~\ref{thm:recoupling-join}.
The two ends yield a linear inequality in \(h_P\), valid over \(J\).
The rest of the section develops this pattern in increasing generality.
We begin with a single separation, which yields the directional separator
inequalities (Sec.~\ref{sec:separator-ineq}), and then recouple along a tree decomposition, which yields the chain-rule cuts and, as their
most useful special case, the branch cuts (Sec.~\ref{sec:branch-cuts}).
We close by ordering these inequalities into a hierarchy, showing that
every level of it is needed, and that even its strongest Shannon level
is not exact for acyclic queries (Sec.~\ref{sec:beyond-cuts}).

\subsection{Separator Inequalities}
\label{sec:separator-ineq}

A \emph{separation} of \(\Attrs\) is a pair \((B_0,B_1)\) of sets with
\(B_0\cup B_1=\Attrs\) such that every hyperedge \(e\in\Edges\) is
contained in \(B_0\) or in \(B_1\).
Its \emph{separator} is \(K\defeq B_0\cap B_1\).
This is the usual notion of a separation of a graph~\cite{Diestel2017},
on the hypergraph of the body, as in~\cite{RobertsonSeymour1991}.
Either side may be contained in the other.
Equivalently, \(B_0\) and \(B_1\) yield a two-bag tree decomposition
of the body, and every edge \(\tau\) of a tree decomposition gives the
separation \((U_\tau,V_\tau)\) with separator \(K_\tau\).
The join is lossless across every separation:
\(J=\Pi_{B_0}J\Join\Pi_{B_1}J\).
Indeed, if two witnesses agree on \(K\), taking the \(B_0\) values from
one and the \(B_1\) values from the other satisfies every atom, since
each atom lies wholly on one side.

For a separation \((B_0,B_1)\), an \emph{output cover} is a pair
\((\OutputVars_0,\OutputVars_1)\) with \(\OutputVars_0\subseteq B_0\),
\(\OutputVars_1\subseteq B_1\), and
\(\OutputVars_0\cup\OutputVars_1=\OutputVars\).
The \emph{canonical} cover \((\OutputVars\cap B_0,\OutputVars\cap B_1)\)
contains every other one componentwise.

\begin{propositionrep}[Directional separator inequalities]
\label{prop:general-cut-entropy}
\normalfont
Let \(J\ne\varnothing\).
Fix a separation \((B_0,B_1)\) and an output cover
\((\OutputVars_0,\OutputVars_1)\).
Every distribution \(P\) supported on \(J\) satisfies
\[
  h_P(\OutputVars_0)+h_P(\OutputVars_1\mid K)
    \le\log|J_{\OutputVars}|,
  \qquad
  h_P(\OutputVars_0\mid K)+h_P(\OutputVars_1)
    \le\log|J_{\OutputVars}|.
\]
\end{propositionrep}

\begin{appendixproof}
Let \(\recoup{P}\) be the recoupling of \(P\) across \((B_0,B_1)\).
By Thm.~\ref{thm:recoupling-join}, \(\recoup{P}\) is supported on \(J\),
agrees with \(P\) on \(B_0\) and on \(B_1\), and
\(I_{\recoup{P}}(B_0;B_1\mid K)=0\).
Since \(\OutputVars_1\subseteq B_1\) and \(K\subseteq B_0\), this gives
\(h_{\recoup{P}}(\OutputVars_1\mid B_0)=h_{\recoup{P}}(\OutputVars_1\mid K)\),
so
\begin{align*}
  \log|J_{\OutputVars}|
    \ge h_{\recoup{P}}(\OutputVars)
    &=h_{\recoup{P}}(\OutputVars_0)+h_{\recoup{P}}(\OutputVars_1\mid\OutputVars_0)\\
    &\ge h_{\recoup{P}}(\OutputVars_0)+h_{\recoup{P}}(\OutputVars_1\mid B_0)
    =h_P(\OutputVars_0)+h_P(\OutputVars_1\mid K).
\end{align*}
Exchanging the sides gives the second (symmetric) inequality.
\end{appendixproof}

The next example shows that there are queries for which the directional
inequalities alone suffice to close the gap of
Example~\ref{ex:three-path}.

\begin{example}[Three-path: a separator inequality closes the gap]
\label{ex:three-path-separator}
Let us revisit the rule of Example~\ref{ex:three-path}.
The separation \((\{x,y,z\},\{z,w\})\) has separator \(K=\{z\}\) and
canonical cover \((\{x\},\{w\})\).
Its first directional inequality in
Prop.~\ref{prop:general-cut-entropy} is
\[
  \cterm{h_P(x)+h_P(w\mid z)}
    \le h_{\recoup{P}}(xw)
    \le\log|J_{\OutputVars}|
    \le\log\OUT
\]
for every distribution \(P\) supported on \(J\), where \(\recoup{P}\) is the
recoupling of \(P\) across this separation. Let us now obtain a better upper bound than Example~\ref{ex:three-path}. Let \(\Gamma\) be the set of entropy functions of distributions over \(J\), and let \(h\in\Gamma\).
Then \(h(xy),h(yz)\le\log\N\), and subadditivity, conditioning, and the
separator inequality give
\[
  h(xyz)+h(yzw)
    \le\bigl(h(yz)+h(x)\bigr)+\bigl(h(yz)+h(w\mid z)\bigr)
    \le2\log\N+\log\OUT.
\]
Hence \(\omega(\mathcal B,\Gamma)\le\log\N+\frac12\log\OUT\), and
Lemma~\ref{lem:packing} gives every instance a model of size at most
\(\N\,\OUT^{1/2}\), matching the lower bound of
Example~\ref{ex:three-path}.

\end{example}

Separator inequalities, while simple to work with because of a single choice of $K$ and two-way sharing, are unfortunately not enough, even for an
acyclic body, as the next example shows.

\input{figures/entropy-star}

\begin{example}
\label{ex:star}
Consider the star with center \(c\) and \(\OutputVars=\{x,y,z\}\), and
the rule

\noindent
\begin{minipage}[c]{.72\linewidth}
\[
  \begin{aligned}
    &\varphi(x,y,z)\;:\!-\;R_1(x,c)\wedge R_2(y,c)\wedge R_3(z,c)\wedge R_4(w,c),\\
    &T_1(x,w)\lor T_2(y,w)\lor T_3(z,w)
      \;\leftarrow\;R_1\wedge R_2\wedge R_3\wedge R_4.
  \end{aligned}
\]
\end{minipage}\hfill
\begin{minipage}[c]{.25\linewidth}
  \centering
  \input{figures/entropy-star-query}
\end{minipage}

\noindent
Let \(\nu\defeq\log\N\) and \(\mu\defeq\log\OUT\), and assume
\(\mu\le2\nu\).

Now let \(P\) make variable \(c\) be a single constant, variable \(w\) be uniform on a set of size \(\N\), and
\(x=y=z\) uniform on a set of size \(\OUT^{1/2}\), independent of \(w\).
Its input values are at most \(\nu\), its output entropy is \(\mu/2\), and
every head has entropy \(\nu+\mu/2\).
For every separation, the recoupling \(\recoup{P}\) of \(P\) splits the
three copies into at most two independent groups
(Fig.~\ref{fig:entropy-star}\textup{(2)}), so
\(h_{\recoup{P}}(\OutputVars)\le\mu\).
Hence \(h_P\) satisfies, with right-hand side \(\mu\), every inequality
that Shannon inequalities derive from a single recoupling
(Prop.~\ref{prop:recoupling-closure} in App.~\ref{app:words}),
including the directional inequalities. Therefore, any bound derived from single separations is at least
\(\nu+\mu/2\), that is, \(\N\,\OUT^{1/2}\).
\end{example}

\subsection{Branch Cuts}
\label{sec:branch-cuts}

To split the shared variable more than two ways, we recouple along a whole
tree decomposition.
This is the same as recoupling across its edges one after another, in any
order: each step keeps the bag marginals, and the result is conditionally
independent across every edge (Prop.~\ref{prop:td-word}, applied to
entropy functions), so by the chain rule it is the rooted product of
Sec.~\ref{sec:recoupling-sub}.
Fix a rooted tree decomposition \(\mathcal T\).
For a bag \(B\), let \(K_B\) be its intersection with its parent, as in
Sec.~\ref{sec:recoupling-sub}, or \(\varnothing\) if \(B\) is the root,
and let \(\OutputVars_B\defeq(\OutputVars\cap B)\setminus K_B\) be the
outputs of \(B\) that are not in its parent.
Note that \(h(\OutputVars_B\mid K_B)=h(\OutputVars\cap B\mid K_B)\), the
entropy of the outputs in \(B\) given its separator.
The bags containing an output form a subtree, so every output lies in
\(\OutputVars_B\) for exactly one bag \(B\), the top of that subtree. Thus
the sets \(\OutputVars_B\) partition \(\OutputVars\).

\begin{theoremrep}[Chain-rule cuts]
\label{thm:chain-rule-cut}
\normalfont
Let \(J\ne\varnothing\), and \(\mathcal T\) be a rooted tree
decomposition of the body.
Then every distribution \(P\) supported on \(J\) satisfies
\[
  \sum_{B\in\mathcal T}h_P(\OutputVars_B\mid K_B)\le\log|J_{\OutputVars}|.
\]
\end{theoremrep}

\begin{appendixproof}
Let \(\recoup{P}\) be the recoupling of \(P\) along \(\mathcal T\), list
the bags in a parent-then-child order \(B_0,B_1,\ldots,B_m\), and let
\(\OutputVars_{<s}\) and \(B_{<s}\) be the unions of the earlier output
blocks and of the earlier bags.
Then
\begin{align*}
  h_{\recoup{P}}(\OutputVars)
    &=\sum_sh_{\recoup{P}}(\OutputVars_{B_s}\mid \OutputVars_{<s})
     \ge\sum_sh_{\recoup{P}}(\OutputVars_{B_s}\mid B_{<s})\\
    &=\sum_sh_{\recoup{P}}(\OutputVars_{B_s}\mid K_{B_s})
     =\sum_sh_P(\OutputVars_{B_s}\mid K_{B_s}).
\end{align*}
The steps are, in order, the chain rule; conditioning on more variables,
as \(\OutputVars_{<s}\subseteq B_{<s}\); conditional independence across
the edge from \(B_s\) to its parent, which separates
\(\OutputVars_{B_s}\) from \(B_{<s}\supseteq K_{B_s}\); and agreement of
\(\recoup{P}\) with \(P\) on \(B_s\).
For the root, all conditioning sets are empty.
Finally, Thm.~\ref{thm:recoupling-join} gives
\(h_{\recoup{P}}(\OutputVars)\le\log|J_{\OutputVars}|\).
\end{appendixproof}

The theorem uses only part of what \(\recoup{P}\) offers: it is a
linear consequence of the \emph{Shannon closure} of \(\mathcal T\)
(App.~\ref{app:words}), the strongest inequality that Shannon
inequalities derive from this recoupling.

The case used most in this paper cuts below several bags at once.
Let \(\mathcal T\) be a rooted tree decomposition of the body, and let
\(B_1,\ldots,B_m\) be non-root bags, none a descendant of another.
For each \(i\), let \(V_i\) be the union of the bags in the subtree of
\(B_i\), let \(K_i\defeq K_{B_i}\) be the separator of \(B_i\), and let
\(C_i\defeq V_i\setminus K_i\) be the \emph{branch} below \(B_i\).

\begin{corollaryrep}[Branch cuts]
\label{cor:branch-cut}
\normalfont
Let \(J\ne\varnothing\), and fix \(\mathcal T\) and
\(B_1,\ldots,B_m\) as in Sec.~\ref{sec:branch-cuts}.
Then every distribution \(P\) supported on \(J\) satisfies
\[
  h_P\Bigl(\OutputVars\setminus\bigcup_{i}C_i\Bigr)
  +\sum_{i=1}^m h_P(\OutputVars\cap C_i\mid K_i)
    \le\log|J_{\OutputVars}|.
\]
\end{corollaryrep}

\begin{appendixproof}
A variable of \(C_i\) occurs only in the subtree of \(B_i\): otherwise,
by the subtree property, it lies in the parent of \(B_i\), hence in
\(K_i\).
Since no \(B_j\) is a descendant of another, these subtrees are disjoint,
so the branches are pairwise disjoint and \(V_i\) meets no branch other
than \(C_i\).
Merge the bags of each subtree into \(V_i\), and all other bags into the
root \(B_0\defeq\Attrs\setminus\bigcup_iC_i\).
Every atom lies in a bag of \(\mathcal T\), hence inside some \(V_i\) or
outside all branches, in \(B_0\).
Moreover, \(V_i\cap B_0=K_i\), and a variable shared by \(V_i\) and
\(V_j\) lies in no branch, hence in \(B_0\); so this is a tree
decomposition of the body.
Rooted at \(B_0\), it has \(\OutputVars_{B_0}=\OutputVars\setminus\bigcup_iC_i\)
and \(\OutputVars_{V_i}=\OutputVars\cap C_i\), so
Thm.~\ref{thm:chain-rule-cut} is the claim.
\end{appendixproof}

We call this inequality the \emph{branch cut} below \(B_1,\ldots,B_m\).
For a single separation \((B_0,B_1)\), seen as a tree decomposition with
root \(B_0\) and one child \(B_1\), it is the first directional inequality
of Prop.~\ref{prop:general-cut-entropy} for the canonical cover.

\begin{example}[Star, continued]
\label{ex:star-branch}
We return to the star of Example~\ref{ex:star}.
Take the tree decomposition with root \(\{x,w,c\}\) and leaves
\(\{y,c\}\) and \(\{z,c\}\), and cut below both leaves.
The two branches are \(\{y\}\) and \(\{z\}\), each with separator
\(\{c\}\), and \(x\) remains at the root, so Corollary~\ref{cor:branch-cut}
gives
\[
  \cterm{h(x)+h(y\mid c)+h(z\mid c)}\le\mu
\]
for every distribution supported on \(J\).
Each branch makes one output conditionally independent of the rest given
\(c\), and the inequality needs both branches at once: the distribution of
Example~\ref{ex:star}, which satisfies every inequality obtained from a
single separation, violates this one, since its left-hand side is
\(3\mu/2>\mu\) (Fig.~\ref{fig:entropy-star}\textup{(3)}
and~\textup{(4)}).

The branch cut also gives the right bound for the rule.
Since \(h(wc)\le\nu\), we have \(h(xw)\le h(x)+\nu\) and
\(h(yw)\le h(ywc)\le h(wc)+h(y\mid c)\le\nu+h(y\mid c)\), and likewise
\(h(zw)\le\nu+h(z\mid c)\).
Summing the three bounds and applying the branch cut, the three heads have
total entropy at most \(3\nu+\mu\), so the smallest has entropy at most
\(\nu+\mu/3\), and Lemma~\ref{lem:packing} yields a model of size at most
\(\N\,\OUT^{1/3}\).
This is tight.
Let \(c\) be constant, let \(w\) range over \([\N]\) and \(x,y,z\) over
\([\OUT^{1/3}]\), and let every relation be the full product of its
domains.
The join is then the product of the domains, with \(\N\,\OUT\) tuples, and
each head tuple covers only \(\OUT^{2/3}\) of them, so every model has
size at least \(\N\,\OUT^{1/3}/3\).
The worst case is therefore \(\Theta(\N\,\OUT^{1/3})\).
\end{example}

\looseness=-1
For an acyclic query, a single chain-rule cut equals \(\Phi(P)\) for
every \(P\) when the query is free-connex
(App.~\ref{sec:cuts-exact}). This is stronger than giving a tight bound
for a particular rule, as the star illustrates.

\begin{toappendix}
\subsection{Exact Cuts on Free-Connex Queries}
\label{sec:cuts-exact}

Recall that \(\Phi(P)\) is the largest output entropy among distributions
atom-equivalent to \(P\) (Sec.~\ref{sec:couplings}).
For any rooted tree decomposition \(\mathcal T\), the proof of
Thm.~\ref{thm:chain-rule-cut} gives
\[
  \cterm{\sum_B h_P(\OutputVars_B\mid K_B)}
    \le h_{\recoup{P}}(\OutputVars)
    \le\Phi(P),
\]
where the second inequality holds because \(\recoup{P}\in\mathcal M(P)\).
If \(P\) is supported on \(J\), then \(\Phi(P)\le\log\OUT\).
A cut is \emph{exact} if the left-hand side equals \(\Phi(P)\) for
every \(P\): the output constraint of Thm.~\ref{thm:realizable} becomes a single linear inequality.
For acyclic queries, free-connexity is the dividing line: on free-connex
queries, a single chain-rule cut is exact. Otherwise, \(h_P\) does not
determine \(\Phi(P)\).

Recall that a query is \emph{acyclic} if its body has a \emph{join
tree}, a tree decomposition whose bags are its atoms.
An acyclic query is \emph{free-connex} if it stays acyclic when
\(\OutputVars\) is added as an atom. Equivalently, the body has a tree
decomposition \(\mathcal T\) whose bags each lie in an atom and in which
some subtree \(\mathcal S\) has union
\(\OutputVars\)~\cite{BaganDurandGrandjean2007}.
For \(\OutputVars=\varnothing\), take \(\mathcal S\) to be a single empty bag. Root \(\mathcal T\) at a bag of \(\mathcal S\), define the separators
\(K_B\) as in Sec.~\ref{sec:branch-cuts}.
The output subtree \(\mathcal S\) contains no hidden variables, and its
bag marginals are fixed by the atoms.
Recoupling on \(\mathcal S\) therefore maximizes the output entropy.

\begin{proposition}[When \(h_P\) determines \(\Phi(P)\)]
\label{prop:free-connex-exact}
\normalfont
Fix an acyclic query.
\((i)\) If it is free-connex, choose \(\mathcal T,\mathcal S\) as above.
For every finite distribution \(P\), its recoupling \(\recoup{P}\) along
\(\mathcal T\) satisfies
\[
  \Phi(P)
    =\cterm{\sum_{B\in\mathcal S}h_P(B\mid K_B)}
    =h_{\recoup{P}}(\OutputVars).
\]
The sum is the left-hand side of the chain-rule cut of \(\mathcal T\).

\((ii)\) If it is not free-connex, there are finite domains and two
distributions \(P_0,P_1\), each uniform on 8 tuples, such that
\[
  h_{P_0}=h_{P_1},
  \qquad \Phi(P_0)<\Phi(P_1).
\]
Thus \(h_P\) determines \(\Phi(P)\) over all finite distributions if and
only if the query is free-connex.
\end{proposition}

\begin{proof}
\((i)\) Since every atom lies in a bag of \(\mathcal T\),
\(\recoup{P}\in\mathcal M(P)\). Since \(\mathcal S\) contains the root, the sampler of
Sec.~\ref{sec:recoupling-sub} can draw its bags first.
Thus \(\recoup{P}_{\OutputVars}\) is the recoupling of
\(P_{\OutputVars}\) along \(\mathcal S\).
Every \(\Peq\in\mathcal M(P)\) agrees with \(P\) on each bag
of \(\mathcal S\), since that bag lies in an atom, so
\[
  h_{\Peq}(\OutputVars)
    \ \overset{\text{Prop.~\ref{prop:recoupling}\textup{(3)}}}{\le}\
  h_{\recoup{P}}(\OutputVars)
    \ \overset{\text{Prop.~\ref{prop:recoupling}\textup{(1)}}}{=}\
  \sum_{B\in\mathcal S}h_P(B\mid K_B).
\]
The max is attained by \(\recoup{P}\in\mathcal M(P)\). To see it is the chain-rule cut, note that
\(\OutputVars_B=B\setminus K_B\) for \(B\in\mathcal S\).
For \(B\notin\mathcal S\), the subtree property forces every output in
\(B\) to occur in its parent, on the path to \(\mathcal S\). Hence
\(\OutputVars_B=\varnothing\).
Only the bags of \(\mathcal S\) contribute.

\stepskip
\noindent\((ii)\)
First consider the path \(R_1(x,y)\wedge R_2(y,z)\) and
\(\OutputVars=\{x,z\}\).
Take the two sets of \((x,y,z)\)-tuples:
\[
\begin{array}{c|cccccccc}
  W_0 &(0,0,0)&(0,1,1)&(1,0,1)&(1,1,0)&(2,2,2)&(2,3,3)&(3,2,3)&(3,3,2)\\
  W_1 &(0,0,0)&(0,1,2)&(1,1,1)&(1,2,3)&(2,2,2)&(2,3,0)&(3,3,3)&(3,0,1)
\end{array}
\]
Set
\[
  P_i\defeq\Unif(W_i),
  \qquad
  J_i\defeq\Pi_{xy}W_i\Join\Pi_{yz}W_i
  \quad(i=0,1).
\]
Every distribution atom-equivalent to \(P_i\) is supported on \(J_i\)
(Lemma~\ref{lem:coupling-join}).

In either \(W_i\), each variable takes four values twice, and each pair
takes 8 distinct values. Hence \(h_{P_0}=h_{P_1}\) because:
\[
\begin{aligned}
  h_{P_i}(x)=h_{P_i}(y)=h_{P_i}(z)&=2,\\
  h_{P_i}(xy)=h_{P_i}(yz)=h_{P_i}(xz)=h_{P_i}(xyz)&=3.
\end{aligned}
\]

For \(P_0\), every tuple of \(J_0\) has \(x,y,z\) all in \(\{0,1\}\)
or all in \(\{2,3\}\), so \(|\Pi_{xz}J_0|=8\).
Consequently,
\[
  3=h_{P_0}(xz)\le\Phi(P_0)\le\log|\Pi_{xz}J_0|=3.
\]

For \(P_1\), the join \(J_1\) has 16 tuples, and each supported
\(xy\)- or \(yz\)-pair occurs in exactly two of them.
Thus both atom marginals of \(\Unif(J_1)\) assign probability
\(2/16=1/8\) to each pair, as under \(P_1\), so
\(\Unif(J_1)\in\mathcal M(P_1)\).
In \(J_1\), four output pairs occur twice and eight occur once, so
\[
  \Phi(P_1)
    \ge h_{\Unif(J_1)}(xz)
    =4\cdot\tfrac18\log8+8\cdot\tfrac1{16}\log16
    =\tfrac72
    >3=\Phi(P_0).
\]

Now, let the query be acyclic but not free-connex.
By~\cite{BaganDurandGrandjean2007}, its body has a \emph{free path}:
variables \(x,v_1,\ldots,v_k,z\), \(k\ge1\), where \(x,z\in\OutputVars\)
and inner variables \(v_1,\ldots,v_k\notin\OutputVars\), and two of
them share an atom exactly when they are consecutive.
Stretch the path above along it: keep \(x\) and \(z\), put \(y\) on every
\(v_i\), and put \(0\) on every other variable.
Write \(\widehat P\) for the stretch of a distribution \(P\) on
\(xyz\)-tuples.
Then, with \(\mathcal M\) and \(\Phi\) on the right for the path,
\[
  h_{\widehat P_0}=h_{\widehat P_1},
  \qquad
  \mathcal M(\widehat P)=\{\widehat Q:Q\in\mathcal M(P)\},
  \qquad
  \Phi(\widehat P)=\Phi(P).
\]
The first holds because \(h_{P_0}=h_{P_1}\), and copying \(y\) and adding
zeros change no entropy. The second holds because no atom contains both
\(x\) and \(z\), while consecutive path variables share an atom.
The third holds because the other outputs are \(0\).
Hence \(\widehat P_0\) and \(\widehat P_1\), uniform on 8 tuples, also
satisfy \(\Phi(\widehat P_0)<\Phi(\widehat P_1)\).
\end{proof}

By part~\((i)\), on free-connex queries the output constraint
\(\Phi(P)\le\log\OUT\) of Thm.~\ref{thm:realizable} reads
\(\sum_{B\in\mathcal S}h_P(B\mid K_B)\le\log\OUT\), and
Prop.~\ref{prop:recoupling}\textup{(3)} gives, for every
\(\Peq\in\mathcal M(P)\),
\[
  \Phi(P)-h_{\Peq}(\OutputVars)
    =D_{\mathrm{KL}}\bigl(\Peq_{\OutputVars}\,\Vert\,
                     \recoup{P}_{\OutputVars}\bigr).
\]
Note that part~\((ii)\) asks a cut to match \(\Phi(P)\) at every \(P\), whereas a
rule's entropic bound \(\omega(\mathcal B,\Gamma)\) is a maximum over
\(h\in\Gamma\) that requires only a maximizer. So cuts can still be tight on non-free-connex queries: the branch cut of
Example~\ref{ex:star-branch} gives the worst-case model size of the star
rule.
\end{toappendix}

\subsection{A Hierarchy of Output Inequalities and the Limits of Shannon Inequalities}
\label{sec:beyond-cuts}

Fig.~\ref{fig:hierarchy} orders the bounds by which atom-equivalent distributions they test.
\looseness=-1 At levels 2–4, we use Shannon inequalities to lower-bound the output entropy of each recoupling from the marginals it preserves and the conditional independences it creates. We call the strongest bound obtainable this way its \emph{Shannon closure} (App.~\ref{app:words}). For each fixed set of separations or
sequences, the resulting bound is therefore a linear program over
polymatroids. Level~5 has no such relaxation, because it ranges over
actual distributions, and their entropy functions satisfy every
non-Shannon inequality as well.

\input{figures/hierarchy}

The hierarchy is strict. On the width of the \emph{spider query},
level~3 improves strictly on level~2, and on a single \emph{grid rule},
level~4 improves strictly on level~3 (App.~\ref{app:level-separations}).
Level~4 is the strongest level that Shannon inequalities define, and even
on acyclic queries it does not reach level~5. In
Theorem~\ref{thm:acyclic-shannon-barrier}, we consider an acyclic query
with eleven variables, three outputs, and relations of unequal sizes, on
which level~4 gives a bound of \(7\) on the width exponent
(App.~\ref{app:acyclic-tightness}). Every entropy function also satisfies
the Zhang--Yeung inequality~\cite{ZhangYeung1998}, and adding it to
level~4 brings the bound down to \(76/11\). Since level~5 ranges over
entropy functions, its bound is at most \(76/11\) as well. On this query,
then, even the strongest Shannon level overestimates the worst case, and
closing the gap requires non-Shannon inequalities.

\begin{toappendix}
\subsection{Two Examples Separating Levels of Output Inequalities}
\label{app:level-separations}

On the three-armed spider, level~2 overestimates the query width, while
level~3 gives its exact value. On the \(2\times3\) grid, the separation
is between levels~3 and~4 and concerns a single rule: level~4 is needed
for its exact value, even though level~1 already gives the query width.

\input{sections/appendix-spider}
\input{sections/appendix-grid}
\end{toappendix}

\FloatBarrier

%% file: figures/entropy-star.tex
\begin{figure}[t]
\centering
\begin{tikzpicture}[
  panelTitle/.style={font=\footnotesize,inner sep=1pt,anchor=base},
  lab/.style={font=\scriptsize,text=FigInk,inner sep=1pt},
  axis/.style={font=\scriptsize,text=FigLine,inner sep=1pt},
  frame/.style={draw=FigLine!45,line width=.4pt,line join=round},
  hidden/.style={draw=FigLine!35,line width=.4pt,densely dotted},
  off/.style={draw=FigLine!45,line width=.3pt,fill=FigPaper},
  bag/.style={pview=#1,font=\scriptsize,line width=.55pt,
    rounded corners=2pt,inner xsep=1.8pt,inner ysep=.8pt,
    text height=1.1ex,text depth=.35ex},
  sep/.style={font=\scriptsize,text=CutRed,fill=FigPaper,inner sep=.8pt},
  count/.style={font=\scriptsize,text=FigInk,inner sep=1pt,anchor=base},
  track/.style={fill=FigGrayFill},
  bitBar/.style={draw=#1,fill=#1!16,line width=.5pt},
  term/.style={font=\scriptsize,text=FigInk,inner sep=0pt}
]
\def\starcube#1#2#3#4{%
  \begin{scope}[shift={(#1)},x={(.32cm,0cm)},y={(0cm,.32cm)},
      z={(.15cm,.08cm)}]
    \draw[hidden] (0,0,0) -- (0,0,3) (0,0,3) -- (3,0,3) (0,0,3) -- (0,3,3);
    \draw[frame] (0,0,0) -- (3,0,0) -- (3,3,0) -- (0,3,0) -- cycle
      (0,3,0) -- (0,3,3) -- (3,3,3) -- (3,3,0)
      (3,0,0) -- (3,0,3) -- (3,3,3);
    \foreach \k in {0,...,3}{\foreach \i in {0,...,3}{\foreach \j in {0,...,3}{
      \pgfmathtruncatemacro\on{#3}
      \ifnum\on=0 \draw[off] (\i,\j,\k) circle (.55pt);\fi}}}
    #4
    \foreach \k in {3,2,1,0}{\foreach \i in {0,...,3}{\foreach \j in {0,...,3}{
      \pgfmathtruncatemacro\on{#3}
      \ifnum\on=1
        \fill[#2,draw=FigPaper,line width=.25pt] (\i,\j,\k) circle (1.3pt);
      \fi}}}
    \node[axis,below] at (1.5,0,0) {$x$};
    \node[axis,left] at (0,1.5,0) {$y$};
    \node[axis,below right,inner sep=.5pt] at (3,0,1.5) {$z$};
  \end{scope}}
\node[panelTitle,text=InkBlue] at (0,.5)
  {\textcolor{FigLine}{(1)}\ $P, x = y = z$};
\node[panelTitle,text=InkAmber] at (2.75,.5)
  {\textcolor{FigLine}{(2)}\ one separation};
\node[panelTitle,text=InkGreen] at (5.55,.5)
  {\textcolor{FigLine}{(3)}\ branch cut};
\node[bag=FigBlue] at (0,.1) {$xyzwc$};
\node[bag=FigGold] (b0) at (2.27,.1) {$xzwc$};
\node[bag=FigGold] (b1) at (3.33,.1) {$yc$};
\draw[ptree] (b0) -- (b1) node[midway,sep] {$c$};
\node[bag=FigGreen] (c1) at (4.5,.1) {$yc$};
\node[bag=FigGreen] (c0) at (5.55,.1) {$xwc$};
\node[bag=FigGreen] (c2) at (6.6,.1) {$zc$};
\draw[ptree] (c1) -- (c0) node[midway,sep] {$c$};
\draw[ptree] (c0) -- (c2) node[midway,sep] {$c$};
\starcube{-.705,-1.5}{FigBlue}{(\i==\j)&&(\j==\k)}
  {\draw[FigBlue!45,line width=.9pt,line cap=round] (0,0,0) -- (3,3,3);}
\starcube{2.045,-1.5}{FigGold}{\i==\k}
  {\filldraw[fill=FigGold,fill opacity=.16,draw=FigGold!55,line width=.5pt,
     line join=round] (0,0,0) -- (3,0,3) -- (3,3,3) -- (0,3,0) -- cycle;}
\starcube{4.845,-1.5}{FigGreen}{1}
  {\fill[FigGreen,opacity=.08] (0,0,0) -- (3,0,0) -- (3,0,3) -- (3,3,3)
     -- (0,3,3) -- (0,3,0) -- cycle;}
\node[count] at (0,-2.02) {\textcolor{InkBlue}{\textbf{4}} triples};
\node[count] at (2.75,-2.02)
  {$4^2=\textcolor{InkAmber}{\mathbf{16}}$ triples};
\node[count] at (5.55,-2.02)
  {$4^3=\textcolor{InkGreen}{\mathbf{64}}$ triples};
\def\cx{7.75}
\def\u{.5}
\def\cutblock#1#2#3#4{%
  \draw[bitBar=#3] ({\cx+#2*\u},{#1-.14}) rectangle ({\cx+(#2+2)*\u},{#1+.14});
  \node[term] at ({\cx+(#2+1)*\u},#1) {$#4$};}
\node[panelTitle,text=FigInk] at ({\cx+2.1},.5)
  {\textcolor{FigLine}{(4)}\ cuts, in bits};
\foreach \y/\t in {-.45/1,-.9/2,-1.35/3}{
  \fill[track] (\cx,{\y-.14}) rectangle ({\cx+6*\u},{\y+.14});
  \node[lab,anchor=east,text=FigLine] at ({\cx-.06},\y) {(\t)};}
\cutblock{-.45}{0}{FigBlue}{h(xyz)}
\cutblock{-.9}{0}{FigGold}{h(xz)}
\cutblock{-.9}{2}{FigGold}{h(y\,|\,c)}
\cutblock{-1.35}{0}{FigGreen}{h(x)}
\cutblock{-1.35}{2}{FigGreen}{h(y\,|\,c)}
\filldraw[fill=CutRed!18,draw=FigGreen,line width=.5pt]
  ({\cx+4*\u},-1.49) rectangle ({\cx+6*\u},-1.21);
\node[term] at ({\cx+5*\u},-1.35) {$h(z\,|\,c)$};
\draw[CutRed,densely dashed,line width=.7pt] ({\cx+4*\u},-.2) --
  ({\cx+4*\u},-1.6)
  node[pos=0,above,font=\scriptsize,text=CutRed,inner sep=1pt]
    {$\log\OUT=4$};
\node[lab,anchor=west] at ({\cx+6*\u+.1},-.45) {$=2\le\log\OUT$};
\node[lab,anchor=west] at ({\cx+6*\u+.1},-.9) {$=4\le\log\OUT$};
\node[lab,anchor=west,text=CutRed] at ({\cx+6*\u+.1},-1.35)
  {$=6>\log\OUT$};
\end{tikzpicture}
\caption{Recoupling the star distribution of Example~\ref{ex:star},
with \(x=y=z\) uniform on four values and \(c\) is a constant. Dots mark supported output triples.}
\label{fig:entropy-star}
\Description{One row of four panels. Panels 1 to 3 each show a tree
decomposition of the star as a chain of bags with red separators c, and
under it a four by four by four grid of dots marking the output triples
that the recoupling of P supports. Panel 1, P with x equal to y equal to z and the single bag
xyzwc: the 4 diagonal triples. Panel 2, one separation into xzwc and yc:
a plane of 4 squared, 16 triples. Panel 3, two branches yc, xwc, zc: all
4 cubed, 64 triples. Panel 4 plots the left-hand side of each cut in bits,
one two-bit block per bag, against a dashed line at log OUT, 4 bits: the
output inequality h(xyz) has 2 bits, the directional inequality h(xz)
plus h(y given c) has 4 bits and reaches the line, and the branch cut
h(x) plus h(y given c) plus h(z given c) has 6 bits and crosses it.}
\end{figure}
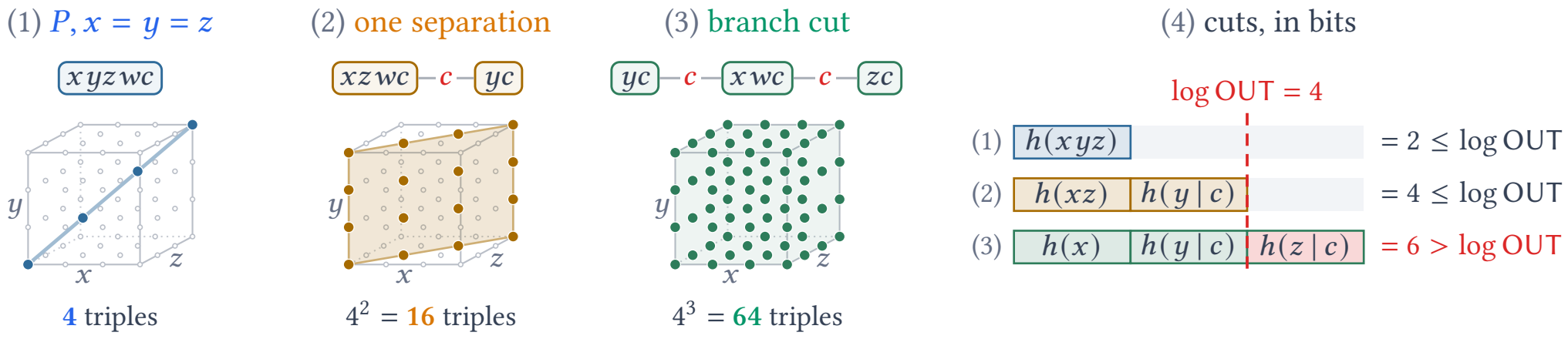

%% file: figures/entropy-star-query.tex
\begin{tikzpicture}
  \node[qvar=FigInk] (c) at (0,0) {$c$};
  \node[qout=FigGreen] (x) at (-1.05,.6) {$x$};
  \node[qout=FigGreen] (y) at (-1.05,-.6) {$y$};
  \node[qout=FigGreen] (z) at (1.05,.6) {$z$};
  \node[qvar=FigInk] (w) at (1.05,-.6) {$w$};
  \draw[figEdge] (x) -- (c) node[midway,figLabel] {$R_1$};
  \draw[figEdge] (y) -- (c) node[midway,figLabel] {$R_2$};
  \draw[figEdge] (z) -- (c) node[midway,figLabel] {$R_3$};
  \draw[figEdge] (w) -- (c) node[midway,figLabel] {$R_4$};
\end{tikzpicture}

%% file: figures/hierarchy.tex
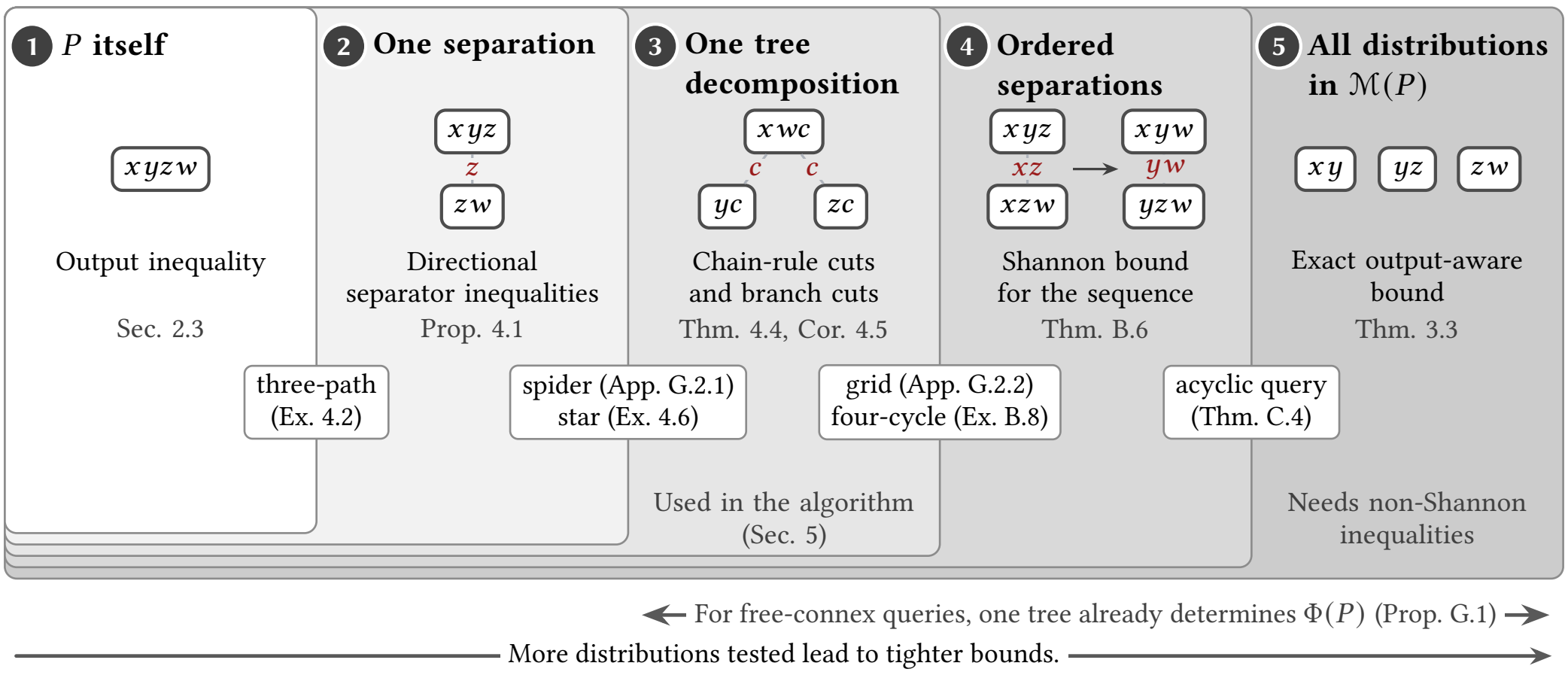
\begin{figure}[t]
\centering
\begin{tikzpicture}[
  region/.style={draw=black!45,line width=.5pt,rounded corners=3pt},
  badge/.style={circle,draw=white,fill=black!75,text=white,line width=.8pt,minimum size=11pt,
    inner sep=0pt,font=\sffamily\bfseries\scriptsize},
  ltitle/.style={font=\footnotesize\bfseries,text=black,align=left,
    anchor=north,text width=2.2cm,inner sep=0pt},
  ltext/.style={font=\scriptsize,text=black,align=center,anchor=north,
    text width=2.55cm,inner sep=0pt},
  lref/.style={ltext,text=black!75},
  lnote/.style={lref},
  bag/.style={pview=black,draw=black!70,fill=white,text=black,font=\scriptsize,
    text height=1.1ex,text depth=.45ex},
  sep/.style={font=\scriptsize,text=CutRed!70!black,fill=colTint,inner sep=1pt},
  septag/.style={draw=black!45,fill=white,rounded corners=2pt,
    line width=.5pt,font=\scriptsize,text=black,align=center,
    inner xsep=3pt,inner ysep=2pt},
  then/.style={-{Stealth[length=1.4mm,width=1.1mm]},draw=black!75,
    line width=.6pt}
]
\def\W{2.74}
\def\H{5.02}
\def\d{.1}
\def\tint#1{\pgfmathtruncatemacro\t{{0,5,10,15,20}[#1-1]}}
\foreach \k in {5,...,1}{\tint{\k}
  \filldraw[region,fill=black!\t] (0,{(5-\k)*\d}) rectangle ({\k*\W},\H);}
\def\col#1{\pgfmathsetmacro\c{(#1-.5)*\W}\pgfmathsetmacro\T{\H+.05}%
  \tint{#1}\colorlet{colTint}{black!\t}}
\foreach \k in {1,...,5}{
  \col{\k}
  \node[badge] at ({(\k-1)*\W+.24},{\T-.39}) {\k};}
\def\rows#1#2#3{%
  \node[ltitle] at ({\c+.23},{\T-.26}) {#1};
  \node[ltext] at (\c,{\T-2.18}) {#2};
  \node[lref] at (\c,{\T-2.78}) {#3};}
\def\separates#1#2{%
  \node[septag] at ({(#1-1)*\W},{\T-3.52}) {#2};}

\col{1}
\rows{$P$ itself}{Output inequality}
  {Sec.~\ref{sec:entropic-bounds}}
\node[bag] at (\c,{\T-1.47}) {$xyzw$};

\col{2}
\rows{One separation}{Directional\\separator inequalities}
  {Prop.~\ref{prop:general-cut-entropy}}
\node[bag] (a) at (\c,{\T-1.14}) {$xyz$};
\node[bag] (b) at (\c,{\T-1.8}) {$zw$};
\draw[ptree] (a) -- (b) node[midway,sep] {$z$};

\col{3}
\rows{One tree\\decomposition}{Chain-rule cuts\\and branch cuts}
  {Thm.~\ref{thm:chain-rule-cut}, Cor.~\ref{cor:branch-cut}}
\node[lnote] at (\c,{\T-4.3}) {Used in the algorithm\\(Sec.~\ref{sec:general-acyclic})};
\node[bag] (r) at (\c,{\T-1.14}) {$xwc$};
\node[bag] (l) at ({\c-.5},{\T-1.8}) {$yc$};
\node[bag] (m) at ({\c+.5},{\T-1.8}) {$zc$};
\draw[ptree] (r) -- (l) node[midway,sep] {$c$};
\draw[ptree] (r) -- (m) node[midway,sep] {$c$};

\col{4}
\rows{Ordered\\separations}{Shannon bound\\for the sequence}
  {Thm.~\ref{thm:word-validity}}
\foreach \s/\u/\v/\l in {-1/xyz/xzw/xz,1/xyw/yzw/yw}{
  \node[bag] (a) at ({\c+.6*\s},{\T-1.14}) {$\u$};
  \node[bag] (b) at ({\c+.6*\s},{\T-1.8}) {$\v$};
  \draw[ptree] (a) -- (b) node[midway,sep] {$\l$};}
\draw[then] ({\c-.2},{\T-1.47}) -- ({\c+.2},{\T-1.47});

\col{5}
\rows{All distributions\\in $\mathcal M(P)$}{Exact output-aware\\bound}
  {Thm.~\ref{thm:realizable}}
\node[lnote] at (\c,{\T-4.3}) {Needs non-Shannon\\inequalities};
\foreach \s/\e in {-1/xy,0/yz,1/zw}{
  \node[bag] at ({\c+.72*\s},{\T-1.47}) {$\e$};}

\separates{2}{three-path\\(Ex.~\ref{ex:three-path-separator})}
\separates{3}{spider (App.~\ref{app:spider})\\star (Ex.~\ref{ex:star-branch})}
\separates{4}{grid (App.~\ref{app:grid})\\four-cycle (Ex.~\ref{ex:four-cycle-sequence})}
\separates{5}{acyclic query\\(Thm.~\ref{thm:acyclic-shannon-barrier})}

\draw[figFlow,draw=black!65,Stealth-Stealth]
  ({2*\W+.12},-.32) -- ({5*\W-.12},-.32)
  node[midway,font=\scriptsize,text=black!75,fill=FigPaper,inner sep=2pt]
  {For free-connex queries, one tree already determines \(\Phi(P)\)
   (Prop.~\ref{prop:free-connex-exact})};

\draw[figFlow,draw=black!65] (.1,-.68) -- ({5*\W-.1},-.68)
  node[midway,font=\scriptsize,text=black,fill=FigPaper,inner sep=2pt]
  {More distributions tested lead to tighter bounds.};
\end{tikzpicture}
\caption{The hierarchy of output-aware inequalities. Level~\(k\) is the
region over columns \(1,\ldots,k\). A query on the boundary between
two levels separates them: the higher level gives a strictly tighter
bound on it.}
\label{fig:hierarchy}
\end{figure}

%% file: sections/appendix-spider.tex
\subsubsection{The Spider: Levels 2 and 3}
\label{app:spider}

For paths with arbitrary cardinalities, the directional separator
inequalities determine the width (App.~\ref{app:endpoint-paths}).
Single separations do not suffice for every
acyclic body: they fail for the three-armed spider whose outputs are its
leaves.
At one cardinality profile, the width is \(79/5\), whereas the bound of
level~2 of Fig.~\ref{fig:hierarchy} is at least \(16\).
Branch cuts with two branches (Corollary~\ref{cor:branch-cut}), which
belong to level~3, close the gap.
The lower bound \(16\) and the upper bound for one rule are proved by
hand; the upper bound for the remaining rules uses exact rational
certificates found by computer.

\noindentparagraph*{Setup.}
The spider has center \(c\), middle vertices \(m_1\defeq a\),
\(m_2\defeq b\), \(m_3\defeq d\), and leaves \(\ell_1\defeq x\),
\(\ell_2\defeq y\), \(\ell_3\defeq z\):
\[
  \varphi(\outvar{x},\outvar{y},\outvar{z})
  \;:\!-\;
  R_{ca}(c,a)\wedge R_{ax}(a,x)\wedge R_{cb}(c,b)\wedge R_{by}(b,y)
  \wedge R_{cd}(c,d)\wedge R_{dz}(d,z),
\]
with \(\OutputVars=\{x,y,z\}\) (Fig.~\ref{fig:spider}).
Every atom has its own bound.
For a scale \(\N\ge2\) (in this appendix \(\N\) is a scale; the largest
relation has \(\N^{12}\) tuples), call an instance \emph{admissible} if
\(|R_e|\le\N^{\nu_e}\) for every atom and \(|J_{\OutputVars}|\le\N^{\mu}\),
where
\begin{equation}
\label{eq:spider-profile}
  (\nu_{ca},\nu_{ax},\nu_{cb},\nu_{by},\nu_{cd},\nu_{dz})
    =(8,3,12,8,11,11),
  \qquad
  \mu=8.
\end{equation}
We measure entropies in units of \(\log\N\), so the input and output
inequalities read \(h(e)\le\nu_e\) and \(h(\OutputVars)\le\mu\).
Sets of variables are written as words, such as \(cby=\{c,b,y\}\).
All statements are homogeneous in \((\nu,\mu)\).
Dividing by \(12\) gives the profile in which the largest relation has
\(\N\) tuples, as in Sec.~\ref{sec:join-results}, and \(\OUT=\N^{2/3}\); there the width is \(79/60\),
while every single-separation bound is at least \(4/3\).

\input{figures/spider}

\noindentparagraph*{Rules and width.}
We use the width rules and widths of Sec.~\ref{sec:query-width}.
Here the free-connex tree decompositions are the tree decompositions of
the graph \(G^+\) obtained from the spider by adding the triangle \(xyz\)
(Sec.~\ref{sec:acyclic-models}).
It suffices to choose one bag from each of the \(16\) minimal ones
(Table~\ref{tab:spider-tds}).
The \emph{value} \(v(\mathcal B)\) of a width rule \(\mathcal B\) is the
infimum of all \(w\) for which some constant \(C\) gives every admissible
instance, for every \(\N\ge2\), a model of size at most \(C\,\N^{w}\),
and the \emph{width} \(W\) is the largest value of a width rule.
If \(\Gamma\) contains the entropy function of every distribution
supported on the full join of an admissible instance, then
Lemma~\ref{lem:packing} gives \(W\le W_\Gamma\), with \(W_\Gamma\) as
in~\eqref{eq:query-width}.

\noindentparagraph*{Levels 2 and 3.}
Let \(\Gamma_2\) be the set of polymatroids that satisfy the input and
output inequalities and \(\lambda_{B_0,B_1}(h)\le\mu\) for every separation
(Prop.~\ref{prop:recoupling-closure}), and let \(\Gamma_3\) be defined in
the same way with \(\lambda_{\mathcal T}(h)\le\mu\) for every tree
decomposition (Prop.~\ref{prop:td-closure}).
Thus \(W_{\Gamma_2}\) and \(W_{\Gamma_3}\) are the bounds of levels 2
and~3 of Fig.~\ref{fig:hierarchy}.
The directional separator inequalities hold on \(\Gamma_2\)
(App.~\ref{sec:separator-entropy}), so a lower bound on \(W_{\Gamma_2}\)
covers them.

For every ordering \((i,j,k)\) of \(\{1,2,3\}\), consider
\[
  (\star_{ijk})\qquad
  h(\ell_i\mid m_i)+h(\ell_k\mid c\,m_i)+h(\ell_j)\ \le\ \mu .
\]
It is the branch cut of the tree decomposition \(\mathcal T_{ijk}\) with
root \(\{c,m_i,m_j,\ell_j\}\) and leaves \(\{m_i,\ell_i\}\) and
\(\{c,m_k,\ell_k\}\), cut below both leaves
(Corollary~\ref{cor:branch-cut}), weakened by conditioning
\(\ell_k\) also on \(m_i\).
Let \(\Gamma_\star\) be the set of polymatroids that satisfy the input
and output inequalities and all six inequalities \((\star_{ijk})\).
By Prop.~\ref{prop:chain-rule-closure}, \(\Gamma_3\subseteq\Gamma_\star\),
and by Corollary~\ref{cor:branch-cut}, \(\Gamma_\star\) contains the entropy
function of every distribution supported on the full join of an
admissible instance.
The \emph{central rule} is
\[
  \mathcal R_\star
    \defeq
  \{\,cby,\ cbdx,\ abdx,\ abdy,\ cabz,\ abdz,\ cbxz\,\}.
\]
By Table~\ref{tab:spider-tds}, every minimal free-connex decomposition
contains exactly one head of \(\mathcal R_\star\), so \(\mathcal R_\star\)
is a rule.

\begin{theorem}[Spider width]
\label{thm:spider}
\normalfont
For the profile~\eqref{eq:spider-profile},
\[
  W=W_{\Gamma_3}=W_{\Gamma_\star}=v(\mathcal R_\star)=\frac{79}{5},
  \qquad\text{whereas}\qquad
  W_{\Gamma_2}\ge16.
\]
The bound \(16\) is witnessed by a single entropy function, under which
every free-connex tree decomposition has a bag of entropy \(16\).
\end{theorem}

\noindentparagraph*{The central rule.}

\begin{lemma}[Central rule]
\label{lem:spider-central}
\normalfont
Every polymatroid that satisfies the input inequalities and
\((\star_{213})\) satisfies
\[
  3h(cby)+h(cbdx)+h(cabz)
    \le3\nu_{cb}+2\nu_{by}+\nu_{ca}+\nu_{cd}+\mu
    =79,
\]
so \(\omega(\mathcal R_\star,\Gamma_\star)\le79/5\).
Conversely, for every integer \(M\ge2\) and \(\N\defeq M^5\), some
admissible instance has no model of \(\mathcal R_\star\) of size below
\(\N^{79/5}/7\).
Hence \(v(\mathcal R_\star)=79/5\).
\end{lemma}

\begin{proof}
\noindent\textup{Upper bound.}
Here \((\star_{213})\) reads \(h(y\mid b)+h(z\mid cb)+h(x)\le\mu\).
Dropping conditioning,
\[
\begin{aligned}
  h(cby)&\le h(cb)+h(y\mid b),\\
  h(cbdx)&=h(cb)+h(d\mid cb)+h(x\mid cbd)\le h(cb)+h(d\mid c)+h(x),\\
  h(cabz)&=h(cb)+h(a\mid cb)+h(z\mid cab)\le h(cb)+h(a\mid c)+h(z\mid cb).
\end{aligned}
\]
Take the first line three times, add the other two, and apply
\((\star_{213})\) once:
\[
  3h(cby)+h(cbdx)+h(cabz)
    \le5h(cb)+2h(y\mid b)+h(a\mid c)+h(d\mid c)+\mu.
\]
Since \(2h(y\mid b)=2h(by)-2h(b)\),
\(h(a\mid c)+h(d\mid c)=h(ca)+h(cd)-2h(c)\), and
\(2h(cb)\le2h(b)+2h(c)\), the right-hand side is at most
\(3h(cb)+2h(by)+h(ca)+h(cd)+\mu\le79\).
The left-hand side puts total weight \(5\) on heads of
\(\mathcal R_\star\), so the smallest head has \(h(B)\le79/5\).
Since \(\Gamma_\star\) contains the entropy function of every
distribution supported on the full join of an admissible instance,
Lemma~\ref{lem:packing} gives \(v(\mathcal R_\star)\le79/5\).

\stepskip
\noindent\textup{Lower bound.}
Use the subtrees \(U\) of the spider with the weights \(w_U\) below.
\begin{center}
\begin{tabular}{@{}l*{9}{c}@{}}
\toprule
subtree \(U\) & \(ca\) & \(b\) & \(cd\) & \(cad\) & \(x\) & \(ax\) & \(y\) & \(z\) & \(dz\)\\
\(5w_U\)      & 2 & 21 & 27 & 10 & 2 & 1 & 19 & 2 & 16\\
\bottomrule
\end{tabular}
\end{center}
Give each \(U\) a domain \(D_U\defeq[M^{5w_U}]\) of size \(\N^{w_U}\).
A value of a variable \(v\) is a tuple \((s_U)_{U\ni v}\) with
\(s_U\in D_U\).
Each relation \(R_{uv}\) consists of the pairs of such tuples that agree on
every coordinate \(U\ni u,v\).
Every \(U\) is connected, so a tuple of values satisfies all atoms if and
only if all copies of each coordinate agree.
Hence \(J\cong\prod_UD_U\), and
\(\log_{\N}|\Pi_SJ|=\sum_{U\cap S\ne\varnothing}w_U\) for every \(S\), with the
same formula for \(|R_e|\).
In units of \(1/5\), the atoms \(ca,ax,cb,by,cd,dz\) get
\(40,15,60,40,55,55\) and the output gets \(40\).
So the instance is admissible, with equality everywhere.
The heads \(cby\), \(cbdx\), \(abdx\), \(cabz\), and \(abdz\) get \(79\),
\(abdy\) gets \(96\), and \(cbxz\) gets \(81\).
Every tuple of \(\Pi_BJ\) extends to exactly \(|J|/|\Pi_BJ|\) witnesses.
A model covers \(J\), so \(\sum_B|T_B|\,|J|/|\Pi_BJ|\ge|J|\), and some head
has \(|T_B|\ge|\Pi_BJ|/7\ge\N^{79/5}/7\).
\end{proof}

\noindentparagraph*{All rules.}

\begin{proposition}[All rules]
\label{prop:spider-all-rules}
\normalfont
Every width rule \(\mathcal R\) satisfies
\(\omega(\mathcal R,\Gamma_\star)\le79/5\).
\end{proposition}

\begin{proof}[Proof \textup{(}computer-assisted\textup{)}]
Adding heads only lowers \(\min_Bh(B)\), so it suffices to treat the
\(327\) inclusion-minimal transversals of the \(16\) decompositions of
Table~\ref{tab:spider-tds}.
For each, a dual certificate, found by linear programming, is a
nonnegative combination of the elemental Shannon inequalities, the input
and output inequalities, and the inequalities \((\star_{ijk})\) that
bounds a convex combination of the heads by \(79/5\); every certificate
was checked in exact rational arithmetic.
The bound \(79/5\) is attained by \(\mathcal R_\star\) and by one other
rule, \(\{cby,abdy,bdxy,cabz,abdz,cbxz,bdxz\}\).
\end{proof}

\noindentparagraph*{Single separations.}
The lower bound rests on a general observation: a distribution whose
output entropy is half the budget passes every single-separation test.

\begin{lemma}[Half output]
\label{lem:spider-half}
\normalfont
Let \(P\) be a distribution on the variables of any body with
\(h_P(\OutputVars)\le\mu/2\).
Then \(\lambda_{B_0,B_1}(h_P)\le\mu\) for every separation.
\end{lemma}

\begin{proof}
Let \(\recoup{P}\) be the recoupling of \(P\) across the separation.
By Prop.~\ref{prop:recoupling}\textup{(1)}, \(h_{\recoup{P}}\) is a
recoupled profile of \(h_P\).
Subadditivity and agreement on the two sides give
\[
  \lambda_{B_0,B_1}(h_P)
    \le h_{\recoup{P}}(\OutputVars)
    \le h_{\recoup{P}}(\OutputVars\cap B_0)+h_{\recoup{P}}(\OutputVars\cap B_1)
    =h_P(\OutputVars\cap B_0)+h_P(\OutputVars\cap B_1)
    \le2h_P(\OutputVars)
    \le\mu.
  \qedhere
\]
\end{proof}

\begin{lemma}[A copies distribution]
\label{lem:spider-copies}
\normalfont
Let \(U_1,\ldots,U_5\) be independent and uniform on sets of sizes
\(\N^{1}\), \(\N^{4}\), \(\N^{7}\), \(\N^{3}\), and \(\N^{1}\), and let
\(P\) be the distribution of
\[
  c=(U_1,U_3),\quad
  a=U_1,\quad
  b=U_2,\quad
  d=(U_3,U_4),\quad
  x=U_5,\quad
  y=z=(U_4,U_5).
\]
Then \(h_P\in\Gamma_2\), and every free-connex tree
decomposition has a bag \(B\) with \(h_P(B)=16\).
Moreover, \(h_P\) violates \((\star_{213})\).
\end{lemma}

\begin{proof}
The coordinate \(U_t\) is carried by the variables of its \emph{support}
\(\sigma_t\), where
\[
  \sigma_1=ca,\quad
  \sigma_2=b,\quad
  \sigma_3=cd,\quad
  \sigma_4=dyz,\quad
  \sigma_5=xyz,
\]
and has weight \(w_t\), with \((w_1,\ldots,w_5)=(1,4,7,3,1)\).
The \(S\)-marginal of \(P\) is in bijection with the tuple of the \(U_t\)
whose support meets \(S\), so by independence
\[
  h_P(S)=\sum_{t:\,\sigma_t\cap S\ne\varnothing}w_t .
\]
The atoms \(ca,ax,cb,by,cd,dz\) get \(8,2,12,8,11,11\), within the
profile.
The output gets \(h_P(\OutputVars)=w_4+w_5=4=\mu/2\), so
Lemma~\ref{lem:spider-half} gives \(h_P\in\Gamma_2\).
Also,
\(h_P(y\mid b)+h_P(z\mid cb)+h_P(x)=(8-4)+(16-12)+1=9>\mu\).

Let \(\mathcal T\) be a free-connex tree decomposition, and for each \(t\)
let \(T_t\) be the set of nodes whose bag meets \(\sigma_t\).
Each support is connected in \(G^+\), so each \(T_t\) is a subtree, and any
two supports share a variable or are joined by an edge of \(G^+\), so these
subtrees pairwise intersect.
By the Helly property of subtrees of a tree, some bag \(B\) meets all five
supports, and then \(h_P(B)=16=h_P(\Attrs)\).
\end{proof}

The witness explains why single separations fail.
The leaves carry \(U_5\) in three copies, and \(y\), \(z\), and \(d\)
share \(U_4\).
A single recoupling splits each \(U_t\) into at most two independent
copies, so it at most doubles the output entropy, from \(4\) to
\(8=\mu\).
The decomposition \(\mathcal T_{213}\) cuts at \(b\) and \(c\) together.
It splits \(U_5\) into three copies, at \(x\), \(y\), and \(z\), and
\(U_4\) into two, at \(y\) and at \(dz\).
The output entropy becomes \(3\cdot1+2\cdot3=9>\mu\), which is exactly
the violation of \((\star_{213})\).

\noindentparagraph*{Proof of Thm.~\ref{thm:spider}.}
Since \(\Gamma_3\) and \(\Gamma_\star\) contain the entropy function of
every distribution supported on the full join of an admissible instance
(Prop.~\ref{prop:td-closure}), and \(\Gamma_3\subseteq\Gamma_\star\),
\[
  W\le W_{\Gamma_3}\le W_{\Gamma_\star}\le\frac{79}{5}
\]
by Prop.~\ref{prop:spider-all-rules}.
Since \(\mathcal R_\star\) is a width rule, Lemma~\ref{lem:spider-central}
gives \(W\ge v(\mathcal R_\star)=79/5\).
The entropy function of Lemma~\ref{lem:spider-copies} lies in
\(\Gamma_2\), and under it every free-connex tree decomposition has a bag
of entropy \(16\), so~\eqref{eq:query-width} gives \(W_{\Gamma_2}\ge16\).
\qed

\noindentparagraph*{Remarks.}
The copies distribution passes every single-separation test, not only
the Shannon ones. Every inequality from one recoupling, copy-lemma
inequalities included, bounds \(h_{\recoup{P}}(\OutputVars)\) from below,
and the proof of Lemma~\ref{lem:spider-half} gives
\(h_{\recoup{P}}(\OutputVars)\le2h_P(\OutputVars)=\mu\).
Lemma~\ref{lem:spider-half} holds for every body, so every
single-separation bound is at least the bound over entropy functions with
output budget \(\mu/2\); Example~\ref{ex:star} is an instance, with
\(x=y=z\) copies.
The spider differs from the paths of App.~\ref{app:endpoint-paths} in its
branching center, which lets one witness value be copied to all three
leaves.

\begin{table}[htbp]
\caption{The \(16\) minimal free-connex tree decompositions of the
spider, as bag sets.  The bag of \(\mathcal R_\star\) in each is in bold.}
\label{tab:spider-tds}
\centering
\begin{tabular}{@{}rl@{\qquad}rl@{}}
\toprule
\# & bags & \# & bags\\
\midrule
1 & \(\mathbf{abdx},\ bdxy,\ cabd,\ dxyz\) &
9 & \(cax,\ \mathbf{cby},\ cdxy,\ dxyz\)\\
2 & \(\mathbf{abdx},\ bdxz,\ bxyz,\ cabd\) &
10 & \(cax,\ \mathbf{cby},\ cdz,\ cxyz\)\\
3 & \(\mathbf{abdy},\ adxy,\ cabd,\ dxyz\) &
11 & \(bxyz,\ cax,\ \mathbf{cbxz},\ cdz\)\\
4 & \(\mathbf{abdy},\ adyz,\ axyz,\ cabd\) &
12 & \(adxy,\ cady,\ \mathbf{cby},\ dxyz\)\\
5 & \(\mathbf{abdz},\ abxz,\ bxyz,\ cabd\) &
13 & \(adyz,\ axyz,\ cady,\ \mathbf{cby}\)\\
6 & \(\mathbf{abdz},\ abyz,\ axyz,\ cabd\) &
14 & \(axyz,\ cayz,\ \mathbf{cby},\ cdz\)\\
7 & \(bdxy,\ cax,\ \mathbf{cbdx},\ dxyz\) &
15 & \(abxz,\ bxyz,\ \mathbf{cabz},\ cdz\)\\
8 & \(bdxz,\ bxyz,\ cax,\ \mathbf{cbdx}\) &
16 & \(abyz,\ axyz,\ \mathbf{cabz},\ cdz\)\\
\bottomrule
\end{tabular}
\end{table}

%% file: figures/spider.tex
\begin{figure}[t]
\centering
\begin{tikzpicture}[
  var/.style={
    circle,
    draw=FigLine,
    fill=FigGrayFill,
    minimum size=7mm,
    inner sep=0pt,
    font=\small,
    text=FigInk,
    line width=.75pt
  },
  free/.style={
    var,
    draw=FigGreen,
    fill=FigGreenFill,
    line width=1.2pt,
    double=FigGreenFill,
    double distance=1.1pt
  },
  atom/.style={figEdge,line width=1pt}
]
  \node[var]  (c) at (0,2.8) {$c$};
  \node[var]  (a) at (-2.2,1.4) {$a$};
  \node[var]  (b) at (0,1.4) {$b$};
  \node[var]  (d) at (2.2,1.4) {$d$};
  \node[free] (x) at (-2.2,0) {\outvar{$x$}};
  \node[free] (y) at (0,0) {\outvar{$y$}};
  \node[free] (z) at (2.2,0) {\outvar{$z$}};

  \draw[atom] (c) -- node[figLabel] {$8$} (a);
  \draw[atom] (c) -- node[figLabel] {$12$} (b);
  \draw[atom] (c) -- node[figLabel] {$11$} (d);
  \draw[atom] (a) -- node[figLabel] {$3$} (x);
  \draw[atom] (b) -- node[figLabel] {$8$} (y);
  \draw[atom] (d) -- node[figLabel] {$11$} (z);

  \begin{scope}[on background layer]
    \node[
      draw=FigGold,dashed,line width=.9pt,rounded corners=9pt,
      fit=(x)(y)(z),inner sep=3pt
    ] (out) {};
  \end{scope}
  \node[font=\scriptsize,text=FigGold,anchor=west] at (out.east) {$\mu=8$};
\end{tikzpicture}
\caption{The three-armed spider of App.~\ref{app:spider}.
Edge labels are input exponents \(\nu_e\); highlighted leaves are
outputs, and the dashed outline carries the output exponent \(\mu\).}
\label{fig:spider}
\end{figure}

%% file: sections/appendix-grid.tex
\subsubsection{The \(2\times3\) Grid: Levels 3 and 4}
\label{app:grid}

The grid gives a cyclic body and a width rule whose value the
directional separator inequalities of Prop.~\ref{prop:general-cut-entropy}
do not determine.
Two further inequalities from single separations, together with one
inequality from a sequence of two crossing separations
(Thm.~\ref{thm:word-validity}), give an upper bound that matches an
explicit lower-bound construction for every output size.
In terms of Fig.~\ref{fig:hierarchy}, this rule needs level~4: at
\(\nu=\mu=1\), level~3 gives only \(11/7\), while the sequence gives the
tight \(14/9\) (Prop.~\ref{prop:grid-tree-gap}).
The width of the body itself is already determined at level~1
(see \emph{The worst rule} below), so the separation concerns a width rule
that is not the worst one.

\noindentparagraph*{Setup.}
Take the grid body with top row \(a,b,c\), bottom row \(d,e,f\), atoms
\(ab,bc,de,ef,ad,be,cf\), and outputs \(\OutputVars=\{a,f\}\)
(Fig.~\ref{fig:grid}).
The graph \(G^+\) of the body with the edge \(af\) has three minimal
triangulations, with maximal cliques
\(\{abdf,bcf,bdef\}\), \(\{abce,acef,ade\}\), and \(\{abef,ade,bcf\}\).
Consider the width rule with heads \(\{a,d,e\}\), \(\{b,c,f\}\), and
\(\{a,b,c,e\}\).
Write \(\nu=\log\N\), \(\mu=\log\OUT\), and \(\OUT=\N^{\theta}\), and let
\[
  v(\theta)\defeq\min\{1+\theta,\ (11+3\theta)/9,\ 5/3\}.
\]

\input{figures/grid}

\noindentparagraph*{Upper bound.}

\begin{proposition}[Grid rule upper bound]
\label{prop:grid-upper}
\normalfont
On every instance with relations of size at most \(\N\) and at most
\(\OUT\) outputs, the rule has a model whose heads all have size at most
\[
  \min\bigl\{\N\,\OUT,\ \N^{5/3},\ (\N^{11}\OUT^{3})^{1/9}\bigr\}
  =\N^{v(\theta)}.
\]
\end{proposition}

\begin{proof}
Let \(P\) be a distribution supported on \(J\), and let \(h\defeq h_P\).
It suffices to bound \(\min\{h(ade),h(bcf),h(abce)\}\) by each of
\(\nu+\mu\), \(5\nu/3\), and \((11\nu+3\mu)/9\).

\stepskip
\noindent\textup{First bound.}
\(h(ade)\le h(a)+h(de)\le h(af)+h(de)\le\mu+\nu\).

\stepskip
\noindent\textup{Second bound.}
Subadditivity gives \(h(bcf)\le h(b)+h(cf)\).
Submodularity gives \(h(abe)\le h(ab)+h(be)-h(b)\) and
\(h(c\mid abe)\le h(c\mid b)=h(bc)-h(b)\).
Hence
\[
  2h(bcf)+h(abce)
    \le h(ab)+h(bc)+h(be)+2h(cf)\le5\nu,
\]
so \(\min\{h(bcf),h(abce)\}\le5\nu/3\).

\stepskip
\noindent\textup{Third bound: decode the separator.}
Take the separations \((\{a,b,d,e\},\allowbreak\{b,c,e,f\})\) and
\((\{a,b,c,d,e\},\allowbreak\{c,e,f\})\), with separators \(K=\{b,e\}\) and
\(K=\{c,e\}\), and let \(g\) be a recoupled profile of \(h\) for either.
Decoding \(e\) from \(f\) and then the rest of \(K\) from \(\{a,e\}\) gives
\(g(K\mid af)\le g(e\mid f)+g(K\mid ae)=h(e\mid f)+h(K\mid ae)\), since
\(\{e,f\}\) and \(K\cup\{a\}\) each lie in one side.
Substituting into~\eqref{eq:recoupling-output} of
Lemma~\ref{lem:separator-decoding} gives
\(g(af)\ge h(a\mid e)+I_h(e;f)+h(f\mid K)\).
For \(g=h_{\recoup{P}}\), Thm.~\ref{thm:recoupling-join} gives
\(g(af)\le\mu\), so
\begin{equation}
  h(a\mid e)+I_h(e;f)+h(f\mid be)\le\mu,
  \qquad
  h(a\mid e)+I_h(e;f)+h(f\mid ce)\le\mu.
\label{eq:grid-single}
\end{equation}

\stepskip
\noindent\textup{Third bound: use two crossing cuts.}
Let \(\boldsymbol\sigma\defeq\sigma_a\sigma_b\) with
\[
  \sigma_a\defeq(\{a,d,e\},\{a,b,c,e,f\}),
  \qquad
  \sigma_b\defeq(\{a,b,d\},\{b,c,d,e,f\}),
\]
whose separators are \(\{a,e\}\) and \(\{b,d\}\), and let
\((h,g_1,g_2)\) be a \(\boldsymbol\sigma\)-chain from \(h\).
The first step makes \(d\) independent of \(bcf\) given \(ae\);
the second makes \(a\) independent of \(cef\) given \(bd\).
We will use the mixed inequality
\begin{equation}
\begin{aligned}
  4h(ade)+5h(bcf)
    \le{}&g_2(af)+2h(f)+h(ad)+2h(ae)+4h(bc)-h(ce)+h(cf)\\
       &+3h(de)-h(ef)+h(bef)+h(cef).
\end{aligned}
\label{eq:grid-sequence}
\end{equation}
Its non-atom terms are exactly those that the two decoding bounds
\eqref{eq:grid-single} will cancel.
Here is an explicit Shannon certificate.
Sum the nonnegative terms
\[
\begin{aligned}
  &I_{g_1}(a;d\mid bcef),\ I_{g_1}(a;d\mid e),\ I_{g_1}(a;e\mid bcdf),\
   2I_{g_1}(a;e\mid d),\ I_{g_1}(b;d),\\
  &I_{g_1}(b;f\mid c),\ I_{g_1}(c;d\mid b),\ I_{g_1}(d;e\mid bcf),\
   g_1(e\mid abcdf)\ \ge0,\\
  &I_{g_2}(a;c\mid bd),\ I_{g_2}(a;d),\ I_{g_2}(a;e\mid bcf),\
   I_{g_2}(b;c\mid ef),\ I_{g_2}(b;f\mid acd),\ 2I_{g_2}(b;f),\\
  &I_{g_2}(c;e),\ I_{g_2}(c;f\mid ad),\ 2I_{g_2}(c;f\mid b),\
   I_{g_2}(d;e\mid abcf),\ I_{g_2}(d;f\mid a)\ \ge0
\end{aligned}
\]
and subtract the two zero terms
\(I_{g_1}(ade;abcef\mid ae)\) and \(I_{g_2}(abd;bcdef\mid bd)\).
Replace \(g_2(S)\) by \(g_1(S)\) for every \(S\) inside a side of
\(\sigma_b\), and then \(g_1(S)\) by \(h(S)\) for every \(S\) inside a side
of \(\sigma_a\).
The resulting sum is exactly the right-hand side minus the left-hand
side of~\eqref{eq:grid-sequence}.

\stepskip
\noindent\textup{Third bound: cancel the non-atom terms.}
For the actual two-step recoupling,
Thm.~\ref{thm:word-validity} gives \(g_2(af)\le\mu\).
Adding the two decoding bounds~\eqref{eq:grid-single}
to~\eqref{eq:grid-sequence} cancels every term outside the atoms:
\[
  4h(ade)+5h(bcf)
    \le3\mu+4h(bc)+3h(de)+h(ad)+h(be)+h(cf)+h(ef)
    \le11\nu+3\mu.
\]
Hence \(9\min\{h(ade),h(bcf)\}\le11\nu+3\mu\).

\stepskip
All three bounds hold for every distribution supported on \(J\), so
Lemma~\ref{lem:packing} gives one model whose heads have size at most the
minimum of the three.
\end{proof}

The separations \(\sigma_a\) and \(\sigma_b\) cross: neither side of one
lies in a side of the other, so no tree decomposition has both as tree
edges, which is why the proof uses a sequence.

\noindentparagraph*{Lower bound.}
The constructions combine product instances with one arithmetic instance.
All of them use \emph{fiber counting}: if, for a head \(B\), all fibers
of \(\Pi_B\) on \(J\) have the same size, then a tuple of \(T_B\) covers a
\(1/|\Pi_BJ|\) fraction of \(J\).
If this holds for all three heads, a model covers \(J\) only if
\(\sum_B|T_B|/|\Pi_BJ|\ge1\), so some head has at least \(|\Pi_BJ|/3\)
tuples.
Equal fibers are preserved by the tensor product of instances, in which
each variable takes pairs of values: relation sizes, output sizes, full
joins, and projections all multiply.

\emph{Product instances.}
Fix sets \(W_1,\ldots,W_r\) of variables, each connected by atoms inside
it, and an integer \(q\ge1\).
Give each \(W_i\) an independent coordinate in \([q]\), let each variable
take the tuple of the coordinates of the sets that contain it, and let
each relation consist of the pairs that arise from a common choice of
coordinates.
The atoms inside \(W_i\) force all copies of its coordinate to agree, so
\(J\cong[q]^r\).
For a set \(S\) of variables, let \(r_S\) be the number of sets \(W_i\)
meeting \(S\).
Then \(|R_e|=q^{r_e}\), the output has \(q^{r_{\OutputVars}}\) values, and
every head \(B\) has \(|\Pi_BJ|=q^{r_B}\) with equal fibers.

\emph{An arithmetic instance.}
Let \(M\) be odd, and let \(A\subseteq\{0,\ldots,\lfloor(M-1)/2\rfloor\}\)
contain no three-term arithmetic progression, with \(|A|=M^{1-o(1)}\)
\cite{Behrend1946}.
Since \(2\) is invertible modulo \(M\) and elements of \(A\) are below
\(M/2\), a relation \(\alpha+\gamma=2\beta\) in \(\mathbb Z_M\) with
\(\alpha,\beta,\gamma\in A\) forces \(\alpha=\beta=\gamma\).
Over \(\mathbb Z_M\), let \(R_{bc}\) and \(R_{de}\) be the diagonal, and
\[
\begin{gathered}
  R_{ab}\defeq\{(a,b):b-a\in A\},\qquad
  R_{be}\defeq\{(b,e):e-b\in A\},\qquad
  R_{cf}\defeq\{(c,f):c-f\in A\},\\
  R_{ad}\defeq\{(a,d):d-a\in2A\},\qquad
  R_{ef}\defeq\{(e,f):e-f\in2A\}.
\end{gathered}
\]
In the join, \(c=b\) and \(d=e\).
Write \(b-a=\alpha\) and \(e-b=\beta\); then \(e-a=\alpha+\beta\in2A\), so
\(\alpha=\beta\).
Likewise \(c-f\in A\) and \(e-f=(e-b)+(b-f)\in2A\) force \(b-f=\alpha\).
Hence
\[
  J=\{(b-\alpha,\,b,\,b,\,b+\alpha,\,b+\alpha,\,b-\alpha):
     b\in\mathbb Z_M,\ \alpha\in A\},
\]
with \(|J|=M|A|\) and output \(\{(a,a)\}\) of size \(M\).
Each head is injective on \(J\): \(ade\) determines \(\alpha=(e-a)/2\) and
\(b=a+\alpha\), while \(bcf\) and \(abce\) contain \(b\) and \(a=b-\alpha\).
The relations have size \(M\) or \(M|A|\le M^2\).

\begin{proposition}[Grid rule lower bound]
\label{prop:grid-lower}
\normalfont
For every \(\theta\in[0,2]\) and \(\varepsilon>0\), there are instances with
arbitrarily large \(\N\), relations of size at most \(\N\), and at most
\(\N^\theta\) outputs, on which every model of the rule has a head with at
least \(\N^{v(\theta)-\varepsilon}\) tuples.
\end{proposition}

\begin{proof}
Use three instances, each with equal fibers for the three heads.
\begin{itemize}
  \item \(I_0(q)\): the product instance with sets \(\{b,e\}\), \(\{c\}\),
    \(\{d\}\).
    Every atom meets at most two sets, the output meets none, and every head
    meets two, so \(\N=q^2\), one output, and heads of size \(q^2\).
  \item \(I_1(M)\): the arithmetic instance tensored with \(I_0(M)\).
    Every relation has size at most \(M^3\), with equality for \(bc\) and
    \(de\), the output has \(M\) values, and every head has equal fibers and
    image of size \(M^3|A|\).
  \item \(I_2(q)\): the product instance with sets \(\{a\}\), \(\{a,b\}\),
    \(\{c\}\), \(\{d\}\), \(\{b,e\}\), \(\{f\}\), \(\{e,f\}\).
    Every atom meets exactly three sets, the output meets four, and every
    head meets five, so \(\N=q^3\), \(q^4\) outputs, and heads of size
    \(q^5\).
\end{itemize}
For \(s\ge0\), tensor \(I_1(M)\) with \(I_2(q)\), \(q\approx M^s\).
Up to the factor \(|A|/M=M^{-o(1)}\) and rounding, this gives
\(\N=M^{3+3s}\), \(M^{1+4s}\) outputs, and a head of size \(M^{4+5s}\):
\[
  \theta=\frac{1+4s}{3+3s},
  \qquad
  \text{value}=\frac{4+5s}{3+3s}=\frac{11+3\theta}{9}.
\]
As \(s\) ranges over \([0,\infty)\), \(\theta\) covers \([1/3,4/3)\).
Tensoring \(I_0(q)\), \(q\approx M^s\), with \(I_1(M)\) instead gives
\(\N=M^{3+2s}\), \(M\) outputs, and heads of size \(M^{4+2s}\), so
\(\theta=1/(3+2s)\) and the value is \(1+\theta\), covering \((0,1/3]\).
The instance \(I_0\) covers \(\theta=0\), and \(I_2\) alone covers
\(\theta\ge4/3\) with value \(5/3\), since it has at most
\(\N^{4/3}\le\N^\theta\) outputs.
For a given \(\theta\), choose \(s\) with \(\theta(s)\) slightly below
\(\theta\), so that rounding and the factor \(M^{-o(1)}\) cost at most
\(\varepsilon\) in the exponent for large \(M\).
\end{proof}

Propositions~\ref{prop:grid-upper} and~\ref{prop:grid-lower} determine the
worst-case model size of this rule:
it is \(\N^{v(\theta)\pm o(1)}\) for every \(\theta\in[0,2]\).
The arithmetic instance is the only non-product ingredient, and it is
needed for every \(0<\theta<4/3\): a linear program over product
instances reaches only
\(\min\{1+\theta/2,5/3\}\).

At \(\theta=1\), the next proposition shows that level~3, which imposes
Prop.~\ref{prop:td-closure} for every tree decomposition, gives only
\(11/7\).

\begin{proposition}[A certified gap against all tree closures]
\label{prop:grid-tree-gap}
\normalfont
At \(\nu=\mu=1\), the level-3 bound \(\omega(\mathcal B,\Gamma_3)\) of the
grid rule \(\mathcal B\) is \(11/7\), while the sequence of
Prop.~\ref{prop:grid-upper} gives \(14/9\), a strict improvement of
\(1/63\).
\end{proposition}

\begin{proof}
\noindent\textup{Nonredundant tree decompositions suffice.}
For a polymatroid \(g\), the \emph{tree gap}
\(D_{\mathcal T}(g)\defeq\sum_{B\in\mathcal T}g(B)-\sum_{\tau}g(K_\tau)-g(\Attrs)\)
splits at any tree edge \(\tau\) into the gaps of the two subtrees plus
\(I_g(U_\tau;V_\tau\mid K_\tau)\), all nonnegative; so it vanishes exactly
when every edge independence holds.
If a bag lies in a neighboring bag, contracting the edge between them
removes a bag term and an equal separator term, so \(D_{\mathcal T}\) is
unchanged, and agreement on the larger bag implies agreement on the
smaller.
So every tree decomposition can be replaced by a nonredundant one with the
same \(\mathcal T\)-profiles, and the bags of a nonredundant tree
decomposition are the maximal cliques of a chordal supergraph of the body.
The body has \(8\) non-edges, so there are \(2^8\) supergraphs; \(76\) of
them are chordal, with \(84\) tree decompositions on their maximal cliques.

\stepskip
\noindent\textup{The exact certificates.}
For the lower bound \(11/7\), there is a rational polymatroid \(h\) with
input and output entropies at most one and every head entropy at least
\(11/7\), together with, for each of the \(84\) tree decompositions
\(\mathcal T\), a \(\mathcal T\)-profile of \(h\) with output entropy at
most one; hence \(\lambda_{\mathcal T}(h)\le1\) for every tree
decomposition.
For the upper bound, a rational dual combination of the Shannon,
agreement, and tree-independence constraints bounds the smallest head by
\(11/7\).
Both certificates were found by linear programming and checked in exact
rational arithmetic.
Finally, Prop.~\ref{prop:grid-upper} gives \(14/9\), and
\(11/7-14/9=1/63>0\).
\end{proof}

\noindentparagraph*{The worst rule.}
The rule above is not the hardest width rule for this body: the width is
\(\min\{1+\theta,2\}\), and Shannon inequalities with the input and
output inequalities already give it, at level~1.
For the upper bound, the free-connex tree decomposition
\(ade\)--\(abef\)--\(bcf\) satisfies
\[
  h(ade)\le h(a)+h(de),
  \qquad
  h(bcf)\le h(bc)+h(f),
  \qquad
  h(abef)\le h(af)+h(be),
\]
which bound every bag by \(\nu+\mu\), and \(h(ade)\le h(ad)+h(de)\),
\(h(bcf)\le h(bc)+h(cf)\), \(h(abef)\le h(ab)+h(ef)\), which bound it by
\(2\nu\).
For the matching lower bound, take the width rule with heads \(abef\),
\(acef\), \(bdef\) and, for \(\theta\le1\), the product instance with sets
\(\{a,d\}\), \(\{b,c\}\), \(\{f\}\) of \(\N^{\theta/2}\) values and \(\{e\}\)
of \(\N^{1-\theta/2}\) values.
Every atom has at most \(\N\) tuples, there are \(\N^{\theta}\) outputs,
\(|J|=\N^{1+\theta}\), and every head is injective on \(J\); for
\(\theta\ge1\) the instance at \(\theta=1\) applies.
Thus, on this body, the separator inequalities and sequences of
separations matter only for width rules below the worst one.

%% file: figures/grid.tex
\begin{figure}[t]
\centering
\begin{tikzpicture}[
  var/.style={
    circle,
    draw=FigLine,
    fill=FigGrayFill,
    minimum size=7mm,
    inner sep=0pt,
    font=\small,
    text=FigInk,
    line width=.75pt
  },
  free/.style={
    var,
    draw=FigGreen,
    fill=FigGreenFill,
    line width=1.2pt,
    double=FigGreenFill,
    double distance=1.1pt
  },
  atom/.style={figEdge,line width=1pt}
]
  \node[free] (a) at (0,1.5) {\outvar{$a$}};
  \node[var]  (b) at (1.8,1.5) {$b$};
  \node[var]  (c) at (3.6,1.5) {$c$};
  \node[var]  (d) at (0,0) {$d$};
  \node[var]  (e) at (1.8,0) {$e$};
  \node[free] (f) at (3.6,0) {\outvar{$f$}};

  \draw[atom] (a)--(b) (b)--(c);
  \draw[atom] (d)--(e) (e)--(f);
  \draw[atom] (a)--(d) (b)--(e) (c)--(f);

  \begin{scope}[on background layer]
    \node[
      draw=FigBlue,dashed,line width=.9pt,rounded corners=9pt,
      minimum width=33mm,minimum height=10.5mm,rotate=39.8
    ] at (0.9,0.75) {};
    \node[
      draw=FigGold,dashed,line width=.9pt,rounded corners=9pt,
      minimum width=10.5mm,minimum height=25mm
    ] at (1.8,0.75) {};
  \end{scope}
  \node[font=\scriptsize,text=FigBlue] at (-0.8,0.2) {$K_1$};
  \node[font=\scriptsize,text=FigGold] at (2.55,0.75) {$K_2$};
\end{tikzpicture}
\caption{The \(2\times3\) grid. Highlighted vertices are outputs;
dashed outlines mark the separators \(K_1=\{b,d\}\) and \(K_2=\{b,e\}\).}
\label{fig:grid}
\end{figure}

%% file: sections/staged-evaluation.tex
\section{An Algorithm for Evaluating Acyclic Queries}
\label{sec:general-acyclic}

In this section, we present a join algorithm for every acyclic query with arbitrary relation sizes.
For the algorithmic analysis in this section and in Secs.~\ref{sec:acyclic-equal}
and~\ref{sec:endpoint-paths}, fix a connected
acyclic query \(\varphi\) and an instance \(\mathcal I\) whose relations have at most \(\N\) tuples each, and whose full join \(J\) is nonempty.
Fix \(n>1\) and write \(|R_e|=n^{\nu_e}\) for each atom \(e\)
and \(\OUT=n^\mu\).
For a set \(\mathcal U\) of atoms, \(\operatorname{var}(\mathcal U)\) is the set of their
variables.
A \emph{subinstance} has a relation \(R'_e\subseteq R_e\) for every atom,
and its full join \(J'\defeq\bigjoin_eR'_e\subseteq J\). It is \emph{fully
reduced} if every tuple of every \(R'_e\) lies in \(\Pi_eJ'\), which the
Yannakakis algorithm~\cite{Yannakakis1981} can compute in linear time.

\subsection{Lossless Sets and Admissible Decompositions}
\label{sec:decompositions}

\noindentparagraph*{Lossless sets.}
A nonempty set \(\mathcal U\) of atoms is \emph{lossless} if every fully reduced
instance satisfies $\bigjoin_{e\in \mathcal U}R_e=\Pi_{\operatorname{var}(\mathcal U)}J$; its \emph{interface} \(I(\mathcal U)\) consists of the output variables in
\(\operatorname{var}(\mathcal U)\) and the variables that \(\mathcal U\) shares with atoms
outside \(\mathcal U\). After a full reduction, every single atom is lossless, and so is
every set \(\mathcal U\) whose atoms form a connected subtree of some join tree
of the body~\cite{Yannakakis1981}.

\noindentparagraph*{Admissible decompositions.}
Let \(\mathcal T\) be a rooted tree decomposition in which each atom is
assigned to one bag that contains it. For a bag \(B\), let \(\Edges_B\) be the set of atoms assigned to \(B\), and
\(\mathcal U_B\) the set of atoms assigned to the subtree of \(B\).
The children \(B_1,\ldots,B_m\) of \(B\) with
\(\mathcal U_{B_i}\ne\varnothing\) are its \emph{active} children, so
that \(\mathcal U_B\) is the disjoint union of \(\Edges_B,\mathcal U_{B_1},\ldots,\mathcal U_{B_m}\), and the root
has \(\mathcal U_B=\Edges\).
The \emph{core} of \(B\) is
\(B^\circ\defeq\operatorname{var}(\Edges_B)\cup\bigcup_iI(\mathcal U_{B_i})\), and the
\emph{local hypergraph} of \(B\) has the vertices \(B^\circ\) and the edges
\(\Edges_B\) and \(I(\mathcal U_{B_1}),\ldots,I(\mathcal U_{B_m})\).

\begin{definition}[Admissible decomposition]
\label{def:admissible}
A decomposition \(\mathcal T\) is \emph{admissible} if for every bag \(B\), $(i)$ \(\mathcal U_B\) is lossless whenever it is nonempty, and $(ii)$ its local hypergraph is acyclic.
\end{definition}

The \emph{join} of \(B\) merges its atoms and the tables of its active
children,
\[
  M_B\defeq\Bigl(\bigjoin_{e\in \Edges_B}R'_e\Bigr)\Join\Bigl(\bigjoin_{i=1}^mT_{\mathcal U_{B_i}}\Bigr),
\]
where \(R'_e\) are the relations of a fully reduced subinstance with
full join \(J'\), and \(T_{\mathcal U_{B_i}}\) is a relation on
\(I(\mathcal U_{B_i})\), the table built at \(B_i\).
\emph{Building} \(B\), once its children are built, computes \(M_B\) and
the table
\(T_{\mathcal U_B}\defeq\Pi_{I(\mathcal U_B)}M_B\).  This is well defined, since
\(I(\mathcal U_B)\subseteq B^\circ\).

\begin{propositionrep}
\label{prop:admissible}
\normalfont
Let \(\mathcal T\) be an admissible decomposition, and \(B\) a bag
with active children \(B_1,\ldots,B_m\).
\begin{enumerate}
\item[(a)] For a fully reduced subinstance with full join \(J'\), if
  \(T_{\mathcal U_{B_i}}=\Pi_{I(\mathcal U_{B_i})}J'\) for every \(i\), then
  \(M_B=\Pi_{B^\circ}J'\), and hence \(T_{\mathcal U_B}=\Pi_{I(\mathcal U_B)}J'\).
\item[(b)] \(|M_B|\) can be computed in time linear in the sizes of
  the relations \(R'_e\) \((e\in \Edges_B)\) and the tables \(T_{\mathcal U_{B_i}}\), and
  \(M_B\) can be built in time linear in these sizes and
  \(|M_B|\).
\end{enumerate}
\end{propositionrep}

\begin{appendixproof}
(a) A variable of \(\operatorname{var}(\mathcal U_{B_i})\setminus I(\mathcal U_{B_i})\) is not an
output and occurs only in atoms of \(\mathcal U_{B_i}\), so it lies neither in
\(\operatorname{var}(\Edges_B)\) nor in \(I(\mathcal U_{B_j})\subseteq\operatorname{var}(\mathcal U_{B_j})\)
for \(j\ne i\).  Hence \(\operatorname{var}(\mathcal U_{B_i})\cap B^\circ=I(\mathcal U_{B_i})\), and
\(\operatorname{var}(\mathcal U_B)\) is the disjoint union of \(B^\circ\) and the
sets \(\operatorname{var}(\mathcal U_{B_i})\setminus I(\mathcal U_{B_i})\).
Every atom of \(\Edges_B\) and every \(I(\mathcal U_{B_i})\) lies in \(B^\circ\), and
the relations and tables are projections of \(J'\), so
\(\Pi_{B^\circ}J'\subseteq M_B\).  Conversely, let \(t\in M_B\).
Its restriction to \(I(\mathcal U_{B_i})\) is the restriction of some
\(\xi_i\in J'\).  Let \(\zeta\) agree with \(t\) on \(B^\circ\) and with
\(\xi_i\) on \(\operatorname{var}(\mathcal U_{B_i})\setminus I(\mathcal U_{B_i})\); these sets
partition \(\operatorname{var}(\mathcal U_B)\).  Every atom of \(\Edges_B\) sees \(t\),
and every atom of \(\mathcal U_{B_i}\) sees \(\xi_i\), which agrees with \(t\) on
\(\operatorname{var}(\mathcal U_{B_i})\cap B^\circ=I(\mathcal U_{B_i})\).  So \(\zeta\) lies in
\(\bigjoin_{e\in \mathcal U_B}R'_e\), which is \(\Pi_{\operatorname{var}(\mathcal U_B)}J'\)
because \(\mathcal U_B\) is lossless, and \(t=\Pi_{B^\circ}\zeta\) lies in
\(\Pi_{B^\circ}J'\).  Finally \(I(\mathcal U_B)\subseteq B^\circ\), so
\(T_{\mathcal U_B}=\Pi_{I(\mathcal U_B)}M_B=\Pi_{I(\mathcal U_B)}J'\).

(b) The schemas of the relations joined in \(M_B\) are the edges of the
local hypergraph, which is acyclic.  So the Yannakakis
algorithm~\cite{Yannakakis1981} computes \(|M_B|\) in time linear in its
inputs, by a full reducer followed by counting along a join tree, and
builds \(M_B\) in time linear in its inputs and \(|M_B|\).
\end{appendixproof}

\begin{lemmarep}[Minimal decompositions are admissible]
\label{lem:minimal-admissible}
\normalfont
\looseness=-1
Let \(\mathcal T\) be a minimal free-connex tree
decomposition rooted at a bag that contains \(\OutputVars\), and assign
every atom to a bag of \(\mathcal T\) that contains it.
Then \(\mathcal T\) is admissible.
\end{lemmarep}

\begin{appendixproof}
\input{sections/appendix-general-algorithm}
\end{appendixproof}

We note that both conditions can
fail without minimality!  If a bag \(\{a,b,c\}\) carrying \(R(a,b)\) and
\(S(b,c)\) hangs below a bag carrying \(T(a,b,c)\), then \(\{R,S\}\) is
not lossless: \(R\Join S\) can have tuples that are not in \(T\).  If a
bag \(\{a,b,c\}\) sits below the bag of an atom \(W(a,b,c,d)\) and has
three children whose interfaces are \(\{a,b\}\), \(\{b,c\}\), and
\(\{a,c\}\), its local hypergraph is a triangle.
Admissible decompositions that are not minimal include the augmented join
trees of Sec.~\ref{sec:acyclic-decompositions}.

\subsection[Cuts and Bucketing]{Cuts and Bucketing}
\label{sec:frontier-cuts}

A \emph{branch} is a nonempty set \(\mathcal U\) of atoms whose \emph{root}
\(K_{\mathcal U}\defeq\operatorname{var}(\mathcal U)\cap\operatorname{var}(\Edges\setminus \mathcal U)\)
lies in one atom.  For example, the atoms below a node \(B\) of a
rooted join tree form a branch whose root is the separator of \(B\) with
its parent.
Its \emph{interior} is \(C_{\mathcal U}\defeq\operatorname{var}(\mathcal U)\setminus K_{\mathcal U}\).
Every variable of \(C_{\mathcal U}\) occurs only in atoms of \(\mathcal U\).
Here a branch is a set of atoms. The branch of
Sec.~\ref{sec:branch-cuts}, a set of variables, corresponds to its
interior \(C_{\mathcal U}\), with separator \(K_{\mathcal U}\).
A \emph{cut} \(\gamma\) consists of a nonempty set \(o_\gamma\) of
outputs that lies in one atom, its \emph{root term}, and pairwise disjoint
branches \(\mathcal U_1,\ldots,\mathcal U_m\), with \(m\ge1\), such that
\(o_\gamma\cap C_{\mathcal U_i}=\varnothing\) and
\(A_i\defeq\OutputVars\cap C_{\mathcal U_i}\) is nonempty for every \(i\).  Write \(K_i\defeq K_{\mathcal U_i}\)
(Fig.~\ref{fig:staged-cut}).

\begin{lemmarep}[Cut inequality]
\label{lem:general-cut}
\normalfont
For every cut \(\gamma\), every distribution \(P\) supported on \(J\)
satisfies
\[
  h_P(o_\gamma)+\sum_{i=1}^mh_P(A_i\mid K_i)\le\log\OUT .
\]
\end{lemmarep}

\begin{appendixproof}
A variable of \(C_{\mathcal U_i}\) occurs only in atoms of \(\mathcal U_i\), and the branches
are disjoint, so the interiors are pairwise disjoint, and no root
\(K_j\) meets an interior \(C_{\mathcal U_i}\) with \(i\ne j\).
Let \(\mathcal T\) have the root bag
\(\Attrs\setminus\bigcup_iC_{\mathcal U_i}\) and the children
\(V_i\defeq\operatorname{var}(\mathcal U_i)=C_{\mathcal U_i}\cup K_i\).
An atom of \(\mathcal U_i\) lies in \(V_i\), and every other atom misses all
interiors, so it lies in the root bag.
A variable in two bags lies in a root \(K_i\), which lies in \(V_i\) and
in the root bag.  So \(\mathcal T\) is a tree decomposition of the body,
and cutting below its children gives the branches \(C_{\mathcal U_i}\) with
separators \(K_i\).
Corollary~\ref{cor:branch-cut} gives
\(h_P(\OutputVars\setminus\bigcup_iC_{\mathcal U_i})
 +\sum_ih_P(A_i\mid K_i)\le\log\OUT\),
and \(h_P(o_\gamma)\le h_P(\OutputVars\setminus\bigcup_iC_{\mathcal U_i})\), since
\(o_\gamma\) misses every interior.
\end{appendixproof}

Lemma~\ref{lem:general-cut} is simply a branch cut of
Sec.~\ref{sec:branch-cuts} with a weaker root term.
It bounds a sum for each distribution. However, two
distributions may split the budget \(\log\OUT\) between its terms
differently, so no relation guards it.
Bucketing splits the instance so that, in each bucket, the root term and
the conditional terms are bounded separately, for all distributions at once, up to a factor
of~\(2\).

\looseness=-1
Let \(\gamma\) be a cut, and let \(J'\) be the
full join of a fully reduced instance.
For \(\kappa\in\Pi_{K_i}J'\), let \(\deg_{A_i\mid K_i}(\kappa)\) be the number of
values of \(A_i\) that occur with \(\kappa\) in \(J'\), and for
\(u\in\Pi_{o_\gamma}J'\), let \(m(u)\) be the largest product
\(\prod_i\deg_{A_i\mid K_i}(\Pi_{K_i}\xi)\) over the \(\xi\in J'\) with
\(\Pi_{o_\gamma}\xi=u\).
\emph{Bucketing} \(\gamma\) computes every \(m(u)\), and splits the
instance into one subinstance, its \emph{bucket}~\(j\), for each \(j\ge0\), which keeps, in every
atom that contains \(o_\gamma\), the tuples whose value \(u\) of \(o_\gamma\) has
\(2^j\le m(u)<2^{j+1}\), and is fully reduced. Let \(J'_j\) be its full
join.
Given the projections \(\Pi_{K_i\cup A_i}J'\), which give the degrees,
computing every \(m(u)\) takes linear time: each \(K_i\) lies in an atom, so one pass of
max-product aggregation over a join tree rooted at an atom that contains
\(o_\gamma\), with the weight \(\deg_{A_i\mid K_i}\) on the tuples of the atom that contains
\(K_i\), gives for every tuple of the root the largest product over the
witnesses through it, and grouping these by their value of \(o_\gamma\) gives
every \(m(u)\).  Each bucket is then fully reduced in time linear in
the instance.

\begin{lemmarep}[Bucketing a cut]
\label{lem:bucket}
\normalfont
\begin{enumerate}
\item[(a)] The joins \(J'_j\) partition \(J'\), and \(J'_j\) is empty
  unless \(2^j\le|\Pi_{\OutputVars}J'|\).
\item[(b)] For every \(j\) and every fully reduced subinstance whose full
  join \(J''\) lies in \(J'_j\), \(|\Pi_{o_\gamma}J''|\cdot2^j\le|\Pi_{\OutputVars}J'|\),
  and every distribution supported on \(J''\) satisfies
  \(\sum_ih(A_i\mid K_i)<(j+1)\log2\).
\end{enumerate}
\end{lemmarep}

\begin{appendixproof}
We first show \(\sum_{u\in\Pi_{o_\gamma}J'}m(u)\le|\Pi_{\OutputVars}J'|\).
Fix \(u\), and let \(\xi\in J'\) attain \(m(u)\).
Each of the \(\deg_{A_i\mid K_i}(\Pi_{K_i}\xi)\) values \(a_i\) of \(A_i\) occurs in
some \(\eta_i\in J'\) that agrees with \(\xi\) on \(K_i\).
Let \(\zeta\) agree with \(\eta_i\) on each interior \(C_{\mathcal U_i}\) and with
\(\xi\) elsewhere.  The interiors are disjoint, an atom of \(\mathcal U_i\) lies in
\(C_{\mathcal U_i}\cup K_i\), where \(\zeta\) agrees with \(\eta_i\), and every
other atom misses all interiors, where \(\zeta\) agrees with \(\xi\).  So
\(\zeta\in J'\), with value \(u\) on \(o_\gamma\) and \(a_i\) on \(A_i\).
The set \(o_\gamma\) misses the sets \(A_i\), so different choices of \(u\) and of
the \(a_i\) give different outputs.

(a) Since \(o_\gamma\) lies in an atom, \(J'_j\) consists of the witnesses of
\(J'\) whose value \(u\) of \(o_\gamma\) has \(2^j\le m(u)<2^{j+1}\).  A value
\(u\) of \(o_\gamma\) lies on a witness \(\xi\), and
\(\deg_{A_i\mid K_i}(\Pi_{K_i}\xi)\ge1\), so \(m(u)\ge1\), and \(u\) has exactly one
bucket.  By the bound above, \(m(u)\le|\Pi_{\OutputVars}J'|\).

(b) Every value \(u\) of \(o_\gamma\) in \(J''\) has \(m(u)\ge2^j\), so the bound
above gives \(|\Pi_{o_\gamma}J''|\cdot2^j\le\sum_um(u)\le|\Pi_{\OutputVars}J'|\).
Let \(\deg''_{A_i\mid K_i}\) be the degrees in \(J''\); they are at most those in
\(J'\), since \(J''\subseteq J'\).
Given \(\Pi_{K_i}\xi=\kappa\), the set \(A_i\) takes at most
\(\deg''_{A_i\mid K_i}(\kappa)\) values on \(J''\), so every distribution supported on
\(J''\) has \(h(A_i\mid K_i)\le\mathbb E\log\deg''_{A_i\mid K_i}(\Pi_{K_i}\xi)\).
Summing over \(i\), the right-hand side is at most
\(\mathbb E\log m(\Pi_{o_\gamma}\xi)\), and \(m(\Pi_{o_\gamma}\xi)<2^{j+1}\) for every
\(\xi\in J''\subseteq J'_j\).
\end{appendixproof}

So in every bucket, and in every later subinstance of it, the number of
values of \(o_\gamma\) and the product of the degrees are bounded separately.
Bucketing does not make the degrees uniform; they get only an upper
bound, and that is all the analysis uses.

\input{figures/staged-cut}

\subsection{The Algorithm}
\label{sec:algorithm}

The algorithm splits the database into \emph{parts}.  Each part \(\partD\) is a fully reduced subinstance with full
join \(J_{\partD}\) and relations \(R^{\partD}_e\), which play the roles of \(J'\)
and \(R'_e\) in Secs.~\ref{sec:decompositions}
and~\ref{sec:frontier-cuts}.  It carries a table \(T_{\mathcal U}\) for
every \emph{built} lossless set \(\mathcal U\), and a recorded bucket \(j_\gamma\)
for every cut \(\gamma\) bucketed on the way to it.
Every single atom \(\{e\}\) is built from the start, with
\(T_{\{e\}}\defeq\Pi_{I(\{e\})}R^{\partD}_e\).
Tables are indexed by sets of atoms, so a set \(\mathcal U_B\) that occurs at
several bags, or in several decompositions of \(\mathcal D\), is built
once.
A bag \(B\) of a decomposition in \(\mathcal D\) with
\(\mathcal U_B\ne\varnothing\) is a \emph{frontier} if \(\mathcal U_B\) is not built and
\(\mathcal U_{B_1},\ldots,\mathcal U_{B_m}\) are.
A part is \emph{complete} once \(\Edges\) is built.
A part that is not complete has a frontier in every decomposition: start
at the root, where \(\mathcal U_B=\Edges\) is not built, and move to an active
child whose set is not built as long as there is one.
A cut is \emph{guarded} once all its branches are built; they are then
lossless, since every built set is a single atom or a set \(\mathcal U_B\) of an
admissible decomposition.
Every table of a part \(\partD\) is exact, \(T_{\mathcal U}=\Pi_{I(\mathcal U)}J_{\partD}\), and every
join \(M_B\) built in \(\partD\) equals \(\Pi_{B^\circ}J_{\partD}\), by
Prop.~\ref{prop:admissible}(a) and induction on the builds
(Lemma~\ref{lem:general-exact} in the appendix).

\noindentparagraph*{The frontier rule.}
The frontiers of all decompositions are the heads of the part's
\emph{frontier rule}
\[
  \bigvee_{B}M_B(x_{B^\circ})
  \quad\leftarrow\quad
  \bigwedge_eR^{\partD}_e(x_e)\wedge\bigwedge_{\text{built }\mathcal U}T_{\mathcal U}(x_{I(\mathcal U)}),
\]
whose body joins to \(J_{\partD}\).
As \textsf{PANDA}~\cite{AboKhamisNgoSuciu2017} does for a disjunctive
rule, the algorithm splits the part by degree constraints guarded by the
body, from the uniform labels and the guarded cuts, and fills one head
exactly in each piece; different pieces may fill different heads.

\noindentparagraph*{Bucketing in a part.}
A guarded cut \(\gamma\) is bucketed in a part \(\partD\) as in
Sec.~\ref{sec:frontier-cuts}, with \(J'=J_{\partD}\) and the projections
\(\Pi_{K_i\cup A_i}J_{\partD}\) read off the exact tables \(T_{\mathcal U_i}\), since
\(K_i\cup A_i\mathrel{=}I(\mathcal U_i)\).
The part is replaced by its nonempty sub-parts, which partition \(J_{\partD}\)
(Lemma~\ref{lem:bucket}(a)).
Each sub-part has the same built sets, rebuilds their tables in the order
in which they were built, each with the bag that built it, and records
\(j_\gamma\defeq j\).

\noindentparagraph*{Preprocessing.}
The algorithm first applies a full reducer, and then uniformizes the
degrees of the input.
For each atom \(e\), nonempty \(S\subsetneq e\), and \(a\in\Pi_SR_e\),
let \(\deg_{R_e}(a)\) be the number of tuples in \(R_e\) whose restriction
to \(S\) is \(a\). Assign \(a\) the \emph{label}
\(\lfloor\log_2\deg_{R_e}(a)\rfloor\).
For every assignment \(\mathbf b\) of a label to each such pair
\((e,S)\), the \emph{uniform part} of \(\mathbf b\) keeps in each \(R_e\)
the tuples \(t\) such that \(\Pi_St\) has the label \(\mathbf b(e,S)\) for
every \(S\), and is fully reduced.
A witness lies in its full join exactly when its projections carry
the labels \(\mathbf b\), so these full joins partition \(J\).
There are at most \((1+\log_2\N)^{O(1)}\) assignments.
Every nonempty uniform part is a part, in which only the single atoms are
built and no cut is bucketed.

\noindentparagraph*{The main loop.}
As long as some part is not complete, the algorithm takes such a part and
\begin{enumerate}
\item[(a)] buckets the guarded cuts that have not
  been bucketed on the way to the part;
\item[(b)] computes \(|M_B|\) for every frontier \(B\) of the resulting
  parts, and in each of them builds a frontier whose join is smallest.
\end{enumerate}
Each complete part outputs its table \(T_{\Edges}\), and the algorithm
returns the union of all outputs. Correctness does not depend on which frontier step~(b) builds,
and since the degrees are computed and bucketed, the algorithm needs no
threshold and no knowledge of \(\OUT\).
We defer a detailed example to the appendix (Example~\ref{ex:acyclic-grid}, Fig.~\ref{fig:staged-step}).

\begin{toappendix}
\begin{lemma}[Exact tables]
\label{lem:general-exact}
\normalfont
Let \(\partD\) be a part reached by the algorithm.  Every table \(T_{\mathcal U}\) of
\(\partD\) equals \(\Pi_{I(\mathcal U)}J_{\partD}\), and every join \(M_B\) built in \(\partD\)
equals \(\Pi_{B^\circ}J_{\partD}\).
\end{lemma}

\begin{proof}
For a single atom this holds because \(\partD\) is fully reduced.
For a bag \(B\), if the tables of \(\mathcal U_{B_1},\ldots,\mathcal U_{B_m}\) are exact, then
\(M_B=\Pi_{B^\circ}J_{\partD}\) and \(T_{\mathcal U_B}=\Pi_{I(\mathcal U_B)}J_{\partD}\) by
Prop.~\ref{prop:admissible}(a).  A sub-part rebuilds
its tables in the order in which they were built, so the same induction
applies to it.
\end{proof}
\end{toappendix}

\subsection{Running Time}
\label{sec:running-time}

Let \(\mathcal C\) be a set of cuts.
A \emph{statistics vector} for \(\mathcal C\) consists of nonnegative numbers
\(\sigma_S\) (for every nonempty set \(S\) of variables in one atom), \(\delta_{e,S}\) (one for each atom
\(e\) and nonempty \(S\subsetneq e\)) and \(\lambda_\gamma\)
\((\gamma\in\mathcal C)\).  It is \emph{admissible} if
\[
  \sigma_e\le\nu_e,\qquad
  \delta_{e,S}\le\sigma_{e\setminus S},\qquad
  \sigma_S+\delta_{e,S}\le\nu_e,\qquad
  \sigma_{o_\gamma}+\lambda_\gamma\le\mu .
\]
For such a vector \(s\), let \(\mathrm{Poly}(s)\) be the set of polymatroids \(h\)
on \(\Attrs\), in base-\(n\) units, with \(h(\OutputVars)\le\mu\) and
\[
  h(S)\le\sigma_S,\qquad
  h(e\mid S)\le\delta_{e,S},\qquad
  \textstyle\sum_ih(A_i\mid K_i)\le\lambda_\gamma
  \quad(\gamma\in\mathcal C).
\]
In particular \(h(e)\le\nu_e\) for every atom.
A \emph{state} is a set \(\mathcal A\) of lossless sets that contains all
single atoms and not \(\Edges\).  Let \(R(\mathcal A)\) be the set of
frontiers when the built sets are \(\mathcal A\), and let
\(\mathcal C(\mathcal A)\) be the set of cuts whose branches lie in
\(\mathcal A\).
The set \(R(\mathcal A)\) is not empty, by the walk from the root above.
Let \(V(\mathcal A)\) be the largest \(t\) for which some admissible
statistics vector \(s\) for \(\mathcal C(\mathcal A)\) and some
\(h_B\in\mathrm{Poly}(s)\), one for each \(B\in R(\mathcal A)\), have
\(h_B(B^\circ)\ge t\) for all \(B\).
This is a linear program in \(t\), \(s\) and the \(h_B\), which share only
\(s\).  Finally,
\[
  W_{\mathrm{alg}}(\nu,\mu)\defeq\max_{\mathcal A}V(\mathcal A),
\]
over the finitely many states built from the single atoms and the sets
\(\mathcal U_B\) of the decompositions in \(\mathcal D\).
If the body has a single atom, there is no state, every part is complete
from the start, and we put \(W_{\mathrm{alg}}\defeq0\).
All right-hand sides are linear in \((\nu,\mu)\), so \(n^{W_{\mathrm{alg}}}\)
does not depend on the base.

\begin{theoremrep}[General evaluation]
\label{thm:general-acyclic}
\normalfont
For every nonempty finite family \(\mathcal D\) of admissible decompositions, the algorithm returns \(J_{\OutputVars}\) in time
\[
  O\!\left((1+\log\N)^{C}\bigl(\N+\OUT+n^{W_{\mathrm{alg}}(\nu,\mu)}\bigr)\right),
\]
where \(C\) is a constant that depends only on the query.
\end{theoremrep}

\begin{appendixproof}
\noindent\textup{(Correctness.)}
The uniform parts partition \(J\), and by
Lemma~\ref{lem:bucket}(a) every bucketing partitions the full
join of a part.  A part that is not complete has a frontier, and every
build makes a new set \(\mathcal U_B\) built, so every part becomes complete.  By
Lemma~\ref{lem:general-exact}, a complete part \(\partD\) outputs
\(T_{\Edges}=\Pi_{\OutputVars}J_{\partD}\).  So the union of the outputs is
\(J_{\OutputVars}\).

\smallskip
\noindent\textup{(Number of parts.)}
There are at most \((1+\log_2\N)^{O(1)}\) uniform parts.  Along any
sequence of parts there are at most as many builds as distinct sets
\(\mathcal U_B\), and each of the finitely many cuts is bucketed at most once.
A bucketing makes at most \(1+\log_2\OUT\) sub-parts, since
a nonempty sub-part has \(2^j\le\OUT\) by Lemma~\ref{lem:bucket}(a),
and \(\OUT\le\N^{|\OutputVars|}\).
So the number of parts is polylogarithmic in \(\N\).

\smallskip
\noindent\textup{(Time, given \(M\).)}
Let \(M\) be such that, whenever step~(b) runs, some frontier has a
join with at most \(M\) tuples; so step~(b) builds a join with at most
\(M\) tuples.
When a sub-part rebuilds a table, its join is, by
Lemma~\ref{lem:general-exact}, contained in the join that built the
same table earlier on the way to it, so it also has at most \(M\) tuples.
Counting the joins of the frontiers, building one, rebuilding, and
bucketing take time linear in \(\N\) and the tables, so each part costs
\(O(\N+M)\).  Each complete part outputs at most \(\OUT\) tuples, and the
final union removes repetitions.

\smallskip
\noindent\textup{(The bound on \(M\).)}
Consider a part \(\partD\) at step~(b), with the set \(\mathcal A\) of
built lossless sets.  Every cut of \(\mathcal C(\mathcal A)\) has been
bucketed on the way to \(\partD\).  Put \(\epsilon\defeq\log_n2\).
For each such \(S\) put \(\sigma_S\defeq\log_n|\Pi_SJ_{\partD}|\).  For an atom
\(e\) and nonempty \(S\subsetneq e\), let \(g\defeq\mathbf b(e,S)\) for
the uniform part of \(\mathbf b\) that contains \(\partD\), and put
\(\delta_{e,S}\defeq\min\{\sigma_{e\setminus S},(g+1)\epsilon\}\).  For a
cut, put \(\lambda_\gamma\defeq(j_\gamma+1)\epsilon\).
Every \(a\in\Pi_SJ_{\partD}\) has \(\deg_{R_e}(a)\ge2^g\), and these tuples of
\(R_e\) are distinct, so \(\sigma_S+\delta_{e,S}\le\nu_e+\epsilon\).
Also \(\sigma_e\le\nu_e\), since \(\Pi_eJ_{\partD}\subseteq R_e\).
Let a cut \(\gamma\) have been bucketed in a part \(\hat\partD\) on the way
to \(\partD\), with bucket \(j\defeq j_\gamma\).  Then \(J_{\partD}\) lies in the
full join of the sub-part of \(\hat\partD\) for bucket \(j\), so
Lemma~\ref{lem:bucket}(b) for \(J'=J_{\hat\partD}\) and \(J''=J_{\partD}\) gives
\(|\Pi_{o_\gamma}J_{\partD}|\cdot2^j\le\OUT\), that is,
\(\sigma_{o_\gamma}+\lambda_\gamma\le\mu+\epsilon\).
So this vector is admissible for the profile
\((\nu+\epsilon,\mu+\epsilon)\).

For \(B\in R(\mathcal A)\), let \(P_B\) be the distribution that is
uniform on \(\Pi_{B^\circ}J_{\partD}\), with each tuple extended to one witness of
\(J_{\partD}\), and let \(h_B\) be its entropy in base-\(n\) units.
Then \(h_B(S)\le\sigma_S\), and \(h_B(e\mid S)\) is at most the logarithm
of the largest number of tuples of \(R^{\partD}_e\) with a common \(S\)-value,
which is less than \(2^{g+1}\) and at most \(|\Pi_{e\setminus S}J_{\partD}|\).
Also \(h_B(\OutputVars)\le\log_n|\Pi_{\OutputVars}J_{\partD}|\le\mu\).
For the cut constraints, Lemma~\ref{lem:bucket}(b) gives
\(\sum_ih_B(A_i\mid K_i)<(j+1)\epsilon=\lambda_\gamma\).
So \(h_B\in\mathrm{Poly}(s)\), and by Lemma~\ref{lem:general-exact}
\(h_B(B^\circ)=\log_n|\Pi_{B^\circ}J_{\partD}|=\log_n|M_B|\).
Hence the smallest join of a frontier has
\(\log_n\) size at most \(V(\mathcal A)\) at the profile
\((\nu+\epsilon,\mu+\epsilon)\).
Each \(V(\mathcal A)\) is the value of a feasible and bounded linear
program whose right-hand side is linear in the profile.  So it is at most
\(V(\mathcal A)+L\epsilon\) at the shifted profile, where \(L\) is the
largest total weight that a vertex of its dual puts on the shifted
constraints.  Hence some frontier has a join with at most
\(2^{L}n^{W_{\mathrm{alg}}(\nu,\mu)}\) tuples, for a constant \(L\).
\end{appendixproof}

%% file: sections/appendix-general-algorithm.tex
Let \(G\) be the primal graph of the body, and let \(G^+\) be \(G\) with a
clique added on \(\OutputVars\).
The bags of \(\mathcal T\) are the maximal cliques of a minimal
triangulation \(H\) of \(G^+\) (Sec.~\ref{sec:acyclic-models}).
For a non-root bag \(B\), let \(S_B\) be its intersection with its parent.
Recall that \(\mathcal U_B\) is the set of atoms assigned to the subtree of \(B\).

\noindentparagraph*{Tools.}
We use three known facts.
\begin{enumerate}
\item[(C1)] A hypergraph is acyclic if and only if its primal graph is
  chordal and it is \emph{conformal}: every clique of its primal graph lies
  in an edge~\cite{BeeriFaginMaierYannakakis1983}.  So \(G\) is chordal,
  and every clique of \(G\) lies in an atom.
\item[(C2)] A graph is chordal if and only if it is the intersection graph
  of a family of subtrees of a tree~\cite{Gavril1974}.  Two consequences:
  \begin{enumerate}
  \item[(a)] contracting a connected set of vertices of a chordal graph
    gives a chordal graph, since the union of the subtrees of a connected
    set is a subtree;
  \item[(b)] if \(D\) is a connected set and \(K\) a clique of a chordal
    graph, disjoint from \(D\), such that every vertex of \(K\) has a neighbour in \(D\), then
    some \(d\in D\) is adjacent to all of \(K\).  Indeed, the subtrees of
    the vertices of \(K\) and the union of the subtrees of \(D\) pairwise
    intersect, so by the Helly property of subtrees they share a node,
    which lies in the subtree of some \(d\in D\).
  \end{enumerate}
\item[(C3)] Every maximal clique \(Y\) of a minimal triangulation of
  \(G^+\) is a potential maximal clique, so any two vertices of \(Y\) that
  are not adjacent in \(G^+\) both have neighbours in one component of
  \(G^+-Y\)~\cite[Thm.~3.15]{BouchitteTodinca2001}.
\end{enumerate}
We also use three facts about \(\mathcal T\).
\begin{enumerate}
\item[(T1)] For a bag \(B\) and a vertex \(v\notin B\), the bags that
  contain \(v\) lie in one component of \(\mathcal T-B\).  Adjacent
  vertices share a bag, so every component of \(G^+-B\) lies in one
  component of \(\mathcal T-B\).
\item[(T2)] Every output lies in the root bag.  So for a non-root bag
  \(B\), an output that lies in a bag of the subtree of \(B\) lies in
  \(S_B\).
\item[(T3)] A vertex that lies only in bags of the subtree of \(B\) lies
  only in atoms assigned to that subtree.
\end{enumerate}

\noindentparagraph*{Full sets.}
Let \(B\) be a non-root bag.  We show that there is a set \(D_B\) of
non-output vertices, connected in \(G\), whose vertices lie only in bags
of the subtree of \(B\) and not in \(S_B\), such that every vertex of
\(S_B\) has a neighbour in \(D_B\) in \(G\).

Since \(B\) is a maximal clique of \(H\) and differs from its parent,
there is a vertex \(y\in B\setminus S_B\).
The bags that contain \(y\) form a subtree that contains \(B\) but not
the parent of \(B\), so they lie in the subtree of \(B\); by~(T2), \(y\)
is not an output.
For each \(s\in S_B\) that is not adjacent to \(y\) in \(G^+\), (C3)
gives a component \(C_s\) of \(G^+-B\) in which both \(y\) and \(s\) have
neighbours.
Since \(C_s\) contains a neighbour of \(y\), (T1) puts it below a child of
\(B\), and by~(T2) it contains no output.
An edge of \(G^+\) with an endpoint that is not an output is an edge of
\(G\).
So \(D_B\defeq\{y\}\cup\bigcup_sC_s\) has the stated properties.

\noindentparagraph*{A test for losslessness.}
Let \(\mathcal U\) be a nonempty set of atoms.  Its \emph{outside components} are
the connected components of the atoms outside \(\mathcal U\), where two atoms are
connected when they share a variable outside \(\operatorname{var}(\mathcal U)\).
So a component \(C\) meets \(\mathcal U\), and the other components, only in
\(S_C\defeq\operatorname{var}(C)\cap\operatorname{var}(\mathcal U)\).

\begin{lemma}[Lossless test]
\label{lem:lossless-test}
\normalfont
If every \(S_C\) lies in an atom \(e_C\) of \(\mathcal U\), then \(\mathcal U\) is
lossless.
\end{lemma}

\begin{proof}
Fix a fully reduced instance with full join \(J\).  The join of the
\(R_e\) with \(e\in \mathcal U\) always contains \(\Pi_{\operatorname{var}(\mathcal U)}J\).
Conversely, let \(t\) be a tuple of that join.  For every \(C\),
\(\Pi_{e_C}t\in R_{e_C}=\Pi_{e_C}J\), so some \(\eta_C\in J\) agrees
with \(t\) on \(S_C\).  Let \(\zeta\) agree
with \(t\) on \(\operatorname{var}(\mathcal U)\) and with \(\eta_C\) on
\(\operatorname{var}(C)\setminus S_C\); these sets partition the
variables.  Every atom of \(\mathcal U\) sees \(t\), and every atom of \(C\) sees
\(\eta_C\), so \(\zeta\in J\).
\end{proof}

\noindentparagraph*{Condition~(i).}
Let \(B\) be a bag with \(\mathcal U\defeq \mathcal U_B\ne\varnothing\).  If \(B\) is the
root, \(\mathcal U\) is the whole body, which is lossless.
Otherwise, let \(C\) be an outside component of \(\mathcal U\), and put
\(D_C\defeq\operatorname{var}(C)\setminus\operatorname{var}(\mathcal U)\).

First, \(S_C\subseteq S_B\): a vertex of \(S_C\) lies in an atom of \(\mathcal U\)
and in an atom of \(C\), which are assigned to bags inside and outside the
subtree of \(B\), so it lies in \(B\) and in its parent.
Second, no vertex of \(D_B\) is equal or adjacent to a vertex of \(D_C\):
an atom that contains a vertex of \(D_B\) lies in \(\mathcal U\) by~(T3), so its
vertices lie in \(\operatorname{var}(\mathcal U)\).

We first show that \(S_C\) is a clique of \(G\).
If \(C\) is a single atom \(f\), this holds since \(S_C\subseteq f\).
Otherwise, every atom of \(C\) is linked to another one, so it contains a
vertex of \(D_C\), and \(D_C\) is connected in \(G\): linked atoms share
a vertex of \(D_C\), and the vertices of one atom are pairwise adjacent.
So every vertex of \(S_C\) has a neighbour in \(D_C\).
Now let \(u,v\in S_C\) be non-adjacent.  Both lie in \(S_B\), so both have neighbours in \(D_B\).
Take a shortest path from \(u\) to \(v\) with interior in \(D_C\), and a
shortest path from \(v\) to \(u\) with interior in \(D_B\).  Both
interiors are nonempty, and there are no edges between them, so the two
paths form a cycle of length at least four without a chord, which
contradicts~(C1).

So \(S_C\) is a clique of \(G\) in \(S_B\), and by~(C2b) applied to
\(D_B\), some \(d\in D_B\) is adjacent to all of \(S_C\).
By~(C1), some atom contains \(S_C\cup\{d\}\), and it lies in \(\mathcal U\)
by~(T3).  So \(\mathcal U\) is lossless by Lemma~\ref{lem:lossless-test}.

\noindentparagraph*{Condition~(ii).}
Fix a bag \(B\), let \(B_1,\ldots,B_m\) be its active children, and put
\(S_i\defeq S_{B_i}\).
Let \(L\) be its local hypergraph, \(V(L)\) its vertex set, and
\(P_L\) its primal graph.
We use two more facts.
\begin{enumerate}
\item[(T4)] \(I(\mathcal U_{B_i})\subseteq S_i\): a variable of \(\mathcal U_{B_i}\) that is shared
  with another atom lies in a bag of the subtree of \(B_i\) and in a bag
  outside it, hence in \(B\) and \(B_i\); an output of \(\mathcal U_{B_i}\) lies in
  \(S_i\) by~(T2).
\item[(T5)] If \(v\in V(L)\) lies in \(\operatorname{var}(\mathcal U_{B_i})\), then
  \(v\in I(\mathcal U_{B_i})\): it lies in an edge of \(L\), and if that edge is not
  \(I(\mathcal U_{B_i})\), it comes from atoms outside \(\mathcal U_{B_i}\), so \(v\) is shared.
\end{enumerate}

\noindentparagraph*{Cliques of \(G\) in \(B\).}
We show that every clique \(K\) of \(G\) with \(K\subseteq V(L)\) lies in
an edge of \(L\).
It suffices to find an atom of \(\mathcal U_B\) that contains \(K\): if it is
assigned to \(B\), it is an edge of \(L\), and if it lies in \(\mathcal U_{B_i}\),
then \(K\subseteq I(\mathcal U_{B_i})\) by~(T5).
By~(C1), some atom contains \(K\).
If \(B\) is the root, every atom lies in \(\mathcal U_B\).
Otherwise, if \(K\) has a vertex outside \(S_B\), every atom that contains
\(K\) contains that vertex and lies in \(\mathcal U_B\) by~(T3).
If \(K\subseteq S_B\), then by~(C2b) applied to \(D_B\), some \(d\in D_B\)
is adjacent to all of \(K\).  By~(C1), some atom contains \(K\cup\{d\}\),
and it lies in \(\mathcal U_B\) by~(T3).

\noindentparagraph*{Contracting the children.}
For each \(i\), let \(D_i\defeq D_{B_i}\).  It misses \(B\): a vertex of
\(B\) in a bag of the subtree of \(B_i\) lies in \(B_i\), hence in
\(S_i\).
Vertices of \(D_i\) and \(D_j\), for \(i\ne j\), share no bag, so they are
not adjacent.
Let \(\hat G\) be \(G\) with each \(D_i\) contracted to a vertex
\(\delta_i\).
By~(C2a), \(\hat G\) is chordal; the vertices \(\delta_i\) are pairwise
non-adjacent; and two vertices of \(V(L)\) are adjacent in \(\hat G\)
exactly when they are adjacent in \(G\).
Moreover, \(N_{\hat G}(\delta_i)\cap V(L)=I(\mathcal U_{B_i})\).  Every vertex of
\(I(\mathcal U_{B_i})\subseteq S_i\) has a neighbour in \(D_i\).  Conversely, a vertex
of \(V(L)\) with a neighbour \(d\in D_i\) shares an atom with \(d\), which
is assigned to the subtree of \(B_i\) by~(T3), so the vertex lies in
\(\operatorname{var}(\mathcal U_{B_i})\), hence in \(I(\mathcal U_{B_i})\) by~(T5).
With the previous paragraph, this gives the following description of
\(P_L\).
\begin{enumerate}
\item[(\(\star\))] Two vertices of \(V(L)\) are adjacent in \(P_L\) if and
  only if they are adjacent in \(\hat G\) or have a common neighbour
  \(\delta_i\).
\end{enumerate}
We also use one obstruction: if \(u,v\in V(L)\) are not adjacent in
\(\hat G\), they do not have two common neighbours \(\delta_i\ne\delta_j\),
since \(u,\delta_i,v,\delta_j\) would be a cycle of length four in
\(\hat G\) without a chord.

\noindentparagraph*{\(P_L\) is chordal.}
Suppose that \(v_1,\ldots,v_r\), with \(r\ge4\), is a cycle of \(P_L\)
without a chord.
Lift it to \(\hat G\): keep each edge \(v_jv_{j+1}\) of \(\hat G\), and
replace each other edge by a path \(v_j,\delta,v_{j+1}\) through a common
neighbour, which exists by~(\(\star\)).
Two edges of the cycle do not use the same \(\delta_i\): their endpoints
would all lie in \(I(\mathcal U_{B_i})\), and two of them that are not consecutive on
the cycle would form a chord.
So the lift is a cycle of length at least four in \(\hat G\), and it has a
chord.
A chord between \(v_j\) and \(v_k\) is an edge of \(\hat G\), hence of
\(P_L\).  The two vertices are not consecutive on the cycle of \(P_L\),
since consecutive vertices adjacent in \(\hat G\) are consecutive on the
lift.  So it is a chord of that cycle.
A chord between the \(\delta\) of the edge \(v_jv_{j+1}\) and another
vertex \(v_k\) puts \(v_k\) in that interface, so \(v_k\) is adjacent in
\(P_L\) to \(v_j\) and to \(v_{j+1}\), and since \(r\ge4\) one of these
adjacencies is a chord.
There are no chords between two vertices \(\delta\).
Each case contradicts the choice of the cycle.

\noindentparagraph*{\(L\) is conformal.}
First, let \(u,v\in V(L)\) be non-adjacent in \(\hat G\) with a common
neighbour \(\delta_i\), and let \(w\in V(L)\) be adjacent in \(P_L\) to
both.  We show that \(w\) is adjacent to \(\delta_i\).
Suppose not.  By~(\(\star\)), join \(w\) to \(u\) by an edge of \(\hat G\)
if there is one, and otherwise by a path \(w,\delta_j,u\); join \(w\) to
\(v\) in the same way, by an edge or by a path \(w,\delta_k,v\).
Neither \(\delta_j\) nor \(\delta_k\) is \(\delta_i\), and if both paths
are used then \(\delta_j\ne\delta_k\), by the obstruction.
So the two joins and the path \(v,\delta_i,u\) form a cycle of length at
least four in \(\hat G\).
It has no chord: not \(uv\), by assumption; not \(w\delta_i\), by
assumption; not \(uw\) or \(wv\) when the join went through a \(\delta\),
by the choice of the joins; not \(\delta_jv\) or \(\delta_ku\), by the
obstruction; and no two vertices \(\delta\) are adjacent.
This contradicts the chordality of \(\hat G\).

Now let \(K\) be a clique of \(P_L\).  If \(K\) is a clique of \(\hat G\),
it lies in an edge of \(L\) by the paragraph on cliques of \(G\).
Otherwise, some \(u,v\in K\) are not adjacent in \(\hat G\); by~(\(\star\))
they have a common neighbour \(\delta_i\), and by the claim every vertex
of \(K\) is adjacent to \(\delta_i\).  So
\(K\subseteq N_{\hat G}(\delta_i)\cap V(L)=I(\mathcal U_{B_i})\), an edge of \(L\).

\noindentparagraph*{Conclusion.}
\(L\) is conformal and its primal graph is chordal, so it is acyclic
by~(C1).
Both parts use the minimality of \(\mathcal T\) only through~(C3), in the
construction of the full sets.

%% file: figures/staged-cut.tex
\begin{figure}[t]
\centering
\newcommand*{\cO}{\textcolor{InkAmber}{o_\gamma}}
\newcommand*{\cA}[1]{\textcolor{CutInk}{A_{#1}}}
\newcommand*{\cK}[1]{\textcolor{CutRed}{K_{#1}}}
\begin{tikzpicture}[lab/.style={font=\scriptsize,text=FigInk,inner sep=1pt}]
  \draw[NoteMuted!45,fill=FigGrayFill!60,rounded corners=5pt,line width=.5pt,
    densely dashed] (-2.3,-0.02) rectangle (2.3,1.72);
  \node[figNote,anchor=north west] at (-2.24,1.67) {atoms outside the branches};
  \node[pinput] (o) at (0,1.0) {atom \(\supseteq\cO\)};
  \node[pinput] (a1) at (-1.35,0.36) {atom \(\supseteq\cK1\)};
  \node[pinput] (am) at (1.35,0.36) {atom \(\supseteq\cK m\)};
  \draw[ptree] (o) -- (a1) (o) -- (am);
  \foreach \x/\i/\s/\a in {-1.35/1/left/a1,1.35/m/right/am}{
    \draw[line width=.8pt,draw=CutRed!75] (\a.south) -- (\x,-0.48)
      node[midway,\s,lab] {\(\cK\i\)};
    \filldraw[fill=FigGrayFill,draw=FigLine!45,line width=.5pt,
      line join=round] (\x,-0.48) -- ++(-0.66,-0.96) -- ++(1.32,0) -- cycle;
    \node[lab] at (\x,-0.95) {\(\mathcal U_\i\)};
    \fill[CutInk] (\x-0.24,-1.24) circle (1.5pt) (\x+0.24,-1.24) circle (1.5pt);
    \node[lab,align=center,anchor=north] at (\x,-1.52)
      {interior \(C_{\mathcal U_\i}\)\\outputs \(\cA\i\)};
  }
  \node[lab] at (0,-1.0) {\(\cdots\)};
  \node[anchor=west,font=\footnotesize,text=FigInk] at (2.38,-0.1) {%
    $\renewcommand{\arraystretch}{1.9}%
    \begin{array}{@{}r@{\enspace}c@{\;}c@{\;}c@{\;}l@{}}
      \text{\scriptsize\color{NoteMuted}\begin{tabular}[c]{@{}r@{}}cut inequality\\(Lemma~\ref{lem:general-cut})\end{tabular}}
        & h(\cO) & + & \sum_ih(\cA i\mid\cK i) & \le\;\log\OUT\\
      \text{\scriptsize\color{NoteMuted}\begin{tabular}[c]{@{}r@{}}bucket \(j\), counts\\each bounded\end{tabular}}
        & |\Pi_{\cO}J''|\le\OUT/2^j & & \prod_i\deg_{\cA i\mid\cK i}(\Pi_{\cK i}\xi)<2^{j+1}
        &\\[-1.2ex]
      & \multicolumn{4}{@{}l@{}}{\text{\scriptsize\color{NoteMuted}%
        \begin{tabular}[t]{@{}l@{}}\(J''\): the full join of bucket \(j\) or of any subinstance of it (Lemma~\ref{lem:bucket});\\
        for every \(\xi\in J''\); \(\deg_{\cA i\mid\cK i}(\kappa)\): the number of values
        of \(\cA i\) with \(\kappa\)\end{tabular}}}
    \end{array}$};
\end{tikzpicture}
\caption{A cut \(\gamma\) (left), with its entropy and bucket-count
bounds (right).}
\label{fig:staged-cut}
\end{figure}

%% file: sections/acyclic-equal.tex
\section{Applications of the Main Algorithm}
\label{sec:applications}

In this section, we discuss three applications of our main algorithm.

\subsection{Acyclic Queries with Equal Sizes}
\label{sec:acyclic-equal}

Let \(\varphi\) be a connected acyclic query with nonempty output set
\(\OutputVars\). Choose a minimum collection of atoms \(H_1,\ldots,H_\ell\)
whose union contains \(\OutputVars\). For each \(H_i\), root a join tree
at \(H_i\) and add to each bag all output variables occurring in its
subtree. Assign each atom to its own node. The resulting tree decompositions
\(\mathcal T_1,\ldots,\mathcal T_\ell\) are admissible
(Lemma~\ref{lem:augmented}).

\begin{toappendix}
\subsection{Acyclic Queries with Equal Sizes}
\label{app:acyclic-equal}

\subsubsection{Augmented Join Trees Rooted at an Output Cover}
\label{sec:acyclic-decompositions}

Fix a join tree rooted at an atom \(B_0\).
Its nodes are the atoms, so a node \(B\) is also a set of variables.
As in Section~\ref{sec:decompositions}, for a node \(B\) let \(\mathcal U_B\) be the
set of atoms in its subtree, and for a non-root node \(B\) let
\(K_B\) be its separator with its parent and
\(A_B\defeq(\OutputVars\cap\operatorname{var}(\mathcal U_B))\setminus K_B\) the outputs below \(B\)
outside its separator.
For the children \(B_1,\ldots,B_m\) of a node, we write \(\mathcal U_i\), \(K_i\),
and \(A_i\) for \(\mathcal U_{B_i}\), \(K_{B_i}\), and
\(A_{B_i}\).
The \emph{augmented join tree} of the rooted join tree has the same tree,
with the bag
\[
  \chi(B)\defeq B\cup(\OutputVars\cap\operatorname{var}(\mathcal U_B))
\]
at each node \(B\): the atom together with the outputs below it.
Each atom is assigned to its own node.

\begin{lemma}
\label{lem:augmented}
\normalfont
An augmented join tree is an admissible decomposition.  The core of each
node \(B\) is \(\chi(B)\), and for each child \(B_i\) of \(B\),
\(\mathcal U_i\) is a branch with root \(K_i\).
\end{lemma}

\begin{proof}
Each output lies exactly in the bags on the paths from its atoms to
\(B_0\), which form a subtree, and every atom lies in its own bag, so
the augmented join tree is a tree decomposition.
With each atom assigned to its own node, \(\Edges_B=\{B\}\), and \(\mathcal U_B\) is
the set of atoms of the subtree of \(B\).
Let \(B\) have children \(B_1,\ldots,B_m\).

\emph{Branches.}  By the subtree property, a variable shared by an atom
below \(B_i\) and an atom elsewhere lies in \(B_i\) and in \(B\), so
\(\operatorname{var}(\mathcal U_i)\cap\operatorname{var}(\Edges\setminus \mathcal U_i)=K_i\),
which lies in the atom \(B_i\).  So \(\mathcal U_i\) is a branch with root \(K_i\),
and its interface consists of
\(K_i\) and the outputs in \(\operatorname{var}(\mathcal U_i)\), that is, \(I(\mathcal U_i)=K_i\cup A_i\).

\emph{Cores.}  Every \(\mathcal U_i\) is nonempty, so every child is active.  Since
\(K_i\subseteq B\), the core is \(B\cup\bigcup_iA_i\), and so is
\(\chi(B)\), since \(\operatorname{var}(\mathcal U_B)=B\cup\bigcup_i\operatorname{var}(\mathcal U_i)\) and
\(\OutputVars\cap\operatorname{var}(\mathcal U_i)\subseteq K_i\cup A_i\).

\emph{Admissibility.}  The atoms of every set \(\mathcal U_B\) form a connected
subtree of the join tree, so \(\mathcal U_B\) is lossless.
A variable of \(C_{\mathcal U_i}\) occurs only in atoms below \(B_i\), so the interiors,
and hence the sets \(A_i\), are pairwise disjoint and miss
\(B\).  So each edge \(K_i\cup A_i\) of the local hypergraph meets the
other edges only inside the edge \(B\), and the local hypergraph has a
join tree, a star with center \(B\).
\end{proof}

Assume \(\OutputVars\ne\varnothing\), fix atoms \(H_1,\ldots,H_\ell\)
whose union contains \(\OutputVars\), with \(\ell\) least, and let
\(\OutputVars_i\defeq\OutputVars\cap H_i\), which is nonempty by the
choice of \(\ell\).
Let \(\mathcal T_i\) be the augmented join tree of a join tree rooted at
\(H_i\); different \(\mathcal T_i\) may use different join trees.
We run the algorithm of Section~\ref{sec:algorithm} with the admissible decompositions \(\mathcal D=\{\mathcal T_1,\ldots,\mathcal T_\ell\}\).

\input{figures/acyclic-decompositions}

\begin{example}[The spider query]
\label{ex:acyclic-decompositions}
\label{ex:acyclic-cuts}
Consider the query of Fig.~\ref{fig:acyclic-decompositions}, with outputs
\(z_1,z_2,z_3,z_4\) and atoms \(R_i(x,y_i)\) for \(i=1,2,3\),
\(S_1(y_1,z_1)\), \(S_2(y_2,z_2)\), and \(S_3(y_3,z_3,z_4)\).
The atoms \(H_i=S_i\) cover the outputs,
and no two atoms do, so \(\ell=3\), with \(\OutputVars_1=\{z_1\}\),
\(\OutputVars_2=\{z_2\}\), and \(\OutputVars_3=\{z_3,z_4\}\).
Each \(\mathcal T_i\) roots the join tree at \(S_i\), with child
\(R_i\), whose children are the other two \(R_j\), each with the leaf
child \(S_j\), drawn inside \(R_j\).
The three trees have the same shape.
\end{example}

\subsubsection{Frontier Bounds and Running Time}
\label{sec:acyclic-algorithm}

\begin{lemma}[Frontier bounds]
\label{lem:frontier-bounds}
\normalfont
Let \(B\) be a node of \(\mathcal T_i\), let \(B'\) range over the
children of \(B\), and let \(h\) be a polymatroid.
\begin{enumerate}
\item[(a)] \(h(\chi(B))\le h(B)+\sum_{B'}h(A_{B'}\mid K_{B'})\).  If some
  \(A_{B'}\) is nonempty, the branches of the children \(B'\) with
  \(A_{B'}\ne\varnothing\), with the root term \(\OutputVars_i\), form a
  cut \(\gamma_B\), which is guarded once the children of \(B\) are built.
\item[(b)] \(h(\chi(B))\le h(B)+\sum_{j\ne i}h(\OutputVars_j)\).
\end{enumerate}
\end{lemma}

\begin{proof}
By the subtree property, an output of \(H_i\) that lies in an atom below
\(B\) lies in \(B\).
(a) By Lemma~\ref{lem:augmented}, \(\chi(B)=B\cup\bigcup_{B'}A_{B'}\), so
the chain rule and conditioning on less give
\(h(\chi(B))\le h(B)+\sum_{B'}h(A_{B'}\mid B)
\le h(B)+\sum_{B'}h(A_{B'}\mid K_{B'})\).
By the same lemma, \(\mathcal U_{B'}\) is a branch with root
\(K_{B'}\).  An output of \(H_i\) in its interior
would lie in an atom below \(B'\), hence in \(B\) and in \(B'\), so in
\(K_{B'}\), which misses the interior.  So \(\OutputVars_i\), which lies in
the atom \(H_i\), misses every interior, and \(\gamma_B\) is a cut.
(b) An output in \(\chi(B)\setminus B\) lies in an atom below \(B\) but
not in \(B\), so not in \(\OutputVars_i\).  Since
\(\OutputVars_1\cup\cdots\cup\OutputVars_\ell=\OutputVars\), it lies in
some \(\OutputVars_j\) with \(j\ne i\), and subadditivity gives~(b).
\end{proof}

By Lemma~\ref{lem:general-cut}, part~(a) makes the bags of \(\mathcal T_i\)
small when \(\OutputVars_i\) takes many values, and part~(b) makes them
small when the other \(\OutputVars_j\) take few.
\end{toappendix}

\begin{theoremrep}[Acyclic queries, equal sizes]
\label{thm:acyclic-equal}
\normalfont
Suppose each input relation has at most \(\N\) tuples and \(\OUT\ge1\).
With \(\mathcal D=\{\mathcal T_1,\ldots,\mathcal T_\ell\}\), the algorithm
of Sec.~\ref{sec:algorithm} evaluates \(\varphi\) in time
\(\widetilde O(\N\cdot\OUT^{1-1/\ell})\).
\end{theoremrep}

\begin{appendixproof}
We show that \(W_{\mathrm{alg}}(\nu,\mu)\le1+(1-1/\ell)\mu\) whenever
\(\nu_e\le1\) for every atom \(e\).
Fix a state \(\mathcal A\), an admissible statistics vector \(s\) for
\(\mathcal C(\mathcal A)\), and \(h_B\in\mathrm{Poly}(s)\) for \(B\in R(\mathcal A)\).
For every \(i\), walking down \(\mathcal T_i\) from the root to a child
that is not built gives a node \(B_i\) of \(\mathcal T_i\) in
\(R(\mathcal A)\). Write \(h_i\) for its polymatroid.  Its core is
\(\chi(B_i)\) by Lemma~\ref{lem:augmented}, so it suffices to bound
\(\min_ih_i(\chi(B_i))\).  Every \(h_i(B_i)\le1\).
If some \(i<\ell\) has no cut \(\gamma_{B_i}\), then
\(\chi(B_i)=B_i\), and the bound is~\(1\).
Otherwise each \(\gamma_{B_i}\), \(i<\ell\), is guarded, so it lies in
\(\mathcal C(\mathcal A)\), and Lemma~\ref{lem:frontier-bounds}(a) gives
\(h_i(\chi(B_i))\le1+\lambda_{\gamma_{B_i}}\).
Lemma~\ref{lem:frontier-bounds}(b) gives
\(h_\ell(\chi(B_\ell))\le1+\sum_{i<\ell}\sigma_{\OutputVars_i}\).
Since \(\sigma_{\OutputVars_i}+\lambda_{\gamma_{B_i}}\le\mu\), adding the
\(\ell\) bounds gives
\(\sum_ih_i(\chi(B_i))\le\ell+(\ell-1)\mu\), so
\(V(\mathcal A)\le1+(1-1/\ell)\mu\).
For the running time, put \(n\defeq\max\{\N,2\}\), so that every \(\nu_e\le1\)
and \(n^{W_{\mathrm{alg}}}\le2\N\cdot\OUT^{1-1/\ell}\).
Thm.~\ref{thm:general-acyclic} gives time
\(\widetilde O(\N+\OUT+\N\cdot\OUT^{1-1/\ell})\), and
\(\OUT\le\N\cdot\OUT^{1-1/\ell}\) since \(\OUT\le\N^\ell\).
\end{appendixproof}

\begin{toappendix}
The same argument with every \(h_i=h_P\), for a distribution \(P\)
supported on \(J\), and with Lemma~\ref{lem:general-cut} in place of the
statistics, shows that any nodes \(B_i\) of \(\mathcal T_i\) satisfy
\begin{equation}
  \min_ih_P(\chi(B_i))\le\log\N+(1-1/\ell)\log\OUT .
\label{eq:frontier-min}
\end{equation}
The proof uses only terms that are guarded once the children of every
\(B_i\) are built: \(h(B_i)\) by the atom \(B_i\), \(h(\OutputVars_i)\) by
\(H_i\), and the conditional terms by the tables of the children.  For
\(\ell\ge2\) it never uses the output inequality
\(h(\OutputVars)\le\log\OUT\), which no relation guards.
The cut of \(\mathcal T_i\) takes its conditional terms from row \(i\)
and its root term from row \(\ell\), coupled only through
\(\sigma_{\OutputVars_i}+\lambda_{\gamma_{B_i}}\le\mu\), which bucketing the cut
with root term \(\OutputVars_i\) provides.  This is why root terms are sets: with single
outputs, the bound on \(h_\ell(\OutputVars_i)\) would need
\(\sum_{o\in\OutputVars_i}\sigma_o+\lambda\le\mu\), which no bucketing
provides.

For \(\ell=1\), all outputs lie in \(H_1\). In this case one can
fully reduce the input and project \(H_1\) onto \(\OutputVars\) in
\(O(\N)\) time.

\input{figures/acyclic-grid}
\input{figures/staged-step}

\begin{example}[The spider query, continued]
\label{ex:acyclic-grid}
Consider the part in which the tables of the three legs, at the sets
\(\{R_j,S_j\}\), are built.
Tables are indexed by sets of atoms, so each is the table of two trees,
and the frontier of every \(\mathcal T_i\) is \(R_i\).
The frontier rule has the heads \(M_1(x,y_1,z_2,z_3,z_4)\) at \(R_1\),
\(M_2(x,y_2,z_1,z_3,z_4)\) at \(R_2\), and \(M_3(x,y_3,z_1,z_2)\) at
\(R_3\).
In \(\mathcal T_1\), the cut \(\gamma_{R_1}\) is
\(h(z_1)+\cterm{h(z_2\mid x)}+\cterm{h(z_3z_4\mid x)}\le\log\OUT\). Its
conditional terms are guarded by the tables at \(R_2\) and \(R_3\).
In \(\mathcal T_2\), the cut \(\gamma_{R_2}\) is
\(h(z_2)+\cterm{h(z_1\mid x)}+\cterm{h(z_3z_4\mid x)}\le\log\OUT\),
guarded by the tables at \(R_1\) and \(R_3\).
Figure~\ref{fig:acyclic-grid} shows the entropic proof of~\eqref{eq:frontier-min}: each row pays for
one head, and each column is a budget, the input sizes or the cut of
\(\mathcal T_1\) or \(\mathcal T_2\).
\end{example}

By Lemma~\ref{lem:packing}, every frontier rule thus has a model with at
most \(\N\cdot\OUT^{1-1/\ell}\) tuples per head.
\end{toappendix}

The full proof of Theorem~\ref{thm:acyclic-equal} is in
Appendix~\ref{app:acyclic-equal}.
Theorem~\ref{thm:acyclic-equal} charges \(\ell\) for all outputs at once.
Following Hu~\cite{Hu2025}, link two non-output variables if some atom contains
both. A \emph{component} is a class of linked non-output variables together with the
atoms that contain one of them.  Solving each component separately by
Thm.~\ref{thm:acyclic-equal} gives a running time of
\(\widetilde O(\N\cdot\OUT^{1-1/\ell})+O(\OUT)\), where \(\ell\) is now the
largest, over the components, of the least number of atoms that cover the
component's outputs.
This matches, up to a polylogarithmic factor, the output-optimal bound
\(\Theta(\N\cdot\OUT^{1-1/\mathrm{fn\text{-}fhtw}}+\OUT)\)
of~\cite{Hu2025}, where \(\mathrm{fn\text{-}fhtw}\)
is the free-connex fractional hypertree width of the query.

\begin{toappendix}
\subsubsection{Width at Equal Sizes}
\label{sec:acyclic-models}

To apply the width definition of Sec.~\ref{sec:query-width}, let \(G^+\)
be the graph of the body with a clique added on \(\OutputVars\).
Its tree decompositions are precisely the free-connex decompositions of
the query. The minimal ones have as bags the maximal cliques of the
minimal triangulations of \(G^+\).

\begin{theorem}[Width at equal sizes]
\label{cor:equal-width}
\normalfont
For every distribution \(P\) over \(J\), some minimal free-connex
tree decomposition has \(h_P(B)\le\log\N+(1-1/\ell)\log\OUT\) for every bag \(B\).
Hence every width rule has a model of  \(O(\N\cdot\OUT^{1-1/\ell}) \)
tuples per head.
If the query is a single component, this bound is tight.
\end{theorem}

\begin{proof}
Start with the leaves of every \(\mathcal T_i\) built. Their bags are
atoms, of entropy at most \(\log\N\).
While no \(\mathcal T_i\) is complete, each has a frontier \(B_i\), and
\eqref{eq:frontier-min} gives an \(i\) with
\(h_P(\chi(B_i))\le\log\N+(1-1/\ell)\log\OUT\). Build \(B_i\).
Each round builds a node, so some \(\mathcal T_i\) is eventually complete,
and all of its bags satisfy the bound.
They form a free-connex tree decomposition, whose graph contains a minimal
triangulation of \(G^+\), and each maximal clique of that triangulation
lies in a bag by the Helly property of subtrees.
These cliques are the bags of a minimal free-connex tree decomposition,
and each has entropy at most that of a bag of \(\mathcal T_i\).
A width rule chooses one of them, so its smallest head has entropy at most
\(\log\N+(1-1/\ell)\log\OUT\), and Lemma~\ref{lem:packing} gives the model.

For the lower bound, we use the instance of~\cite{Hu2025}. For a single
component, there is a set \(S\) of \(\ell\) outputs no two of which share
an atom~\cite{Hu2025}. Each output in \(S\) gets \(\OUT^{1/\ell}\) values,
the non-outputs share \(\N/\OUT^{1/\ell}\) common values, and every other
variable is constant.
Every free-connex tree decomposition \(\mathcal T\) has a bag containing
\(S\) and a non-output.
Indeed, let \(b\) be a bag containing \(\OutputVars\), and let
\(\mathcal T_C\) be the bags that contain a non-output. The non-outputs
are linked through atoms, each atom lies in a bag, and the bags containing
a variable form a subtree, so \(\mathcal T_C\) is connected.
Let \(b'\) be the bag of \(\mathcal T_C\) nearest to \(b\).
Each \(s\in S\) shares an atom with a non-output, so \(s\) lies in a bag
of \(\mathcal T_C\), whose path to \(b\) passes through \(b'\). By running
intersection, \(s\in b'\).
Choosing such a bag from each decomposition gives a width rule. Each of its
heads is injective on \(J\), which has \(\N\cdot\OUT^{1-1/\ell}\) witnesses,
so some head needs \(\Omega(\N\cdot\OUT^{1-1/\ell})\) tuples.
\end{proof}

The frontier cuts determine the width exactly for a single component.
For several components, this lower bound uses the largest least atom
cover of a single component, while Thm.~\ref{cor:equal-width} uses the
least atom cover of all outputs.
\end{toappendix}

%% file: figures/acyclic-decompositions.tex
\begin{figure}[t]
\centering
\begin{tikzpicture}[
  alab/.style={font=\scriptsize,inner sep=1pt},
]
  \begin{scope}[shift={(0,-0.25)}]
    \coordinate (x) at (0,0);
    \coordinate (y1) at (-0.8,-0.45); \coordinate (z1) at (-1.6,-0.9);
    \coordinate (y2) at (0.8,-0.45); \coordinate (z2) at (1.6,-0.9);
    \coordinate (y3) at (0,0.85); \coordinate (z3) at (-0.4,1.55);
    \coordinate (z4) at (0.4,1.55);
    \fill[PlanC!12] (y3) -- (z3) -- (z4) -- cycle;
    \draw[qedge=PlanC,line join=round] (y3) -- (z3) -- (z4) -- cycle;
    \draw[qedge=FigLine,line width=.7pt] (y1) -- (x) -- (y2) (x) -- (y3);
    \draw[qedge=PlanA] (z1) -- (y1);
    \draw[qedge=PlanB] (z2) -- (y2);
    \node[qout=PlanA] at (z1) {$z_1$};
    \node[qvar=FigInk] at (y1) {$y_1$};
    \node[qvar=FigInk] at (x) {$x$};
    \node[qvar=FigInk] at (y2) {$y_2$};
    \node[qout=PlanB] at (z2) {$z_2$};
    \node[qvar=FigInk] at (y3) {$y_3$};
    \node[qout=PlanC] at (z3) {$z_3$};
    \node[qout=PlanC] at (z4) {$z_4$};
    \node[alab,text=InkBlue] at (-1.3,-0.44) {$S_1$};
    \node[alab,text=NoteMuted] at (-0.33,-0.45) {$R_1$};
    \node[alab,text=InkAmber] at (1.3,-0.44) {$S_2$};
    \node[alab,text=NoteMuted] at (0.33,-0.45) {$R_2$};
    \node[alab,text=NoteMuted] at (-0.2,0.43) {$R_3$};
    \node[alab,text=InkGreen] at (0.44,1.04) {$S_3$};
  \end{scope}

  \begin{scope}[shift={(3.45,0.82)}]
    \node[figTitle,text=InkBlue] at (0,0.5) {$\mathcal T_1$};
    \node[pbag=PlanA] (r) at (0,0) {$y_1z_1z_2z_3z_4$};
    \node[pbag=PlanA] (m) at (0,-0.74) {$xy_1z_2z_3z_4$};
    \node[pbag=PlanA] (l) at (-0.6,-1.48) {$xy_2z_2$};
    \node[pbag=PlanA] (q) at (0.6,-1.48) {$xy_3z_3z_4$};
    \draw[ptree] (r) -- (m) (m) -- (l) (m) -- (q);
    \node[prel,left=1pt of r] {$\{S_1\}$};
    \node[prel,left=1pt of m] {$\{R_1\}$};
    \node[prel,below=0pt of l] {$\{R_2,S_2\}$};
    \node[prel,below=0pt of q] {$\{R_3,S_3\}$};
    \node[pord=PlanA] at (r.north east) {4};
    \node[pord=PlanA] at (m.north east) {3};
    \node[pord=PlanA] at (l.north east) {1};
    \node[pord=PlanA] at (q.north east) {2};
  \end{scope}
  \begin{scope}[shift={(6.65,0.82)}]
    \node[figTitle,text=InkAmber] at (0,0.5) {$\mathcal T_2$};
    \node[pbag=PlanB] (r) at (0,0) {$y_2z_1z_2z_3z_4$};
    \node[pbag=PlanB] (m) at (0,-0.74) {$xy_2z_1z_3z_4$};
    \node[pbag=PlanB] (l) at (-0.6,-1.48) {$xy_1z_1$};
    \node[pbag=PlanB] (q) at (0.6,-1.48) {$xy_3z_3z_4$};
    \draw[ptree] (r) -- (m) (m) -- (l) (m) -- (q);
    \node[prel,left=1pt of r] {$\{S_2\}$};
    \node[prel,left=1pt of m] {$\{R_2\}$};
    \node[prel,below=0pt of l] {$\{R_1,S_1\}$};
    \node[prel,below=0pt of q] {$\{R_3,S_3\}$};
    \node[pord=PlanB] at (r.north east) {4};
    \node[pord=PlanB] at (m.north east) {3};
    \node[pord=PlanB] at (l.north east) {1};
    \node[pord=PlanB] at (q.north east) {2};
  \end{scope}
  \begin{scope}[shift={(9.85,0.82)}]
    \node[figTitle,text=InkGreen] at (0,0.5) {$\mathcal T_3$};
    \node[pbag=PlanC] (r) at (0,0) {$y_3z_1z_2z_3z_4$};
    \node[pbag=PlanC] (m) at (0,-0.74) {$xy_3z_1z_2$};
    \node[pbag=PlanC] (l) at (-0.6,-1.48) {$xy_1z_1$};
    \node[pbag=PlanC] (q) at (0.6,-1.48) {$xy_2z_2$};
    \draw[ptree] (r) -- (m) (m) -- (l) (m) -- (q);
    \node[prel,left=1pt of r] {$\{S_3\}$};
    \node[prel,left=1pt of m] {$\{R_3\}$};
    \node[prel,below=0pt of l] {$\{R_1,S_1\}$};
    \node[prel,below=0pt of q] {$\{R_2,S_2\}$};
    \node[pord=PlanC] at (r.north east) {4};
    \node[pord=PlanC] at (m.north east) {3};
    \node[pord=PlanC] at (l.north east) {1};
    \node[pord=PlanC] at (q.north east) {2};
  \end{scope}
\end{tikzpicture}
\caption{The spider query (left) and its three
augmented join trees \(\mathcal T_i\) (right).
Boxes show bags \(\chi(B)\), and gray labels list the atoms in each
box: each atom is assigned to its own node, and a leaf \(S_j\) is drawn
inside its parent \(R_j\).}
\label{fig:acyclic-decompositions}
\end{figure}

%% file: figures/acyclic-grid.tex
\begin{figure}[t]
\centering
\begin{tikzpicture}[
  ent/.style={font=\footnotesize,text=FigInk},
  cnt/.style={font=\scriptsize,text=NoteMuted},
  hd/.style={font=\scriptsize,text=NoteMuted},
  colbox/.style={rounded corners=3pt,line width=.6pt}]
  \draw[colbox,draw=NoteMuted!45,fill=FigGrayFill]
    (0.78,0.3) rectangle (2.02,-2.98);
  \draw[colbox,draw=PlanA!45,fill=PlanA!6]
    (2.4,0.3) rectangle (5.6,-2.98);
  \draw[colbox,draw=PlanB!45,fill=PlanB!6]
    (5.95,0.3) rectangle (9.15,-2.98);
  \node[hd] at (1.4,0.55) {input sizes};
  \node[hd,text=InkBlue] at (4.0,0.55) {cut $\gamma_{R_1}$ of $\mathcal T_1$};
  \node[hd,text=InkAmber] at (7.55,0.55) {cut $\gamma_{R_2}$ of $\mathcal T_2$};
  \node[ent,anchor=east] at (0.55,0) {$h(xy_1z_2z_3z_4)\;\le$};
  \node[cnt,anchor=east] at (0.55,-0.35) {$|\textcolor{InkBlue}{M_1}(xy_1z_2z_3z_4)|\;\le$};
  \node[ent,anchor=east] at (0.55,-1.0) {$h(xy_2z_1z_3z_4)\;\le$};
  \node[cnt,anchor=east] at (0.55,-1.35) {$|\textcolor{InkAmber}{M_2}(xy_2z_1z_3z_4)|\;\le$};
  \node[ent,anchor=east] at (0.55,-2.0) {$h(xy_3z_1z_2)\;\le$};
  \node[cnt,anchor=east] at (0.55,-2.35) {$|\textcolor{InkGreen}{M_3}(xy_3z_1z_2)|\;\le$};
  \node[ent] at (1.4,0) {$h(xy_1)$};      \node[cnt] at (1.4,-0.35) {$|R_1|$};
  \node[ent] at (1.4,-1.0) {$h(xy_2)$};   \node[cnt] at (1.4,-1.35) {$|R_2|$};
  \node[ent] at (1.4,-2.0) {$h(xy_3)$};   \node[cnt] at (1.4,-2.35) {$|R_3|$};
  \foreach \y in {0,-2.0}{\node[ent] at (2.21,\y) {$+$};
    \node[cnt] at (2.21,\y-0.35) {$\cdot$};}
  \foreach \y in {-1.0,-2.0}{\node[ent] at (5.78,\y) {$+$};
    \node[cnt] at (5.78,\y-0.35) {$\cdot$};}
  \node[ent] at (4.0,0) {$\cterm{h(z_2\mid x)}+\cterm{h(z_3z_4\mid x)}$};
  \node[cnt] at (4.0,-0.35) {$\deg_{z_2|x}\cdot\deg_{z_3z_4|x}<2^{j_1+1}$};
  \node[ent] at (4.0,-2.0) {$h(z_1)$};
  \node[cnt] at (4.0,-2.35) {$|\Pi_{z_1}J''|\le\OUT/2^{j_1}$};
  \node[ent] at (7.55,-1.0) {$\cterm{h(z_1\mid x)}+\cterm{h(z_3z_4\mid x)}$};
  \node[cnt] at (7.55,-1.35) {$\deg_{z_1|x}\cdot\deg_{z_3z_4|x}<2^{j_2+1}$};
  \node[ent] at (7.55,-2.0) {$h(z_2)$};
  \node[cnt] at (7.55,-2.35) {$|\Pi_{z_2}J''|\le\OUT/2^{j_2}$};
  \draw[NoteMuted!60,line width=.4pt] (0.9,-2.58) -- (1.9,-2.58)
    (2.5,-2.58) -- (5.5,-2.58) (6.05,-2.58) -- (9.05,-2.58);
  \node[ent,anchor=east] at (0.55,-2.8) {column sum};
  \node[ent] at (1.4,-2.8) {$\le3\log\N$};
  \node[ent] at (4.0,-2.8) {$\le\log\OUT$};
  \node[ent] at (7.55,-2.8) {$\le\log\OUT$};
\end{tikzpicture}
\caption{The grid proof of~\eqref{eq:frontier-min} for
Example~\ref{ex:acyclic-grid}.
Rows bound head entropies by sums and head sizes by products;
columns are input or cut budgets.
The degree products hold for every value of \(x\), so they bound the
head sizes. Here \(J''\) is the full join of a sub-part, and \(j_i\) is
the bucket of the cut \(\gamma_{R_i}\) of \(\mathcal T_i\).}
\label{fig:acyclic-grid}
\end{figure}

%% file: figures/staged-step.tex
\newcommand*{\mini}[6]{\begin{scope}[shift={#1}]
  \draw[mt edge] (0,1.0) -- (0,0.55) (-0.25,0.1) -- (0,0.55) -- (0.25,0.1);
  \node[mt #6=#2] at (0,1.0) {4};
  \node[mt #5=#2] at (0,0.55) {3};
  \node[mt #3=#2] at (-0.25,0.1) {1};
  \node[mt #4=#2] at (0.25,0.1) {2};
\end{scope}}
\newcommand*{\minibox}[2]{%
  \draw[partbox] (#1-1.46,-0.28) rectangle (#1+1.46,1.18);
  \ifcase#2\or\draw[mt moved=PlanA] (#1-1.39,-0.22) rectangle (#1-0.57,1.12);
  \or\draw[mt moved=PlanB] (#1-0.41,-0.22) rectangle (#1+0.41,1.12);
  \or\draw[mt moved=PlanC] (#1+0.57,-0.22) rectangle (#1+1.39,1.12);\fi}
\newcommand*{\minipart}[5]{\minibox{#1}{#5}%
  \mini{(#1-0.98,-0.1)}{PlanA}#2\mini{(#1,-0.1)}{PlanB}#3%
  \mini{(#1+0.98,-0.1)}{PlanC}#4}

\begin{figure}[htbp]
\centering
\begin{tikzpicture}
  \node[figTitle] at (0,1.62) {a part};
  \foreach \i/\c/\x in {1/InkBlue/-0.98,2/InkAmber/0,3/InkGreen/0.98}
    \node[font=\scriptsize,text=\c] at (\x,1.36) {\(\mathcal T_{\i}\)};
  \minipart{0}{{b}{b}{h}{n}}{{b}{b}{h}{n}}{{b}{b}{h}{n}}{0}
  \node[font=\scriptsize,align=center,text=FigInk] at (0,-.82)
    {heads: \(\textcolor{InkBlue}{M_1}(xy_1z_2z_3z_4)\),\\
     \(\textcolor{InkAmber}{M_2}(xy_2z_1z_3z_4)\), \(\textcolor{InkGreen}{M_3}(xy_3z_1z_2)\)};
  \draw[figFlow] (1.6,0.25) -- (2.6,0.25)
    node[midway,above,font=\scriptsize,text=FigInk] {(a) bucket}
    node[midway,below,font=\scriptsize,text=NoteMuted] {split};
  \node[figTitle] at (7.3,1.62) {(b) each sub-part builds its cheapest head};
  \minipart{4.2}{{b}{b}{b}{h}}{{b}{b}{h}{n}}{{b}{b}{h}{n}}{1}
  \minipart{7.3}{{b}{b}{h}{n}}{{b}{b}{b}{h}}{{b}{b}{h}{n}}{2}
  \minipart{10.4}{{b}{b}{h}{n}}{{b}{b}{h}{n}}{{b}{b}{b}{h}}{3}
  \foreach \i/\c/\x in {1/InkBlue/4.2,2/InkAmber/7.3,3/InkGreen/10.4}
    \node[font=\scriptsize] at (\x,-.62)
      {builds \(\textcolor{\c}{M_{\i}}\): \(\mathcal T_{\i}\) moves up};
  \begin{scope}[shift={(3.95,-1.22)},font=\scriptsize,text=FigInk]
    \node[mt b=FigInk] at (0,0) {}; \node[anchor=west] at (0.12,0) {built};
    \node[mt h=FigInk] at (1.2,0) {};
    \node[anchor=west] at (1.32,0) {frontier: a head of the rule};
    \node[mt n] at (4.55,0) {}; \node[anchor=west] at (4.67,0) {later};
  \end{scope}
\end{tikzpicture}
\caption{One algorithm round on the spider query
(Example~\ref{ex:acyclic-grid}).
Bag numbers refer to Fig.~\ref{fig:acyclic-decompositions}.}
\label{fig:staged-step}
\end{figure}

%% file: sections/endpoint-paths.tex
\subsection{Paths with Arbitrary Cardinalities}
\label{sec:endpoint-paths}

Let \(P_k\) be the path with atoms \(R_i(x_{i-1},x_i)\) for \(1\le i\le k\)
and outputs \(x_0,x_k\), where \(k\ge2\) is fixed. As before, \(\N\)
bounds the size of each input relation. To distinguish their sizes, fix
a scale \(n>1\) and a cardinality profile \((\nu,\mu)\) with \(|R_i|\le n^{\nu_i}\)
and \(\OUT\le n^\mu\). Adding the output edge \(\{x_0,x_k\}\) closes
the path into a polygon \(\mathcal P_k\). We take \(\mathcal D\) to be all
its triangulations, with the triangles as bags.

\begin{toappendix}
\subsection{Paths with Arbitrary Cardinalities}
\label{app:endpoint-paths}
\label{app:path-interval-program}

We prove the two claims of Theorem~\ref{thm:path-evaluation} separately.
Section~\ref{app:path-theorem} derives the exact width from the interval
program~\eqref{eq:path-product-lp}, and Section~\ref{app:path-evaluation}
shows that the algorithm attains it.

\noindentparagraph*{Width rules.}
A tree decomposition of \(P_k\) is free-connex exactly when some bag
contains \(\{x_0,x_k\}\), and the minimal ones are exactly the
triangulations of \(\mathcal P_k\), with their triangles as bags
(Lemma~\ref{lem:path-triangulations}).
Thus, in the minimal-decomposition form of~\eqref{eq:query-width}, a width rule is a
\emph{triangulation-transversal rule}, which chooses one triangle from
every triangulation of \(\mathcal P_k\).

\noindentparagraph*{Interval products.}
We now create hard instances for a path by copying coordinates along intervals.
For every nonempty contiguous interval \(I\subseteq\{0,\ldots,k\}\), let
\(\alpha_I\ge0\) be the exponent of an independent coordinate that is
copied into the variables \(x_i\) with \(i\in I\). This is an
\emph{interval product}.  A set \(S\) of variables then takes
\(n^{A_\alpha(S)}\) values: each coordinate contributes once, no
matter how many variables in \(S\) carry it.
\end{toappendix}

Give each contiguous interval \(I\) of path vertices a weight
\(\alpha_I\ge0\), and let \(A_\alpha(S)=\sum_{I\cap S\ne\varnothing}\alpha_I\)
be the total weight of the intervals meeting \(S\). Choose one triangle
from each triangulation to form a family \(\mathcal H\). The interval
program maximizes the least weight of a chosen triangle, subject to
the edge and output caps:
\begin{equation}
\label{eq:path-product-lp}
  \mathsf P_{\mathcal H}(\nu,\mu)
  \defeq \max_{\alpha\ge0,\,t}
  \left\{t\,:\,
  \begin{aligned}
    A_\alpha(\{x_{i-1},x_i\})&\le\nu_i &&(1\le i\le k),\\
    A_\alpha(\{x_0,x_k\})&\le\mu,\\
    t&\le A_\alpha(H) &&(H\in\mathcal H)
  \end{aligned}\right\}.
\end{equation}

\begin{toappendix}
On a path, nothing is lost by restricting to such instances:
for every triangulation-transversal rule \(\mathcal H\), the value
\(\mathsf P_{\mathcal H}\) is its exact model-size exponent.  Every
instance has a model of size \(n^{\mathsf P_{\mathcal H}+o(1)}\), by the
polymatroid bound with the left separator inequalities
\(h(x_0\mid x_j)+h(x_k)\le\mu\) of Prop.~\ref{prop:general-cut-entropy},
and some interval product needs \(n^{\mathsf P_{\mathcal H}-o(1)}\)
(Thm.~\ref{thm:endpoint-path-interval}).

\end{toappendix}

\begin{theorem}[Endpoint paths: exact width and evaluation]
\label{thm:path-evaluation}
\label{lem:path-width}
\normalfont
For a given cardinality profile \((\nu,\mu)\), the width of the query \(P_k\) is
\(W(\nu,\mu)=\max_{\mathcal H}\mathsf P_{\mathcal H}(\nu,\mu)\).
With the family \(\mathcal D\), the algorithm of Sec.~\ref{sec:algorithm}
returns \(\Pi_{x_0x_k}J\) in time
\[
  \widetilde O_k\!\left(\N+\OUT+n^{W(\nu,\mu)}\right).
\]
The exponent \(W(\nu,\mu)\) is tight in the worst case, as a model-size
exponent for the width rules.
\end{theorem}

The two endpoint atoms cover the outputs, so with a common bound \(\N\) on the sizes of all relations,
Sec.~\ref{sec:acyclic-equal} gives \(\widetilde O(\N\sqrt{\OUT})\)
for nonempty output. For the full proof, see Appendix~\ref{app:endpoint-paths}.

\begin{toappendix}
\noindentparagraph*{Evaluation in width time.}
The running-time bound follows from Thm.~\ref{thm:general-acyclic} once
\(W_{\mathrm{alg}}\le W\).
The triangulations are minimal, hence admissible
(Lemma~\ref{lem:minimal-admissible}).
A triangle \((p,q,r)\), with \(p<q<r\), has
\(\mathcal U_B=\{R_{p+1},\ldots,R_r\}\), the sub-path from \(x_p\) to \(x_r\),
and its join is the join of the tables of the sub-paths from \(x_p\) to
\(x_q\) and from \(x_q\) to \(x_r\) (Fig.~\ref{fig:path-algorithm}).

\input{figures/path-algorithm}

The outputs are the ends of the path, so every cut has a single branch,
a prefix or a suffix.  The \emph{left separator cut} at \(q\), with root
term \(\{x_k\}\) and the prefix from \(x_0\) to \(x_q\) as its branch,
gives the left separator inequality \(h(x_k)+h(x_0\mid x_q)\le\mu\) of
Lemma~\ref{lem:general-cut}, and these cuts alone suffice.
Given an admissible statistics vector, the proof
builds an interval profile that
dominates the bound of every frontier triangle and is feasible for every
interval program, so in the triangulation that attains the width some
frontier is cheap.

\input{sections/appendix-paths}

\end{toappendix}

\subsection{A Faster Algorithm for the Four-Cycle with Projections}
\label{sec:four-cycle-acyclic-evaluation}

Consider the four-cycle query
  $C_4(x,z)\;:\!-\;R_{xy}(x,y)\wedge R_{yz}(y,z)\wedge R_{zw}(z,w)\wedge R_{wx}(w,x)$ and let \(J\) be the full join of its four atoms, so \(C_4(x,z)=\Pi_{xz}J\).
\textsf{PANDA}~\cite{AboKhamisNgoSuciu2017,AboKhamisNgoSuciu2026}
represents \(J\) as \(J_1\cup J_2\), where \(J_1\defeq T_{xyz}\Join T_{xzw}\)
and \(J_2\defeq T_{xyw}\Join T_{yzw}\). The four tables have total size
\(\widetilde O(\N^{3/2})\) and can be built in that time.
Each table is filtered against input relations whose variables
it contains, so \(J_1,J_2\subseteq J\).
For \(J_1\), since it is free-connex, the Yannakakis
algorithm~\cite{Yannakakis1981} computes \(\Pi_{xz}J_1\) in time
\(\widetilde O(\N^{3/2})\).

\noindentparagraph*{The piece \(J_2\).}
The tables of \(J_2\) lie on the other diagonal, and
\(T_{xyw}\Join T_{yzw}\) can be much larger than \(C_4(x,z)\).  Instead,
we cover \(J_2\) again by bags \(xyz\) and \(xzw\), and intersect
their \(xz\)-projections.  Here we
consider only the bag \(xyz\); the bag \(xzw\) is symmetric. We compute a model of the rule
\begin{equation}
\label{eq:four-cycle-rule}
  T'_{xyz}(x,y,z)\;\leftarrow\;
  \bigwedge_{e}R_e(x_e)\wedge T_{xyw}(x,y,w)\wedge T_{yzw}(y,z,w),
\end{equation}
whose body joins to \(J_2\).  Eventually, \(\Pi_{xz}J_2\) is computed from the
free-connex join \(T'_{xyz}\Join T'_{xzw}\).

\noindentparagraph*{Bounding rule~\eqref{eq:four-cycle-rule}.}
Every distribution supported on \(J_2\) satisfies \(h(e)\le\log\N\) for the four atoms \(e\), and the cut
inequality \(h(x)+h(z\mid yw)\le\log\OUT\) of
Lemma~\ref{lem:general-cut}, whose branch \(\{T_{yzw},R_{yz},R_{zw}\}\)
has root \(yw\) and interior \(z\).  Three Shannon inequalities each
bound the head:
\begin{equation}
\label{eq:four-cycle-groups}
\begin{aligned}
  &(i)   &\quad h(xyz)&\le h(yz)+h(x\mid y),\\
  &(ii)  &\quad h(xyz)&\le h(yz)+h(x),\\
  &(iii) &\quad h(xyz)&\le h(xw)+h(y)+h(z\mid yw),
\end{aligned}
\end{equation}
where \((iii)\) adjoins \(w\) and uses the chain rule. These right-hand sides add up to
\[
  3h(xyz)\;\le\;h(xy)+2h(yz)+h(xw)
    +h(x)+h(z\mid yw)
  \;\le\;4\log\N+\log\OUT .
\]
By Lemma~\ref{lem:packing}, \eqref{eq:four-cycle-rule} has a model
of size \(O(\N^{4/3}\OUT^{1/3})\).  The proof reflects the
algorithm: each of \((i)\)--\((iii)\) is a join for the head: unconditional terms are input sizes, and conditional terms are
degrees. The algorithm buckets these degrees and, in each part, builds
a piece of \(T'_{xyz}\) (Fig.~\ref{fig:four-cycle-bucketing}).

\begin{toappendix}
\subsection{Four-Cycle Evaluation with Covering Bags}
\label{app:four-cycle-covering-bags}
\end{toappendix}

\begin{propositionrep}
\label{prop:four-cycle-acyclic-evaluation}
Query \(C_4(x,z)\) can be evaluated in total time
      \(\widetilde O\!\left(\N^{3/2}+\N^{4/3}\OUT^{1/3}+\OUT\right)\)
without prior knowledge of \(\OUT\).
\end{propositionrep}

\begin{appendixproof}
\input{figures/four-cycle-bucketing}%
\textsf{PANDA} builds the four tables in time \(\widetilde O(\N^{3/2})\),
and the Yannakakis algorithm computes \(\Pi_{xz}J_1\) in the same time.
For \(J_2\), we build \(T'_{xyz}\); the table \(T'_{xzw}\) is built in
the same way, with \(y\) and \(w\) exchanged.

\stepskip
\noindent\textup{(Parts.)}
Split the body of rule~\eqref{eq:four-cycle-rule}, whose full join is
\(J_2\), into uniform parts as in Sec.~\ref{sec:algorithm}, and bucket
the cut at \(yw\), with root term \(\{x\}\)
(Lemma~\ref{lem:bucket}).  Let \(J''\) be the full join of a part in
which \(\deg_{R_{xy}}(y)\) has label \(b\), in bucket \(j\) of the cut.
Then:
\begin{enumerate}
\item[(a)] every \(y\) of \(J''\) has \(2^b\le\deg_{R_{xy}}(y)<2^{b+1}\),
  and these tuples of \(R_{xy}\) are distinct, so
  \(|\Pi_yJ''|\le\N/2^b\);
\item[(b)] \(|\Pi_xJ''|\le\OUT/2^j\), by Lemma~\ref{lem:bucket}(b);
\item[(c)] every key \(yw\) of \(J''\) has fewer than \(2^{j+1}\) values
  of \(z\), by the definition of bucket \(j\).
\end{enumerate}

\stepskip
\noindent\textup{(The three joins.)}
Fig.~\ref{fig:four-cycle-bucketing} reads the groups
of~\eqref{eq:four-cycle-groups} as joins over the relations of the
part; their degrees are at most those of the input relations, so the
upper bounds in~(a) also hold in the part.
\begin{itemize}
\item[\((i)\)] Each tuple of \(R_{yz}\) extends to fewer than \(2^{b+1}\)
  values of \(x\), by~(a), so \(|R_{xy}\Join R_{yz}|<\N\cdot2^{b+1}\).
\item[\((ii)\)] Each tuple of \(R_{yz}\) extends to at most \(|\Pi_xJ''|\)
  values of \(x\), so \(|R_{xy}\Join R_{yz}|\le\N\cdot\OUT/2^j\),
  by~(b).
\item[\((iii)\)] For a fixed \(y\), the pairs \(xw\) of \(T_{xyw}\) lie in
  \(R_{wx}\), and each extends to fewer than \(2^{j+1}\) values of
  \(z\), by~(c).  So
  \(|R_{wx}\Join T_{xyw}\Join T_{yzw}|<\N\cdot(\N/2^b)\cdot2^{j+1}\),
  by~(a).
\end{itemize}
The three bounds multiply to \(4\N^4\OUT\), so the smaller of the two
joins has at most \((4\N^4\OUT)^{1/3}\) tuples.  Both joins are acyclic,
so the algorithm computes their sizes in linear time, builds the
smaller one, and projects it onto \(xyz\) as \(T'_{xyz}\).  Its tuples
are paths \(x,y,z\) of \(R_{xy}\) and \(R_{yz}\), and it contains
\(\Pi_{xyz}J''\).

\stepskip
\noindent\textup{(Output and time.)}
In each part, output \(\Pi_{xz}T'_{xyz}\cap\Pi_{xz}T'_{xzw}\).  It
contains \(\Pi_{xz}J''\), and each of its pairs has a path \(x,y,z\) and
a path \(z,w,x\) in the input relations, so it lies in \(C_4\).  The
parts partition \(J_2\), so the union over the parts and
\(\Pi_{xz}J_1\) is \(C_4(x,z)\).  There are polylogarithmically many
parts; each is reduced and bucketed in time linear in the tables, that
is \(\widetilde O(\N^{3/2})\), and its two joins cost
\(O((4\N^4\OUT)^{1/3})\).  The final union takes time
\(\widetilde O(\OUT)\), and no step uses \(\OUT\).
\end{appendixproof}

%% file: figures/path-algorithm.tex
\newcommand*{\pent}[3]{%
  \foreach \i/\a in {0/126,1/198,2/270,3/342,4/54}{%
    \coordinate (#1\i) at ($(#2)+(\a:#3)$);}}
\newcommand*{\pentpath}[2]{%
  \draw[#2] (#10) -- (#11) -- (#12) -- (#13) -- (#14);}
\begin{figure}[!htbp]
\centering
\begin{tikzpicture}[
  scale=.85,
  pathedge/.style={line width=.8pt,draw=FigInk!55,line cap=round},
  builtedge/.style={line width=1.5pt,draw=FigInk,line cap=round,
    line join=round},
  outedge/.style={line width=.6pt,draw=FigInk!45,densely dashed},
  diag/.style={line width=.6pt,draw=FigInk!45},
  lab/.style={font=\scriptsize,text=FigInk,inner sep=1pt},
  front/.style={fill=FigGreenFill,draw=FigGreen,line width=.6pt,
    line join=round},
]
  \node[figTitle] at (0,1.62) {(a) a triangulation};
  \pent{b}{0,0}{1.2}
  \fill[FigGrayFill] (b0) -- (b2) -- (b4) -- cycle;
  \draw[outedge] (b0) -- (b4);
  \draw[diag] (b0) -- (b2) (b2) -- (b4);
  \pentpath{b}{pathedge}
  \foreach \i/\a in {0/126,1/198,2/270,3/342,4/54}{%
    \node[lab] at ($(b\i)+(\a:.25)$) {\(x_\i\)};}
  \foreach \i/\j/\r in {0/1/1,1/2/2,2/3/3,3/4/4}{%
    \node[lab,text=NoteMuted] at ($($(b\i)!.5!(b\j)$)!-.22!(0,0)$)
      {\(R_\r\)};}
  \node[lab,anchor=east] at ($(b0)!.6!(b2)+(-0.05,0.02)$) {\(T_{[0,2]}\)};
  \node[lab,anchor=west] at ($(b4)!.6!(b2)+(0.05,0.02)$) {\(T_{[2,4]}\)};
  \node[lab,text=NoteMuted] at (0,0.42) {root};
  \node[pinput] (r) at (0,-2.02) {\(T_{[0,2]}\Join T_{[2,4]}\)};
  \node[pinput] (t1) at (-0.95,-2.9) {\(R_1\Join R_2\)};
  \node[pinput] (t2) at (0.95,-2.9) {\(R_3\Join R_4\)};
  \node[prel,left=1pt of r] {\((0,2,4)\)};
  \node[prel,below=0pt of t1] {\((0,1,2)\)};
  \node[prel,below=0pt of t2] {\((2,3,4)\)};
  \draw[ptree] (r) -- (t1) (r) -- (t2);

  \begin{scope}[shift={(5.0,0)}]
  \node[figTitle] at (0,1.62) {(b) a part};
  \pent{c}{0,0}{1.2}
  \fill[FigGrayFill] (c0) -- (c1) -- (c2) -- cycle;
  \draw[outedge] (c0) -- (c4);
  \pentpath{c}{builtedge}
  \draw[builtedge] (c0) -- (c2);
  \node[lab,text=NoteMuted,anchor=east,align=right]
    at ($(c0)!.5!(c1)+(-0.1,0.02)$) {branch\\\([0,2]\)};
  \node[lab,text=CutInk] at ($(c0)+(126:.25)$) {\(x_0\)};
  \node[lab] at ($(c1)+(198:.25)$) {\(x_1\)};
  \node[lab,text=CutRed] at ($(c2)+(270:.25)$) {\(x_2\)};
  \node[lab] at ($(c3)+(342:.25)$) {\(x_3\)};
  \node[lab,text=InkAmber] at ($(c4)+(54:.25)$) {\(x_4\)};
  \node[lab,anchor=west,align=left] at (1.55,0.15)
    {left separator cut at \(\textcolor{CutRed}{x_2}\):\\[2pt]
     \(h(\textcolor{InkAmber}{x_4})
       +h(\textcolor{CutInk}{x_0}\mid\textcolor{CutRed}{x_2})\le\mu\)};
  \node[figNote] at (0.75,-1.8) {frontiers};
  \foreach \x/\p/\q/\r in {-0.75/0/2/3,0.75/1/2/3,2.25/2/3/4}{%
    \pent{m}{\x,-2.5}{.5}
    \filldraw[front] (m\p) -- (m\q) -- (m\r) -- cycle;
    \draw[outedge] (m0) -- (m4);
    \pentpath{m}{builtedge,line width=1pt}
    \draw[builtedge,line width=1pt] (m0) -- (m2);
    \node[lab] at (\x,-3.23) {\((\p,\q,\r)\)};
  }
  \end{scope}
\end{tikzpicture}
\caption{The algorithm on \(P_4\): (a)~a triangulation and its
decomposition; (b)~a part with the atoms and \([0,2]\) built.
Thick edges mark built sub-paths; green triangles mark frontiers.}
\label{fig:path-algorithm}
\end{figure}

%% file: sections/appendix-paths.tex
\subsubsection{The General Path Theorem}
\label{app:path-theorem}

\noindentparagraph*{Head families.}
A \emph{head family} \(\mathcal H\) is a nonempty family of nonempty sets
of variables, none equal to \(\{x_0\}\). This exception comes from
orienting the separator inequalities below to the left, and the right
orientation would exclude \(\{x_k\}\) instead.
In this subsection, entropies are measured in units of \(\log n\), so
the input and output caps read \(h(e)\le\nu_e\) and
\(h(\OutputVars)\le\mu\).
Besides the interval program~\eqref{eq:path-product-lp}, the
\emph{polymatroid program} is
\begin{equation}
\label{eq:path-left-separators}
\begin{aligned}
  \mathsf U_{\mathcal H}(\nu,\mu)
    \defeq \max\quad &t\\
  \text{subject to}\quad
    &h(\{x_{i-1},x_i\})\le\nu_i
      &&(1\le i\le k),\\
    &h(\{x_0,x_k\})\le\mu,\\
    &h(x_0\mid x_j)+h(x_k)\le\mu
      &&(1\le j<k),\\
    &t\le h(H)
      &&(H\in\mathcal H),\\
    &h\text{ a polymatroid on }\{x_0,\ldots,x_k\}.
\end{aligned}
\end{equation}
The third line consists of the \emph{left separator inequalities}
(Prop.~\ref{prop:general-cut-entropy}, for the separation at \(x_j\)).

\begin{lemma}[Triangulations suffice]
\label{lem:path-triangulations}
\normalfont
Every free-connex tree decomposition of \(P_k\) has, for some
triangulation of \(\mathcal P_k\), every triangle inside one of its bags.
The minimal free-connex tree decompositions of \(P_k\) are exactly the
triangulations of \(\mathcal P_k\), with their triangles as bags.
\end{lemma}

\begin{proof}
A tree decomposition of \(P_k\) is free-connex exactly when some bag
contains \(\{x_0,x_k\}\), that is, when it is a tree decomposition of the
cycle \(\mathcal P_k\).
Let \(G\) be the graph of such a decomposition, with an edge between two
variables that share a bag, i.e., it is a chordal supergraph of
\(\mathcal P_k\).
A cycle of length at least \(4\) in a chordal graph has a chord, which
splits it into two shorter cycles.
Starting from \(\mathcal P_k\) and splitting until only triangles remain
gives a triangulation of \(\mathcal P_k\) whose edges all lie in \(G\).
Each of its triangles is a clique of \(G\), hence lies in a bag, by the
Helly property of subtrees.

For the second claim, recall that the minimal free-connex decompositions
are the sets of maximal cliques of the minimal triangulations of
\(\mathcal P_k\), as in App.~\ref{app:spider}.
A polygon triangulation is a chordal supergraph of \(\mathcal P_k\), and
a minimal one: deleting a diagonal leaves a chordless four-cycle.
Its maximal cliques are its triangles, since four pairwise adjacent
polygon vertices would need two crossing diagonals.
Conversely, a minimal triangulation contains the edges of a polygon
triangulation, by the first part, and minimality makes them equal.
\end{proof}

The polymatroid program gives an upper bound, but a feasible \(h\) need
not come from a path instance. We use the interval
program~\eqref{eq:path-product-lp} because its weights have a concrete
meaning: each path interval \(I\) carries an independent coordinate of
weight \(\alpha_I\), so the projection onto \(S\) has size exponent
\(A_\alpha(S)\defeq\sum_{I\cap S\ne\varnothing}\alpha_I\).
Given \(h\), we want \(A_\alpha\) to agree with \(h\) on every input
edge, satisfy \(A_\alpha(\{x_0,x_k\})\le\mu\) at the outputs, and satisfy
\(A_\alpha(H)\ge h(H)\) for every head \(H\in\mathcal H\).
The first two conditions keep the instance within the same cardinality
profile, while the last keeps the same objective value \(t\) feasible, since
\(t\le h(H)\le A_\alpha(H)\) for every head. The next lemma represents
\(A_\alpha(S)\) as the length of a union of intervals on a line. To
bound the size of the model for a triangulation in the head from below, we can then read its vertices from left to
right and count just the new length each vertex contributes.

\begin{lemma}[FIFO intervals]
\label{lem:path-fifo}
\normalfont
Let \(S_0,\ldots,S_k\ge0\) and \(e_1,\ldots,e_k\) satisfy
\(\max\{S_{q-1},S_q\}\le e_q\le S_{q-1}+S_q\).
Put \(\ell_0\defeq0\), \(\ell_q\defeq\sum_{t=1}^q(e_t-S_t)\),
\(u_q\defeq\ell_q+S_q\), and \(Z_q\defeq[\ell_q,u_q)\) on the real line.
Then some contiguous interval profile \(\alpha\) has
\(A_\alpha(S)=\operatorname{length}\bigcup_{x_q\in S}Z_q\) for every set
\(S\) of variables, and:
\begin{enumerate}
\item[(a)] \(A_\alpha(\{x_{q-1},x_q\})=e_q\) for \(1\le q\le k\), and
  \(A_\alpha(\{x_0,x_k\})\le S_0+S_k\).
\item[(b)] for \(S=\{x_{s_1},\ldots,x_{s_m}\}\) with \(s_1<\cdots<s_m\),
  \[
    A_\alpha(S)
      =S_{s_1}+\sum_{t=2}^m\min\{S_{s_t},\,u_{s_t}-u_{s_{t-1}}\},
    \qquad
    u_j-u_i=\sum_{r=i+1}^{j}(e_r-S_{r-1}),
  \]
  and for \(p<q\) also
  \(A_\alpha(\{x_p,x_q\})=S_q+\min\{S_p,\,\ell_q-\ell_p\}\), with
  \(\ell_q-\ell_p=\sum_{r=p+1}^q(e_r-S_r)\).
\end{enumerate}
\end{lemma}

\begin{proof}
Both endpoint sequences are nondecreasing: \(\ell_q-\ell_{q-1}=e_q-S_q\ge0\)
and \(u_q-u_{q-1}=e_q-S_{q-1}\ge0\).
Consecutive intervals overlap, since \(\ell_q\le u_{q-1}\) is the
inequality \(e_q\le S_{q-1}+S_q\).
If a point \(z\) lies in \(Z_i\) and \(Z_j\) with \(i<m<j\), then
\(\ell_m\le\ell_j\le z<u_i\le u_m\), so \(z\in Z_m\).
So the indices of the intervals that contain a point form a contiguous
run, even when some \(Z_q\) are empty, and taking \(\alpha_I\) to be the
length of the set of points whose run is \(I\) gives the profile.
With ordered starts and ends, the part of \(Z_{s_t}\) not covered by the
earlier \(Z_{s_r}\) has length
\(u_{s_t}-\max\{\ell_{s_t},u_{s_{t-1}}\}=\min\{S_{s_t},u_{s_t}-u_{s_{t-1}}\}\),
which is~(b).
For~(a), \(Z_{q-1}\cup Z_q=[\ell_{q-1},u_q)\) has length \(e_q\).
\end{proof}

\begin{theorem}[Endpoint-path interval theorem]
\label{thm:endpoint-path-interval}
\normalfont
For every cardinality profile \((\nu,\mu)\) and every head family \(\mathcal H\),
\[
  \mathsf P_{\mathcal H}(\nu,\mu)=\mathsf U_{\mathcal H}(\nu,\mu),
\]
and adding the right separator inequalities
\(h(x_0)+h(x_k\mid x_j)\le\mu\) to \(\mathsf U_{\mathcal H}\) does not
change it.
If \(\mathcal H\) is a triangulation-transversal rule, this common value
is its exact asymptotic model-size exponent: every instance has a model of
size \(n^{\mathsf P_{\mathcal H}+o(1)}\), and there are interval products
on which every model has size \(n^{\mathsf P_{\mathcal H}-o(1)}\).
\end{theorem}

\begin{proof}
\noindent\textup{(\(\mathsf P\le\mathsf U\).)}
A coverage function is a polymatroid, and it satisfies the separator
inequalities in both orientations: a single contiguous interval cannot
contain \(0\) and \(k\) while omitting \(j\), so it contributes to
\(A_\alpha(x_0\mid x_j)+A_\alpha(x_k)\) at most what it contributes to
\(A_\alpha(\{x_0,x_k\})\), and symmetrically.
So every feasible interval profile is feasible for both polymatroid
programs.

\stepskip
\noindent\textup{(\(\mathsf U\le\mathsf P\).)}
Let \(h\) be feasible for \(\mathsf U_{\mathcal H}\), and put
\(p\defeq\max_{1\le j\le k}h(x_0\mid x_j)\). With the output inequality as
the case \(j=k\), \eqref{eq:path-left-separators} gives
\(p+h(x_k)\le\mu\).
Apply Lemma~\ref{lem:path-fifo} with \(S_0\defeq p\),
\(S_q\defeq h(x_q)\) and \(e_q\defeq h(\{x_{q-1},x_q\})\) for \(q\ge1\).
Its hypotheses are monotonicity and subadditivity of \(h\), and for
\(q=1\) the bounds \(h(x_0)\ge p\ge h(x_0\mid x_1)\).
By~(a), the profile keeps every body edge, and
\(A_\alpha(\{x_0,x_k\})\le p+h(x_k)\le\mu\).
It remains to show \(A_\alpha(S)\ge h(S)\) for every \(S\ne\{x_0\}\).
Here \(u_j-u_i=\sum_{r=i+1}^jh(x_r\mid x_{r-1})\) and
\(\ell_j=\sum_{r=1}^jh(x_{r-1}\mid x_r)\), and both sums dominate the
corresponding conditional entropies by the chain rule along the path.
So for \(1\le i<j\),
\(\min\{S_j,u_j-u_i\}\ge h(x_j\mid x_i)\), and for \(j\ge1\),
\(A_\alpha(\{x_0,x_j\})=h(x_j)+\min\{p,\ell_j\}\ge h(\{x_0,x_j\})\).
Expanding \(h(S)\) by the chain rule in increasing order, conditioning
each later variable on its predecessor in \(S\) only, and keeping
\(x_0\) together with the next variable when \(0\in S\), gives
\(h(S)\le A_\alpha(S)\) term by term, by Lemma~\ref{lem:path-fifo}(b).
So every feasible \(h\) is dominated on every head by a feasible interval
profile.

\stepskip
\noindent\textup{(Exponents.)}
The left separator inequalities hold for every distribution supported on
\(J\) (Prop.~\ref{prop:general-cut-entropy}), so Lemma~\ref{lem:packing}
gives every instance a model of size \(n^{\mathsf U_{\mathcal H}+o(1)}\).
For the lower bound, take an optimal \(\alpha\), give every contiguous
\(I\) an independent coordinate set \(Z_I\) of size
\(\max\{1,\lfloor n^{\alpha_I}\rfloor\}\), so that the atoms respect their cardinalities, let the value of \(x_i\) be the tuple
\((z_I)_{I\ni i}\), and let \(R_i\) be the projection of the full product
on \(\{x_{i-1},x_i\}\).
Since every support \(I\) is connected, adjacent atoms force all copies of
\(z_I\) to agree, so the join is the full product and
\(|\Pi_SJ|=\prod_{I\cap S\ne\varnothing}|Z_I|=\Theta_k(n^{A_\alpha(S)})\).
For each head \(H\), every tuple in \(\Pi_H J\) has exactly
\(|J|/|\Pi_H J|\) extensions to \(J\). Thus, a model \((M_H)_H\) satisfies
\(\sum_H|M_H|/|\Pi_HJ|\ge1\), and some head has
\(\Omega_k(n^{\mathsf P_{\mathcal H}})\) tuples.
\end{proof}

\begin{proof}[Width assertion of Thm.~\ref{thm:path-evaluation}]
By Lemma~\ref{lem:path-triangulations}, choosing one bag from every
minimal free-connex decomposition is choosing one triangle from every
triangulation.  Thm.~\ref{thm:endpoint-path-interval} gives the value of
each such rule.
\end{proof}

By the first part of Lemma~\ref{lem:path-triangulations}, restricting
from arbitrary free-connex decompositions to triangulations loses no
monotone bound on bags.

\subsubsection{Evaluating Endpoint Paths in Width Time}
\label{app:path-evaluation}

This subsection proves the running-time assertion of Thm.~\ref{thm:path-evaluation}.
Let \(k\ge2\) and fix a database for \(P_k\) with at most \(\N\) tuples per relation
and a nonempty join, after one full reducer, with \(\nu_i\defeq\log_n|R_i|\) and
\(\mu\defeq\log_n\OUT\) as in Sec.~\ref{sec:general-acyclic}.

\noindentparagraph*{Triangulations.}
Identify the vertex \(x_t\) of \(\mathcal P_k\) with \(t\), and for
\(0\le i<j\le k\) let \(\mathcal P[i,j]\) be the polygon with vertices
\(i,i+1,\ldots,j\) in this cyclic order, so that
\(\mathcal P_k=\mathcal P[0,k]\).  We write \((p,q,r)\) for the triangle
\(\{x_p,x_q,x_r\}\) with \(p<q<r\).  Its \emph{base} is \(\{p,r\}\), its
\emph{children} are \(\{p,q\}\) and \(\{q,r\}\), and its \emph{span} is
\(r-p\).  The pairs \(\{t,t+1\}\) are the \emph{path edges}.

\begin{lemma}[Triangulations]
\label{lem:triangulation-structure}
\normalfont
In a triangulation \(T\) of \(\mathcal P_k\), every pair \(\{p,r\}\) with
\(r\ge p+2\) that is a side of a triangle of \(T\) is the base of exactly
one triangle of \(T\), and so is \(\{0,k\}\).  Every child of a triangle
of \(T\) is a path edge or the base of a triangle of \(T\) of smaller
span.
\end{lemma}

\begin{proof}
A triangle with base \(\{p,r\}\) has its third vertex strictly between
\(p\) and \(r\), so it lies in \(\mathcal P[p,r]\).  The triangles of \(T\)
inside \(\mathcal P[p,r]\) triangulate it, and exactly one of them has the
side \(\{p,r\}\).  The children of \((p,q,r)\) have spans \(q-p\) and
\(r-q\), both less than \(r-p\), and a child that is not a path edge is a
side with span at least \(2\), hence the base of a triangle of that span.
\end{proof}

\noindentparagraph*{The algorithm on the path.}
For \(p<r\) let \([p,r]\defeq\{R_{p+1},\ldots,R_r\}\), a sub-path, with interface \(\{x_p,x_r\}\), and we write \(D_{pr}\)
for its table, the table \(T_{[p,r]}\) of Fig.~\ref{fig:path-algorithm}, and call \(\{p,r\}\) \emph{built} when it is.  The path
edges are always built, with \(D_{q-1,q}\) the relation \(R_q\) of the
part.
By Lemma~\ref{lem:path-triangulations}, the triangulations are the
minimal free-connex tree decompositions of the endpoint path, with their
triangles as bags.  We root each at the triangle with base \(\{0,k\}\),
and assign \(R_t\) to the one triangle with the side \(\{t-1,t\}\).
The triangle \((p,q,r)\) then has \(\mathcal U_B=[p,r]\), its core is the
triangle \(\{x_p,x_q,x_r\}\), and its join is
\(M_{pqr}=D_{pq}\Join D_{qr}\). Thus, every set \(\mathcal U_B\) is a sub-path.
The triangle is a frontier when both children are built and its base is
not.  Writing \(\mathrm{In}(v)\) for the values \(a\) with
\((a,v)\in D_{pq}\) and \(\mathrm{Out}(v)\) for the values \(c\) with
\((v,c)\in D_{qr}\),
\(|M_{pqr}|=\sum_{v}|\mathrm{In}(v)|\cdot|\mathrm{Out}(v)|\).
The labels are the logarithms of the in-degrees and out-degrees of single
values.

The outputs are the ends of the path, so a branch that occurs in a cut
is a proper prefix \([0,q]\) or a proper suffix \([q,k]\), with
root \(\{x_q\}\).  No atom contains both outputs, and the root term
misses the interiors, so every cut has a single branch.  The \emph{left
separator cut} at \(q\in\{1,\ldots,k-1\}\) has root term \(\{x_k\}\)
and the branch \([0,q]\), and its
inequality \(h(x_k)+h(x_0\mid x_q)\le\mu\) is the left separator
inequality of~\eqref{eq:path-left-separators}.
It is guarded once \(\{0,q\}\) is built.  Bucketing it reads off
\(D_{0q}\) the \emph{left reach} \(r(v)\) of every value \(v\) of \(x_q\),
the number of values \(a\) with \((a,v)\in D_{0q}\), and computes for each
value \(z\) of \(x_k\) the largest \(m(z)\) of \(r(v)\) over the \(v\) with a
path to \(z\), by one forward pass.  A sub-part keeps the values \(z\) with
\(2^j\le m(z)<2^{j+1}\), and rebuilds its tables.
The right separator cuts, with root term \(\{x_0\}\) and a suffix, are bucketed in the
same way from the right.

\noindentparagraph*{The value is at most the width.}
For an admissible statistics vector \(s\) in the sense of
Sec.~\ref{sec:general-acyclic}, write \(\sigma_q\defeq\sigma_{\{x_q\}}\),
\(\delta^-_q\defeq\delta_{R_q,\{x_q\}}\) and
\(\delta^+_q\defeq\delta_{R_q,\{x_{q-1}\}}\) for \(1\le q\le k\), and let
\(\lambda\in[0,\sigma_0]\).
For a triangle \(p<q<r\) define
\[
  c(p,q,r)
    \defeq
  \sigma_q+\overleftarrow c(p,q)+\overrightarrow c(q,r),
\]
\[
  \overleftarrow c(p,q)\defeq
  \begin{cases}
    \min\bigl\{\sigma_p,\ \sum_{t=p+1}^{q}\delta^-_t\bigr\}, & p\ge1,\\[2pt]
    \min\bigl\{\lambda,\ \sum_{t=1}^{q}\delta^-_t\bigr\}, & p=0,
  \end{cases}
  \qquad
  \overrightarrow c(q,r)\defeq
    \min\Bigl\{\sigma_r,\ \sum_{t=q+1}^{r}\delta^+_t\Bigr\}.
\]
The next lemma applies Lemma~\ref{lem:path-fifo} to such numbers rather
than to a polymatroid.

\begin{lemma}[Intervalization of statistics]
\label{lem:part-intervalization}
\normalfont
Let \(k\ge2\).  Let \(\sigma_0,\ldots,\sigma_k\),
\(\delta^\pm_1,\ldots,\delta^\pm_k\) and \(\lambda\) be nonnegative, with
\(\delta^-_q\le\sigma_{q-1}\), \(\delta^+_q\le\sigma_q\) and
\(\lambda\le\sigma_0\).  Suppose that
\[
  \sigma_q+\delta^-_q\le\nu_q,\qquad
  \sigma_{q-1}+\delta^+_q\le\nu_q\qquad(1\le q\le k),
  \qquad
  \sigma_k+\lambda\le\mu .
\]
Then some contiguous interval profile \(\alpha\) satisfies
\(A_\alpha(\{x_{q-1},x_q\})\le\nu_q\) for every \(q\), and
\(A_\alpha(\{x_0,x_k\})\le\mu\), and
\[
  A_\alpha(\{x_p,x_q,x_r\})\ge c(p,q,r)
  \qquad\text{for every triangle }p<q<r.
\]
\end{lemma}

\begin{proof}
Put \(S_0\defeq\lambda\) and \(S_q\defeq\sigma_q\) for \(q\ge1\), let
\(\epsilon_1\defeq\min\{\delta^-_1,\lambda\}\) and
\(\epsilon_q\defeq\delta^-_q\) for \(q\ge2\), and set
\(e_q\defeq\max\{S_q+\epsilon_q,\ S_{q-1}+\delta^+_q\}\).
Since \(\epsilon_q\le S_{q-1}\) and \(\delta^+_q\le S_q\), the hypotheses
of Lemma~\ref{lem:path-fifo} hold, and \(e_q\le\nu_q\), using
\(\lambda\le\sigma_0\) for \(q=1\).
Its profile \(\alpha\) has \(A_\alpha(\{x_{q-1},x_q\})=e_q\le\nu_q\) and
\(A_\alpha(\{x_0,x_k\})\le\lambda+\sigma_k\le\mu\).
For a triangle \(p<q<r\), Lemma~\ref{lem:path-fifo}(b) gives
\[
  A_\alpha(\{x_p,x_q,x_r\})
    =\sigma_q+\min\{S_p,\ \ell_q-\ell_p\}+\min\{S_r,\ u_r-u_q\}.
\]
Here \(u_r-u_q=\sum_{t=q+1}^r(e_t-S_{t-1})\ge\sum_{t=q+1}^r\delta^+_t\) and
\(S_r=\sigma_r\), so the last term is at least \(\overrightarrow c(q,r)\).
Also \(\ell_q-\ell_p=\sum_{t=p+1}^q(e_t-S_t)\ge\sum_{t=p+1}^q\epsilon_t\).
For \(p\ge1\) this sum is \(\sum_{t=p+1}^q\delta^-_t\) and \(S_p=\sigma_p\).
For \(p=0\), the middle term is at least
\(\min\{S_0,\sum_{t=1}^q\epsilon_t\}=\min\{\lambda,\epsilon_1+\sum_{t=2}^q\delta^-_t\}
 =\min\{\lambda,\sum_{t=1}^q\delta^-_t\}\).
Either way the middle term is at least \(\overleftarrow c(p,q)\).
\end{proof}

\begin{lemma}[The algorithm runs in the width]
\label{lem:path-walg}
\normalfont
With the triangulations of \(\mathcal P_k\) as \(\mathcal D\),
\(W_{\mathrm{alg}}(\nu,\mu)\le W(\nu,\mu)\).
\end{lemma}

\begin{proof}
Fix a state \(\mathcal A\), an admissible statistics vector \(s\) for
\(\mathcal C(\mathcal A)\), and \(h_B\in\mathrm{Poly}(s)\) for \(B\in R(\mathcal A)\).
The branch \([0,1]=\{R_1\}\) is always built, so the left separator
cuts \(\gamma_q\) with \(\{0,q\}\) built, \(q<k\), form a nonempty set.
Let \(\lambda\) be the smallest of \(\sigma_0\) and the largest
\(\lambda_{\gamma_q}\) over this set.

\emph{The numbers satisfy the hypotheses of
Lemma~\ref{lem:part-intervalization}.}
Admissibility gives \(\delta^-_q\le\sigma_{q-1}\),
\(\delta^+_q\le\sigma_q\), \(\sigma_q+\delta^-_q\le\nu_q\) and
\(\sigma_{q-1}+\delta^+_q\le\nu_q\), and
\(\sigma_k+\lambda_{\gamma_q}\le\mu\) for every \(q\), so
\(\sigma_k+\lambda\le\mu\).

\emph{Walking bound.}
Let \(B=(p,q,r)\) be a frontier triangle and \(h\defeq h_B\).
By submodularity,
\(h(x_px_qx_r)\le h(x_q)+h(x_p\mid x_q)+h(x_r\mid x_q)\), and
\(h(x_q)\le\sigma_q\).
For a polymatroid, \(h(A\mid C)\le h(A\mid S)+h(S\mid C)\), so
\(h(x_p\mid x_q)\le\sum_{t=p+1}^qh(x_{t-1}\mid x_t)\le\sum_t\delta^-_t\),
since \(h(x_{t-1}\mid x_t)=h(x_{t-1}x_t)-h(x_t)\le\delta^-_t\). Also, note that
\(h(x_p\mid x_q)\le h(x_p)\le\sigma_p\).
If \(p=0\), then \(\{0,q\}\) is built and \(q<r\le k\), so
\(h(x_0\mid x_q)\le\min\{\sigma_0,\lambda_{\gamma_q}\}\le\lambda\).
Symmetrically
\(h(x_r\mid x_q)\le\overrightarrow c(q,r)\).
So \(h_B(B)\le c(p,q,r)\).

\emph{Some frontier triangle is cheap.}
Lemma~\ref{lem:part-intervalization} gives an interval profile \(\alpha\),
feasible in every program~\eqref{eq:path-product-lp}, with
\(A_\alpha\ge c\) on all triangles.  Let
\(t\defeq\min_T\max_{B\in T}c(B)\), over the triangulations \(T\) of
\(\mathcal P_k\).  Each triangulation \(T\) contains a triangle \(B_T\) with
\(c(B_T)\ge t\), and \(\mathcal H\defeq\{B_T\}\) is a
triangulation-transversal rule.  So
\[
  t\le\min_{B\in\mathcal H}A_\alpha(B)\le\mathsf P_{\mathcal H}(\nu,\mu)
    \le W(\nu,\mu).
\]
Let \(T^*\) attain \(t\), and take, among the triangles of \(T^*\) whose
base is not built, one of least span. There is at least one such triangle, the triangle
with base \(\{0,k\}\).  By Lemma~\ref{lem:triangulation-structure}, each
of its children is a path edge or the base of a triangle of \(T^*\) of
smaller span, hence built, so it is a frontier triangle \(B^*\), and
\(h_{B^*}(B^*)\le c(B^*)\le t\le W(\nu,\mu)\).
So \(V(\mathcal A)\le W(\nu,\mu)\) for every state.
\end{proof}

\begin{proof}[Running-time assertion of Thm.~\ref{thm:path-evaluation}]
Apply Thm.~\ref{thm:general-acyclic} with the triangulations of
\(\mathcal P_k\) as \(\mathcal D\), and use
Lemma~\ref{lem:path-walg}.
The exponent of the logarithmic factor depends only on \(k\): there are at most
\((1+\log_2\N)^{2k}\) uniform parts, one label for each atom and endpoint, and along any
sequence of parts each of the \(2(k-1)\) separator cuts is bucketed at
most once, into at most \(1+\log_2\OUT\le1+2\log_2\N\) sub-parts.
\end{proof}

%% file: figures/four-cycle-bucketing.tex
\begin{figure}[t]
\centering
\begin{tikzpicture}[
  part/.style={draw=NoteMuted!60, fill=FigGrayFill, rounded corners=3pt,
    line width=.6pt, align=center, inner sep=5pt, font=\footnotesize,
    text=FigInk},
  grp/.style={draw=#1, fill=#1!6, rounded corners=3pt, line width=.8pt,
    text width=3.95cm, align=left, inner sep=5pt, font=\footnotesize,
    text=FigInk},
  arr/.style={-{Stealth[length=1.9mm,width=1.5mm]}, draw=FigLine,
    line width=.7pt},
  pay/.style={font=\scriptsize, text=NoteMuted}]
  \node[part] (p) at (0,0) {%
    each part \(J''\): label \(b\) of \(\deg_{R_{xy}}(y)\),
    bucket \(j\) of the cut at \(yw\)\\[2pt]
    {\scriptsize\color{NoteMuted}%
     \(|\Pi_yJ''|\le\N/2^b\),\qquad
     \(|\Pi_xJ''|\le\OUT/2^j\),\qquad
     every key \(yw\) has \(<2^{j+1}\) values \(z\)}};
  \node[grp=PlanA, anchor=north] (g1) at (-4.55,-1.25) {%
    \((i)\)\enspace\(R_{xy}\Join R_{yz}\)\\[1pt]
    \(\le|R_{yz}|\cdot\max_y\deg_{R_{xy}}(y)\)\\
    \(<\N\cdot2^{b+1}\)\\[2pt]
    {\scriptsize\color{NoteMuted}paid by
     \(h(yz)+h(x\mid y)\)}};
  \node[grp=PlanB, anchor=north] (g2) at (0,-1.25) {%
    \((ii)\)\enspace\(R_{xy}\Join R_{yz}\)\\[1pt]
    \(\le|R_{yz}|\cdot|\Pi_xJ''|\)\\
    \(\le\N\cdot\OUT/2^{j}\)\\[2pt]
    {\scriptsize\color{NoteMuted}paid by \(h(yz)+h(x)\)}};
  \node[grp=PlanC, anchor=north] (g3) at (4.55,-1.25) {%
    \((iii)\)\enspace\(R_{wx}\Join T_{xyw}\Join T_{yzw}\)\\[1pt]
    \(<|R_{wx}|\cdot|\Pi_yJ''|\cdot2^{j+1}\)\\
    \(<\N\cdot(\N/2^b)\cdot2^{j+1}\)\\[2pt]
    {\scriptsize\color{NoteMuted}paid by
     \(h(xw)+h(y)+h(z\mid yw)\)}};
  \foreach \g in {g1,g2,g3} \draw[arr] (p.south) -- (\g.north);
  \node[part, anchor=north, text width=12.6cm] (r) at (0,-3.55) {%
    the three bounds multiply to \(4\N^4\OUT\), so the smaller join has
    at most \((4\N^4\OUT)^{1/3}\) tuples\\[1pt]
    {\scriptsize\color{NoteMuted}build it, project it onto \(xyz\),
    and store it as \(T'_{xyz}\)}};
  \foreach \g in {g1,g2,g3} \draw[arr] (\g.south) -- (\g.south |- r.north);
\end{tikzpicture}
\caption{The algorithm for rule~\eqref{eq:four-cycle-rule}, in one
part \(J''\).  Each group of~\eqref{eq:four-cycle-groups} is a join that
covers the head \(xyz\), whose size is bounded by the counts below it;
the group's entropy terms pay for these counts.  Groups \((i)\) and \((ii)\)
bound the same join in two ways.}
\label{fig:four-cycle-bucketing}
\end{figure}

%% file: sections/conclusion.tex
\section{Conclusion and Future Work}

In this paper, we studied how entropic inequalities can be used to obtain bounds on the size of models for
conjunctive queries with projection. We introduce the notion of recoupling and use it to generate a hierarchy of interesting cut inequalities.
Using the cut inequalities, we present a novel algorithm that recovers the output-optimal
bounds for acyclic queries with equal relation sizes up to
polylogarithmic factors and matches the exact bound for paths with outputs at
both ends for all input sizes.

Our work leaves several interesting directions for future research. First, we would like to find other interesting classes of inequalities between level 4 and 5 in the hierarchy. Second, for unequal input cardinalities, we were only able to obtain tight bounds for path queries. It remains open to find other classes of acyclic queries for which we can obtain tight bounds using Shannon-based inequalities. Even for the four cycle query, it is open whether tight bounds can be obtained using Shannon-based inequalities. Finally, our bounds use
only the sizes of the input relations and \(\OUT\). Extending recoupling
to degree constraints and other statistics of the instance remains an interesting direction for future work.

\paragraph{AI Use.} Generative AI tools were used to assist with
editing the text and figures, and
checking the consistency of the presentation. They were also
used to help review proofs in the paper. The authors wrote and verified all
results and proofs, and take full responsibility for the content.

%% file: sections/related-work.tex
\section{Related Work}
\label{app:related-work}

\subsection{Cardinality Bounds and the Plans Derived from Them}

Most of the theory we build on derives an upper bound on the number of
answers from statistics on the input, and then turns a proof of that
bound into an algorithm that runs within it. Many of the resulting
algorithms split the input by degree, an idea that has been used in graph algorithms. Itai and Rodeh~\cite{ItaiRodeh1977} gave an
\(O(m^{3/2})\)-time algorithm for finding a triangle in a graph with
\(m\) edges. Alon, Yuster, and Zwick~\cite{AlonYusterZwick1997}
used degree partitioning to find cycles of a given length in a graph: a path through a
low-degree vertex can be extended in only a few ways, and the
high-degree vertices are few enough to be handled separately.

For relational joins, Atserias, Grohe, and
Marx~\cite{AtseriasGroheMarx2013} bounded the size of a full join by the
product of the input relation sizes, each raised to its weight in a
fractional edge cover of the query, and showed that the best cover gives
a tight bound. The upper bound follows from Shearer's
lemma~\cite{ChungGrahamFranklShearer1986}. Gottlob et
al.~\cite{GottlobLeeValiantValiant2012} carried the entropy argument
over to queries with functional dependencies, where a dependency
\(X\to Y\) contributes the constraint \(h(Y\mid X)=0\), and Gogacz and
Toru\'nczyk~\cite{GogaczTorunczyk2017} later proved that the entropic
bound of Gottlob et al.\ is tight. On the algorithmic side, Ngo et
al.~\cite{NgoPoratReRudra2018} computed every full join within the AGM
bound, using the degrees of values to decide which partial tuples to
extend.

A single tree decomposition is not always enough.
Marx~\cite{Marx2013} let the choice of decomposition depend on the
instance, through the submodular function that measures bag sizes, and
answered Boolean conjunctive queries in time
\(O(\N^{O(\mathrm{subw}(Q))})\), where \(\mathrm{subw}(Q)\) is the
submodular width. Assuming the Exponential Time Hypothesis, bounded
submodular width characterizes the classes of hypergraphs on which these
queries are fixed-parameter tractable.
\textsf{PANDA}~\cite{AboKhamisNgoSuciu2017,AboKhamisNgoSuciu2025}
extends this approach to queries with free variables under arbitrary
degree constraints. It expresses the choice among decompositions as a
disjunctive datalog rule, and turns a Shannon inequality proved from the
degree constraints into an algorithm that computes a model of the rule
within the corresponding bound, up to a polylogarithmic factor.
\textsf{PANDAExpress}~\cite{AboKhamisNgoSuciu2026} reduces this overhead
to a single logarithmic factor.
Abo Khamis, Hu, and Suciu~\cite{AboKhamisHuSuciu2025} extended
submodular width to account for fast matrix multiplication when
evaluating Boolean conjunctive queries.

These bounds, and the algorithms built from them, are stated for the
worst-case instance that satisfies the input statistics, so the number
of answers plays no part in them. In our setting the number of answers
is at most \(\OUT\), and we use this to limit the size of the tables
needed to cover the full join. We also partition by degree, but on each
branch of a cut we count distinct outputs. Once the branch tables are
built, we group the root values by the largest product of branch degrees
that each one supports. A root value whose product is at least \(d\)
yields at least \(d\) distinct answers, so at most \(\OUT/d\) root values
fall into that group. The algorithm forms these groups, which we call
\emph{bucketing} a cut, without knowing \(\OUT\) in advance
(Lemma~\ref{lem:bucket}). Shannon inequalities do not always suffice
here. For the acyclic query of Thm.~\ref{thm:acyclic-shannon-barrier},
Shannon inequalities and recouplings alone do not give the best size
bound, and adding the non-Shannon inequality of Zhang and
Yeung~\cite{ZhangYeung1998} strictly improves it.

\subsection{Output-Sensitive Evaluation}

Bounds in terms of the input size alone can be far from the optimal when
the answer is small. The gap is widest for queries with projections,
where many witnesses can map to the same answer. There are several results in the literature that are output-sensitive. Yannakakis's
algorithm~\cite{Yannakakis1981} evaluates an acyclic conjunctive query in
\(O(\N\cdot\OUT)\) time and decides in \(O(\N)\) time whether the answer
is empty. Bagan, Durand, and Grandjean~\cite{BaganDurandGrandjean2007}
showed that free-connex acyclic queries admit linear preprocessing
followed by enumeration with constant delay, for \(O(\N+\OUT)\) total
time. They also showed that, unless Boolean matrix multiplication can be
done in quadratic time, no other self-join-free acyclic query admits
this.

For acyclic queries that are not free-connex, enumerating witnesses and
then projecting can spend most of its time on answers it has already
produced. Deep et al.~\cite{DeepZhaoFanKoutris2024} gave output-sensitive
algorithms for acyclic queries with arbitrary free variables that improve
on the \(O(\N\cdot\OUT)\) bound. Hu~\cite{Hu2025} then evaluated acyclic
join-aggregate queries in \(O(\N\cdot\OUT^{1-1/w}+\OUT)\) time in the
semiring model, where \(w\) is the free-connex fractional hypertree width
of the query, and proved a matching lower bound. Since \(w=1\) exactly for
free-connex queries, this recovers the linear bound in that case.
Fan, Koutris, and Zhao~\cite{FanKZ24} characterized the circuit size of
joins by an entropic width. App.~\ref{app:circuits} extends this to the
output-aware width of every query.

Branch cuts recover this bound for acyclic queries when all input
relations share a common size cap. For paths with free variables at both
ends, keeping a separate cap for each relation gives the exact exponent
of the model size at each size profile, together with an evaluation
algorithm that attains it up to input, output, and polylogarithmic costs
(Thm.~\ref{thm:path-evaluation}).

For a two-edge path, the endpoint pairs are precisely the nonzero entries
of the Boolean product of the two relation matrices, regardless of how
many witnesses each pair has. Amossen and Pagh~\cite{AmossenPagh2009}
studied this connection for sparse matrices; Deep, Hu, and
Koutris~\cite{DeepHuKoutris2020} and Hu~\cite{Hu2024} used fast matrix
multiplication for output-sensitive join-project evaluation.

\subsection{Join Dependencies and Recoupling}

Recoupling, which our proofs use throughout, is closely tied to the
classical theory of join dependencies. Fagin~\cite{Fagin1977} introduced
multivalued dependencies and showed that a relation satisfies one exactly
when it is the join of two of its projections. Lee~\cite{Lee1987}
characterized these dependencies, and acyclic join dependencies more
generally, by identities on the entropy of the uniform distribution over
the relation. Kenig and Weinberger~\cite{KenigWeinberger2023} used the
amount by which these identities fail to bound the loss of an acyclic
join dependency, that is, the number of spurious tuples that the join
introduces.

In the same terms, the uniform distribution on a relation is unchanged by
recoupling along a tree decomposition exactly when the relation is the
join of its bag projections (Sec.~\ref{sec:recoupling-sub}). Our proofs
apply recoupling in a different situation. There the relation is a
sample of the full join, and it is the sample, not the join, that may be
missing combinations of tuples. Recoupling across a separator can
therefore give positive probability to answers that are missing from the
sample, without introducing a single tuple outside the join.

\subsection{Other Related Work}

A separate line of work measures the cost of a join on a particular
instance by the size of a certificate that the output is correct, rather
than by the sizes of the relations. \textsf{Minesweeper}~\cite{NgoNguyenReRudra2014}
uses certificates made of comparisons between input values. If two
relations have disjoint key ranges, for example, a single comparison
certifies that their join is empty, however large the relations are.
\textsf{Tetris}~\cite{AboKhamisNgoReRudra2016} works with geometric
boxes that represent gaps in the indexes, and resolves them to rule out
whole regions of candidate tuples at once. In both cases an algorithm is
judged by how close its cost comes to the size of the smallest
certificate of the given kind.

%% file: sections/appendix-entropic.tex
\section{Shannon Closures of Recouplings}
\label{app:entropic}
\label{app:words}

\input{sections/appendix-words}

%% file: sections/appendix-words.tex
Levels 2--4 of Fig.~\ref{fig:hierarchy} apply the output inequality to
the recouplings of \(P\) across one separation, along a tree
decomposition, and across a sequence of separations.
For each level, we define the strongest inequality on \(h_P\) that
Shannon inequalities derive from these recouplings: the value
\(\lambda(h_P)\) of a linear program, with
\(\lambda(h_P)\le\log|J_{\OutputVars}|\) for every distribution \(P\)
supported on \(J\).
The cuts of Sec.~\ref{sec:separator-inequalities} are linear consequences
of these closures: the directional separator inequalities of the closure
of a separation, the chain-rule cuts of the closure of a tree
decomposition, and cut~\eqref{eq:four-cycle-cut} of the
closure of a sequence of two crossing separations.
Tree decompositions, their sides \(U_\tau\), \(V_\tau\), and separators
\(K_\tau\) are as in Sec.~\ref{sec:recoupling-sub}.

\subsection{One Separation}
\label{sec:separator-entropy}

The entropy-level counterpart of Thm.~\ref{thm:recoupling-join} for a
separation is the following.

\begin{definition}[Recoupled profile]
\label{def:recoupled-profile}
Let \((B_0,B_1)\) be a separation with separator \(K\), and let
\(h\) be a polymatroid on \(\Attrs\).
A \emph{recoupled profile} of \(h\) is a polymatroid \(g\) on \(\Attrs\)
such that
\begin{enumerate}
  \item[\textup{(1)}] \(g(S)=h(S)\) for every \(S\subseteq B_0\) and
    every \(S\subseteq B_1\), and
  \item[\textup{(2)}] \(I_g(B_0;B_1\mid K)=0\).
\end{enumerate}
\end{definition}

By Thm.~\ref{thm:recoupling-join}, the entropy function of the recoupling
\(\recoup{P}\) of a distribution \(P\) supported on \(J\) is a recoupled
profile of \(h_P\).
The strongest inequality obtainable from one separation is given by
\[
  \lambda_{B_0,B_1}(h)
    \defeq
  \min\bigl\{g(\OutputVars)\ :\ g\text{ a recoupled profile of }h\bigr\}.
\]
We set the value to \(+\infty\) if no such profile exists.
For \(h=h_P\), the actual recoupling always supplies a feasible profile.
The minimum asks how much output entropy the preserved marginals and
conditional independence force, using only Shannon inequalities.

\begin{proposition}[Shannon closure of a recoupling]
\label{prop:recoupling-closure}
\normalfont
Assume \(J\ne\varnothing\), and fix a separation \((B_0,B_1)\).
Every distribution \(P\) supported on \(J\) satisfies
\[
  \lambda_{B_0,B_1}(h_P)\le\log|J_{\OutputVars}|.
\]
Moreover, on its feasible domain \(\lambda_{B_0,B_1}\) is convex and piecewise linear,
so the inequality is equivalent to finitely many linear inequalities
in \(h_P\).
\end{proposition}

\begin{proof}
By Thm.~\ref{thm:recoupling-join}, \(h_{\recoup{P}}\) is a recoupled
profile of \(h_P\), so
\(\lambda_{B_0,B_1}(h_P)\le h_{\recoup{P}}(\OutputVars)
  \le\log|J_{\OutputVars}|\).
The minimization is a linear program with constraints linear in \(h\)
and \(g\).
Add \(g(\OutputVars)\le u\) and eliminate \(g\): the feasible pairs
\((h,u)\) form a polyhedron, upward closed in \(u\).
Thus, on its feasible domain, the value is the maximum of finitely many
linear functions of \(h\).
\end{proof}

\noindentparagraph*{Separator decoding.}
Every lower bound on \(g(\OutputVars)\) that holds for all recoupled
profiles of \(h\) is a lower bound on \(\lambda_{B_0,B_1}(h)\).
The following identity isolates the part of \(g(\OutputVars)\) that \(h\)
does not determine.

\begin{lemma}[Separator decoding]
\label{lem:separator-decoding}
\normalfont
Fix a separation \((B_0,B_1)\) and an output cover
\((\OutputVars_0,\OutputVars_1)\).
Every recoupled profile \(g\) of a polymatroid \(h\) satisfies
\begin{align}
  g(\Attrs)
    &=h(B_0)+h(B_1)-h(K),
\label{eq:recoupling-full}\\
  g(\OutputVars)
    &=h(\OutputVars_0\cup K)+h(\OutputVars_1\cup K)-h(K)
      -g(K\mid\OutputVars).
\label{eq:recoupling-output}
\end{align}
\end{lemma}

\begin{proof}
The first identity restates \(I_g(B_0;B_1\mid K)=0\), using
agreement on each side.
For polymatroids, conditional mutual information is monotone in its first
two arguments: for \(S'\subseteq S\),
\(I_g(S;T\mid W)=I_g(S';T\mid W)+I_g(S\setminus S';T\mid W\cup S')\), and
both terms are nonnegative by submodularity.
Since it is an output cover, \(\OutputVars_0\cup K\subseteq B_0\) and
\(\OutputVars_1\cup K\subseteq B_1\), so
\(I_g(\OutputVars_0\cup K;\OutputVars_1\cup K\mid K)=0\), that is,
\(g(\OutputVars\cup K)=h(\OutputVars_0\cup K)+h(\OutputVars_1\cup K)-h(K)\).
Since \(\OutputVars=\OutputVars_0\cup\OutputVars_1\), subtracting
\(g(K\mid\OutputVars)\) gives the second identity.
\end{proof}

In~\eqref{eq:recoupling-output}, every term except the last is determined
by \(h\).
The last term is the uncertainty about the separator that remains once
the outputs of both sides are known.
It mixes the two sides, so it is not determined by \(h\).
Each closed form comes from an upper bound on it that holds for every
recoupled profile, and hence from a lower bound on
\(\lambda_{B_0,B_1}\).

\noindentparagraph*{Closed forms.}
Let \(g\) be any recoupled profile of a polymatroid \(h\), for a separation
with an output cover \((\OutputVars_0,\OutputVars_1)\).
Decoding the separator from the outputs of the \(\OutputVars_0\)-side alone,
and using that \(g\) and \(h\) agree on subsets of
\(\OutputVars_0\cup K\),
\[
  g(K\mid\OutputVars)
    \le g(K\mid \OutputVars_0)
    =h(\OutputVars_0\cup K)-h(\OutputVars_0),
\]
so~\eqref{eq:recoupling-output} gives
\(g(\OutputVars)\ge h(\OutputVars_0)+h(\OutputVars_1\mid K)\), and
exchanging the sides gives the other directional inequality.
So \(\lambda_{B_0,B_1}\) implies both directional inequalities of
Prop.~\ref{prop:general-cut-entropy}.
For full output, \(\OutputVars=\Attrs\), every recoupled profile takes
the value~\eqref{eq:recoupling-full} at \(\Attrs\), so for \(h=h_P\),
Prop.~\ref{prop:recoupling-closure} is the full separator inequality
\(h_P(B_0)+h_P(B_1)-h_P(K)\le\log|J|\) of Prop.~\ref{prop:general-cut-entropy}
with output cover \((B_0,B_1)\).

\subsection{Tree Decompositions}
\label{app:td-closure}

Recoupling along a tree decomposition gives a distribution that agrees
with \(P\) on every bag and is conditionally independent across every
tree edge (Thm.~\ref{thm:recoupling-join}).

For a polymatroid \(h\) on \(\Attrs\), a \emph{\(\mathcal T\)-profile} of
\(h\) is a polymatroid \(g\) on \(\Attrs\) with \(g(S)=h(S)\) for every
subset \(S\) of a bag and \(I_g(U_\tau;V_\tau\mid K_\tau)=0\) for every
tree edge \(\tau\).
Let
\[
  \lambda_{\mathcal T}(h)
    \defeq
  \min\bigl\{g(\OutputVars):\ g\text{ a }\mathcal T\text{-profile of }h\bigr\}.
\]
Again, the value is \(+\infty\) if there is no feasible profile.
A separation \((B_0,B_1)\) is the tree decomposition with the two
bags \(B_0\) and \(B_1\); its \(\mathcal T\)-profiles are the
recoupled profiles, and \(\lambda_{\mathcal T}=\lambda_{B_0,B_1}\).

\begin{proposition}[Shannon closure of a tree decomposition]
\label{prop:td-closure}
\normalfont
Assume \(J\ne\varnothing\), and let \(\mathcal T\) be a tree decomposition
of the body.
Every distribution \(P\) supported on \(J\) satisfies
\[
  \lambda_{\mathcal T}(h_P)\le\log|J_{\OutputVars}|.
\]
For a separation, this is Prop.~\ref{prop:recoupling-closure}.
\end{proposition}

\begin{proof}
The entropy function of the actual recoupling along \(\mathcal T\) is a
\(\mathcal T\)-profile of \(h_P\), by Thm.~\ref{thm:recoupling-join}.
It is a feasible witness for the minimum, so
\[
  \lambda_{\mathcal T}(h_P)
    \le h_{\recoup{P}}(\OutputVars)
    \le\log|J_{\OutputVars}|.\qedhere
\]
\end{proof}

Root \(\mathcal T\) at a bag, and let \(K_B\) and \(\OutputVars_B\) be as in
Sec.~\ref{sec:branch-cuts}.

\begin{proposition}[Chain-rule cuts from the closure]
\label{prop:chain-rule-closure}
\normalfont
For every polymatroid \(h\) on \(\Attrs\),
\[
  \sum_{B}h(\OutputVars_B\mid K_B)\le\lambda_{\mathcal T}(h).
\]
With Prop.~\ref{prop:td-closure}, this gives
Thm.~\ref{thm:chain-rule-cut} again.
\end{proposition}

\begin{proof}
Let \(g\) be a \(\mathcal T\)-profile of \(h\).
The chain-rule argument of Thm.~\ref{thm:chain-rule-cut} uses only
Shannon inequalities and the edge conditional independences, so it
applies to \(g\) as well.
Each output belongs to \(\OutputVars_B\) for exactly one bag: the bag closest to
the root that contains it.
Thus the sets \(\OutputVars_B\) partition \(\OutputVars\).
List the bags in parent-before-child order, and let \(\OutputVars_{<s}\) and
\(B_{<s}\) be the unions of the earlier output blocks and bags.
Then
\begin{align*}
  g(\OutputVars)
    &=\sum_s g(\OutputVars_{B_s}\mid \OutputVars_{<s})
      \ge\sum_s g(\OutputVars_{B_s}\mid B_{<s})\\
    &=\sum_s g(\OutputVars_{B_s}\mid K_{B_s})
      =\sum_B h(\OutputVars_B\mid K_B).
\end{align*}
The inequality gives away all earlier variables, not just their outputs.
The next equality uses
\(I_g(\OutputVars_{B_s};B_{<s}\mid K_{B_s})=0\), which follows from independence
across the parent edge; for the root, both conditioning sets are empty.
The last equality uses agreement with \(h\) inside each bag.
Minimize over \(g\); if there is no profile, the claim is immediate.
\end{proof}

The chain rule drops the differences
\(g(\OutputVars_{B_s}\mid \OutputVars_{B_0}\cup\dots\cup \OutputVars_{B_{s-1}})-g(\OutputVars_{B_s}\mid B_{<s})\), so the
inequality can be strictly weaker than Prop.~\ref{prop:td-closure}.

\subsection{Sequences of Separations}
\label{sec:words}

A recoupled profile is conditionally independent across one separator.
Since Thm.~\ref{thm:recoupling-join} returns a distribution that is
again supported on \(J\), recoupling can be iterated.

\noindentparagraph*{Chains.}
A \emph{sequence of separations} is a finite sequence
\(\boldsymbol\sigma=\sigma_1\cdots\sigma_n\), with
\(\sigma_t=(B_0^t,B_1^t)\) and separator \(K^t\).
The separations need not be distinct, and they may cross.
For a polymatroid \(h\) on \(\Attrs\), a \emph{\(\boldsymbol\sigma\)-chain} from \(h\) is a
sequence of polymatroids \(g_0,g_1,\ldots,g_n\) on \(\Attrs\) such that
\(g_0=h\) and, for every \(t\), \(g_t\) is a recoupled profile of
\(g_{t-1}\) across \(\sigma_t\)
(Definition~\ref{def:recoupled-profile}):
\begin{enumerate}
  \item[\textup{(1)}] \(g_t(S)=g_{t-1}(S)\) for every
    \(S\subseteq B_0^t\) and every \(S\subseteq B_1^t\), and
  \item[\textup{(2)}] \(I_{g_t}(B_0^t;B_1^t\mid K^t)=0\).
\end{enumerate}
Let
\[
  \lambda_{\boldsymbol\sigma}(h)
    \defeq
  \min\bigl\{g_n(\OutputVars):\ (g_0,\ldots,g_n)\text{ a \(\boldsymbol\sigma\)-chain from }h\bigr\},
\]
with \(\lambda_{\boldsymbol\sigma}(h)\defeq+\infty\) when no \(\boldsymbol\sigma\)-chain exists.
The constraints are linear in \((g_0,\ldots,g_n)\) and
\(g_n(\OutputVars)\ge0\), so the minimum is attained whenever a chain
exists.

\begin{theorem}[Iterated recoupling]
\label{thm:word-validity}
\normalfont
Assume \(J\ne\varnothing\).
For every sequence of separations \(\boldsymbol\sigma\) and every distribution \(P\) supported on \(J\),
\[
  \lambda_{\boldsymbol\sigma}(h_P)\le\log|J_{\OutputVars}|.
\]
\end{theorem}

\begin{proof}
Let \(P_0\defeq P\), and let \(P_t\) be the recoupling of \(P_{t-1}\) across
\(\sigma_t\).
By induction on \(t\), Thm.~\ref{thm:recoupling-join} shows that \(P_t\)
is supported on \(J\) and that \(h_{P_t}\) is a recoupled profile of
\(h_{P_{t-1}}\) across \(\sigma_t\).
Thus \((h_{P_0},\ldots,h_{P_n})\) is a \(\boldsymbol\sigma\)-chain from \(h_P\), and
\[
  \lambda_{\boldsymbol\sigma}(h_P)\le h_{P_n}(\OutputVars)\le\log|J_{\OutputVars}|.
  \qedhere
\]
\end{proof}

Only the support of \(P_{t-1}\) is used at step \(t\), so repeated and
crossing separations need no further argument.
The empty sequence has the single chain \((h)\), so it gives the output
inequality \(h_P(\OutputVars)\le\log|J_{\OutputVars}|\); a sequence of length one
gives Prop.~\ref{prop:recoupling-closure}.
The value \(\lambda_{\boldsymbol\sigma}(h)\) is again a linear program, now with one
auxiliary polymatroid per separation in the sequence and \(h\) only in the agreement
constraints of \(g_1\).

\noindentparagraph*{Tree decompositions as sequences.}
The tree edges of a tree decomposition give separations that never cross,
and recoupling across them in turn, in any order, gives a
\(\mathcal T\)-profile.

\begin{proposition}[Tree decompositions as sequences of separations]
\label{prop:td-word}
\normalfont
Let \(\mathcal T\) be a tree decomposition of the body, and let
\(\boldsymbol\sigma=\tau_1\cdots\tau_n\) list its tree edges in any order, each as the
separation \((U_\tau,V_\tau)\).
Then the last polymatroid of every \(\boldsymbol\sigma\)-chain from \(h\) is a
\(\mathcal T\)-profile of \(h\).
Consequently \(\lambda_{\boldsymbol\sigma}(h)\ge\lambda_{\mathcal T}(h)\) for every
polymatroid \(h\).
\end{proposition}

For polymatroids, a chain must agree with \(h\) on whole sides at
intermediate steps, not only on bags, so
\(\lambda_{\boldsymbol\sigma}\ge\lambda_{\mathcal T}\) may be strict.

\begin{proof}[Proof of Prop.~\ref{prop:td-word}]
\noindent\textup{(Nested sides).}
Let \(\tau\ne\tau'\) be tree edges.
Removing \(\tau'\) leaves two subtrees; let \(T'\) be the one that contains
neither endpoint of \(\tau\).
It is connected and avoids \(\tau\), so it lies in one component of the
tree with \(\tau\) removed, and the other component lies in the
complement of \(T'\).
Hence the sides can be labeled \(\tau=(A_0,A_1)\) and \(\tau'=(C_0,C_1)\) so
that
\[
  A_0\subseteq C_0,
  \qquad
  C_1\subseteq A_1.
\]

\stepskip
\noindent\textup{(Bags).}
Let \((g_0,\ldots,g_n)\) be a \(\boldsymbol\sigma\)-chain from \(h\).
Every bag lies in a side of every tree edge, so condition~(1) gives
\(g_t(S)=g_{t-1}(S)\) for every \(S\) inside a bag, and hence
\(g_n(S)=h(S)\).

\stepskip
\noindent\textup{(Old independences survive).}
The new cut is independent by condition~(2); we show that it cannot undo
an earlier independence.
Let \(g\) and \(g'\) be the profiles before and after the new cut
\((A_0,A_1)\), and let \((C_0,C_1)\) be an earlier cut, labeled as above.
Write
\[
  M\defeq C_0\cap A_1,\qquad K\defeq A_0\cap A_1,\qquad
  K'\defeq C_0\cap C_1.
\]
Then \(C_0=A_0\cup M\), \(A_1=M\cup C_1\), and \(K,K'\subseteq M\).
Think of \(A_0,M,C_1\) as left, middle, and right regions, possibly
overlapping.
The new cut preserves the whole middle/right profile, so
\[
  I_{g'}(M;C_1\mid K')
    =I_g(M;C_1\mid K')
    \le I_g(C_0;C_1\mid K')=0.
\]
It also makes the left independent of the right given the middle:
\[
  0=I_{g'}(A_0;A_1\mid K)
    =I_{g'}(A_0;M\mid K)+I_{g'}(A_0;C_1\mid M).
\]
Both terms are nonnegative, so \(I_{g'}(A_0;C_1\mid M)=0\).
One more chain rule now recovers the old independence:
\[
  I_{g'}(C_0;C_1\mid K')
    =I_{g'}(M;C_1\mid K')+I_{g'}(A_0;C_1\mid M)=0.
\]
These are Shannon identities and inequalities, valid for every
polymatroid.
Induction therefore preserves all previously processed tree edges.

Thus \(g_n\) agrees with \(h\) on every bag and is conditionally
independent across every tree edge, so it is a \(\mathcal T\)-profile of
\(h\), and \(g_n(\OutputVars)\ge\lambda_{\mathcal T}(h)\).
Minimizing over chains gives \(\lambda_{\boldsymbol\sigma}(h)\ge\lambda_{\mathcal T}(h)\).
\end{proof}

\noindentparagraph*{Crossing separations: the four-cycle.}
\label{sec:four-cycle-sequence-proof}
\begin{example}[Crossing the two diagonals of a four-cycle]
\label{ex:four-cycle-sequence}
Take the cycle \(xy,yz,zw,wx\) with all four variables output.
For every distribution \(P\) supported on its join \(J\), recoupling
first across \(xz\) and then across \(yw\) gives
\begin{equation}
  \cterm{h_P(x\mid y)+h_P(z\mid w)+h_P(y\mid xz)+h_P(w\mid xz)}
  \le \log|J|.
  \label{eq:four-cycle-cut}
\end{equation}
For one such \(P\), this inequality gives \(|J|\ge 16\), whereas the best
bound from a single tree decomposition at the same \(P\) is \(|J|\ge 8\).
We derive the inequality and construct this distribution below.
\end{example}

\noindent
Example~\ref{ex:four-cycle-sequence} recouples the four-cycle with
\(\OutputVars=\Attrs\) across its crossing separations
\(\sigma_{xz}=(\{x,y,z\},\{x,z,w\})\) and
\(\sigma_{yw}=(\{x,y,w\},\{y,z,w\})\), in this order
(Fig.~\ref{fig:four-cycle-sequence}).
Cut~\eqref{eq:four-cycle-cut} uses only Shannon inequalities, agreement on
the sides, and the two conditional independences, so the same derivation applies to every
\(\sigma_{xz}\sigma_{yw}\)-chain \((h,g_1,g_2)\) from a polymatroid \(h\):
\[
\begin{aligned}
  g_2(\Attrs)&=g_1(xyw)+g_1(yzw)-g_1(yw),&
  g_1(xyw)&\ge g_1(xy)+g_1(w\mid xyz)=h(xy)+h(w\mid xz),\\
  g_1(yw)&\le h(y)+h(w),&
  g_1(yzw)&\ge g_1(zw)+g_1(y\mid xzw)=h(zw)+h(y\mid xz).
\end{aligned}
\]
Hence
\[
  \lambda_{\sigma_{xz}\sigma_{yw}}(h)
    \ge h(x\mid y)+h(z\mid w)+h(y\mid xz)+h(w\mid xz).
\]
Compared with the tree cut with bags \(xyz\) and \(xzw\), the sequence
replaces \(h_P(xz)\) by \(h_P(x\mid y)+h_P(z\mid w)\).
It is stronger than that cut exactly when
\(I_P(x;z)>I_P(x;y)+I_P(z;w)\): the diagonal variables are more closely
tied to each other than to their neighbors.
For a strict separation, let \(y,w\) be independent fair bits and set
\(x=z=y\oplus w\). Each of the four conditional entropies above is then
one bit, whereas \(\lambda_{\sigma_{yw}}(h_P)=2\) and
\(\lambda_{\sigma_{xz}}(h_P)=3\); every tree edge of a tree decomposition
induces a trivial separation, \(\sigma_{yw}\), or \(\sigma_{xz}\), so every
bound of Prop.~\ref{prop:td-closure} at \(h_P\) is at most \(3\).
Thus the inequality of this sequence excludes \(h_P\) with \(\log\OUT=3\),
while every inequality of Props.~\ref{prop:recoupling-closure}
and~\ref{prop:td-closure} holds.
The order matters: \(P\) is already conditionally independent across
\(\sigma_{yw}\), so the sequence \(\sigma_{yw}\sigma_{xz}\) gives at most \(3\).

\input{figures/four-cycle-sequence}

Crossing sequences also improve rule bounds: on the \(2\times3\) grid of
App.~\ref{app:grid}, one sequence of two crossing separations gives the
exact value of a rule where all tree decompositions together fall short.
Both bodies are cyclic.
Whether crossing sequences ever give a stronger bound for an acyclic
body, and whether sequences of bounded length already give the bound
of level~4, are open.

%% file: figures/four-cycle-sequence.tex
\begin{figure}[t]
\centering
\begin{tikzpicture}[
  var/.style={circle,draw=FigLine,fill=FigPaper,text=FigInk,line width=.7pt,
    minimum size=13pt,inner sep=0pt,font=\footnotesize},
  atom/.style={draw=FigLine!75,line width=1.1pt,line join=round},
  diag/.style={draw=CutRed,densely dashed,line width=.8pt},
  cutlab/.style={font=\scriptsize,text=CutRed,inner sep=1pt},
  panelTitle/.style={font=\footnotesize,inner sep=1pt,anchor=base},
  count/.style={font=\scriptsize,text=FigInk,inner sep=1pt,anchor=base},
  gridAxis/.style={font=\scriptsize,text=FigLine,inner sep=1pt},
  card/.style={draw=FigLine!35,fill=FigGrayFill,rounded corners=2pt,
    line width=.4pt},
  off/.style={draw=FigLine!45,line width=.3pt,fill=FigPaper},
  seqArrow/.style={-{Stealth[length=1.6mm,width=1.2mm]},draw=FigLine,
    line width=.7pt,line cap=round,line join=round},
  steplab/.style={font=\scriptsize,text=CutRed,inner sep=1.5pt},
  cilab/.style={font=\scriptsize,text=NoteMuted,inner sep=1.5pt}
]
\def\gs{.25}
\def\tuples#1#2#3{%
  \begin{scope}[shift={(#1)}]
    \filldraw[card] (-2.25*\gs,-2.25*\gs) rectangle (2.25*\gs,2.25*\gs);
    \foreach \gr in {0,...,3}{\foreach \gc in {0,...,3}{
      \pgfmathtruncatemacro\bx{div(\gr,2)}\pgfmathtruncatemacro\bz{mod(\gr,2)}
      \pgfmathtruncatemacro\by{div(\gc,2)}\pgfmathtruncatemacro\bw{mod(\gc,2)}
      \pgfmathtruncatemacro\on{#3}
      \ifnum\on=1
        \fill[#2,draw=FigPaper,line width=.25pt]
          ({(\gc-1.5)*\gs},{(1.5-\gr)*\gs}) circle (1.9pt);
      \else
        \draw[off] ({(\gc-1.5)*\gs},{(1.5-\gr)*\gs}) circle (.65pt);
      \fi}}
  \end{scope}}
\def\xorlaw{(\bx==\bz)&&(\bx==mod(\by+\bw,2))}
\def\copylaw{\bx==\bz}
\draw[diag] (-1.02,0) -- (1.02,0) node[cutlab,right] {$\sigma_{xz}$};
\draw[diag] (0,-1.02) -- (0,1.02) node[cutlab,above] {$\sigma_{yw}$};
\draw[atom] (-.68,0) -- (0,.68) -- (.68,0) -- (0,-.68) -- cycle;
\node[var] at (-.68,0) {$x$};
\node[var] at (0,.68) {$y$};
\node[var] at (.68,0) {$z$};
\node[var] at (0,-.68) {$w$};
\def\hc{.5625}%
\tuples{3.0,0}{FigBlue}{\xorlaw}
\node[gridAxis,anchor=east] at ({3.0-\hc-.04},0) {$xz$};
\node[gridAxis,anchor=south] at (3.0,{\hc+.02}) {$yw$};
\node[panelTitle,text=InkBlue] at (3.0,.95) {$P$};
\node[count] at (3.0,-.9) {\textcolor{InkBlue}{\textbf{4}} tuples};
\foreach \sg/\sn/\ci in {1/xz/{y\perp w\mid xz},-1/yw/{x\perp z\mid yw}}{
  \draw[seqArrow] ({3.0+\hc+.06},0) -- (4.0,0) |- ({6.0-\hc-.06},{1.1*\sg})
    node[pos=.75,steplab,above] {$\sigma_{\sn}$}
    node[pos=.75,cilab,below] {$\ci$};}
\tuples{6.0,1.1}{FigGold}{\copylaw}
\node[panelTitle,text=InkAmber] at (6.0,{1.1+\hc+.12}) {$P_1$};
\node[count] at (6.0,{1.1-\hc-.3}) {\textcolor{InkAmber}{\textbf{8}} tuples};
\draw[seqArrow] ({6.0+\hc+.06},1.1) -- ({8.6-\hc-.06},1.1)
  node[midway,steplab,above] {$\sigma_{yw}$}
  node[midway,cilab,below] {$x\perp z\mid yw$};
\tuples{8.6,1.1}{FigGreen}{1}
\node[panelTitle,text=InkGreen] at (8.6,{1.1+\hc+.12}) {$P_2$};
\node[count] at (8.6,{1.1-\hc-.3})
  {\textcolor{InkGreen}{\textbf{16}} tuples};
\tuples{6.0,-1.1}{FigBlue}{\xorlaw}
\node[panelTitle,text=InkBlue] at (6.0,{-1.1+\hc+.12})
  {$P$, unchanged};
\node[count] at (6.0,{-1.1-\hc-.3}) {\textcolor{InkBlue}{\textbf{4}} tuples};
\draw[seqArrow] ({6.0+\hc+.06},-1.1) -- ({8.6-\hc-.06},-1.1)
  node[midway,steplab,above] {$\sigma_{xz}$}
  node[midway,cilab,below] {$y\perp w\mid xz$};
\tuples{8.6,-1.1}{FigGold}{\copylaw}
\node[panelTitle,text=InkAmber] at (8.6,{-1.1+\hc+.12}) {$P_1$};
\node[count] at (8.6,{-1.1-\hc-.3}) {\textcolor{InkAmber}{\textbf{8}} tuples};
\end{tikzpicture}
\caption{Recoupling orders for the four-cycle of
Example~\ref{ex:four-cycle-sequence}. Red diagonals mark separators.
Each grid has rows \((x,z)\) and columns \((y,w)\), both ordered
00, 01, 10, 11; distributions are uniform on the filled dots.}
\label{fig:four-cycle-sequence}
\Description{Left, the four-cycle drawn as a diamond with x on the left, y
on top, z on the right, and w at the bottom; two red dashed diagonals
cross in the middle: sigma xz through x and z, and sigma yw through y and
w. Right, five 4 by 4 grids of dots, rows indexed by x and z, columns by y
and w. The first grid, P, has 4 dots. An arrow forks into two rows. Upper
row: sigma xz gives P 1, whose rows 00 and 11 are full, 8 dots; then sigma
yw gives P 2, with all 16 dots. Lower row: sigma yw first leaves P
unchanged, 4 dots; then sigma xz gives P 1, 8 dots.}
\end{figure}

%% file: sections/appendix-acyclic-tightness.tex
\section{Tightness of Inequalities for Acyclic Queries}
\label{app:acyclic-tightness}

In this appendix, we discuss the search for a set of inequalities that give
tight bounds on the width for arbitrary acyclic queries with cardinality constraints
of unequal cardinalities.
We give a query for which the non-Shannon inequality of Zhang and Yeung
strictly improves an upper bound on the width.

We construct a query with $11$ variables, eight non-output variables and three outputs.
The eight non-output variables \(K\) consist of four pairs
\(A=\{a_1,a_2\}\), \(B=\{b_1,b_2\}\),
\(C=\{c_1,c_2\}\), and \(D=\{d_1,d_2\}\).
The three outputs are \(O=\{y_1,y_2,y_3\}\), so \(\OutputVars=O\) in the
notation of Sec.~\ref{sec:join-results}; we write \(O\) to avoid confusion
with the arm sets \(F_i\) below.
The query, illustrated in Figure~\ref{fig:vamos-hypergraph}, is
\[
\begin{aligned}
 Q(y_1,y_2,y_3)\;:\!-\;& R(a_1,a_2,b_1,b_2,c_1,c_2,d_1,d_2)
                    \wedge \bigwedge_{v\in K} U_v(v)\wedge \bigwedge_{i=1}^{3} V_i(y_i)\\
 &{}\wedge R_{AB}(a_1,a_2,b_1,b_2)\wedge R_{AC}(a_1,a_2,c_1,c_2)
             \wedge R_{AD}(a_1,a_2,d_1,d_2)\\
 &{}\wedge R_{BC}(b_1,b_2,c_1,c_2)\wedge R_{BD}(b_1,b_2,d_1,d_2)\\
 &{}\wedge S_1(c_1,c_2,d_1,d_2,y_1)\wedge S_2(a_1,a_2,b_1,c_1,y_2)
             \wedge S_3(b_1,b_2,a_1,d_1,y_3).
\end{aligned}
\]
This is an \(\alpha\)-acyclic query: apart from the ears with the output variables,
all other relations and variables are contained in the relation $R$.
We call \(K\) the \emph{core} and \(S_1,S_2,S_3\) the \emph{arms}.
The arms are shown in green, blue, and gold, respectively, in the figure.
Each arm contains one output variable. Their sets of non-output variables are
\[
 F_1=C\cup D,\qquad F_2=A\cup\{b_1,c_1\},\qquad F_3=B\cup\{a_1,d_1\}.
\]

\begin{table}[htbp]
\caption{Input and output cardinality bounds for the acyclic query.}
\label{tab:acyclic-cardinality-bounds}
\centering
\renewcommand{\arraystretch}{1.15}\setlength{\tabcolsep}{4pt}
\begin{tabular}{@{}l@{\quad}ccccc@{\quad}c@{}}
\toprule
Type & \multicolumn{5}{c}{Input} & Output\\
\cmidrule(lr){2-6}\cmidrule(l){7-7}
Relation & \(R\) & \(U_v\), \(v\in K\)
  & \(R_{AB},R_{AC},R_{AD},R_{BC},R_{BD}\)
  & \(S_i\), \(1\le i\le3\) & \(V_i\), \(1\le i\le3\) & \(\Pi_O J\)\\
\midrule
Maximum tuples & \(n^4\) & \(n\) & \(n^3\) & \(n^5\) & \(n^{4/3}\) & \(n^3\)\\
\bottomrule
\end{tabular}
\end{table}

Write \(J\) for the full join. Table~\ref{tab:acyclic-cardinality-bounds}
gives the cardinality bounds, applied separately to each input relation.
The input bounds alone allow \(n^4\) output tuples, so the imposed
output bound \(n^3\) is an additional restriction.

The construction draws on the V\'amos matroid, a classical example from
matroid theory whose rank function is a polymatroid but not an entropy
function. Here it supplies a witness that Shannon-type constraints admit
but the Zhang--Yeung inequality excludes~\cite{ZhangYeung1998}.
\input{figures/vamos-hypergraph}

\begin{lemma}
\label{lem:acyclic-unavoidable-bags}
\leavevmode
\begin{enumerate}
\item[\textup{(1)}] Every free-connex decomposition contains \(F_i\cup O\)
in a bag for at least one \(i\).
\item[\textup{(2)}] For each \(i\), \(K\cup(O\setminus\{y_i\})\) and
\(F_i\cup O\) form a two-bag free-connex decomposition.
\end{enumerate}
\end{lemma}
\begin{proof}
\leavevmode
\begin{enumerate}
\item[\textup{(1)}] Follow the path from a bag containing \(K\) to one
containing \(O\), and let \(p\) be the first bag containing \(O\).
If \(p\) is the core bag, the claim is immediate. Otherwise, its
predecessor lacks some output \(y_i\). By running intersection,
deleting the edge between these two bags separates the core bag from
every bag containing \(y_i\), including a bag covering \(S_i\).
Since the core bag and this arm bag both contain \(F_i\), running
intersection gives \(F_i\subseteq p\). Thus \(p\) contains \(F_i\cup O\).
\item[\textup{(2)}] Connect the two stated bags by an edge. The first
covers all input relations on \(K\) and the arms \(S_j\) for \(j\ne i\).
The second covers \(S_i\) and all \(V_j\), and contains \(O\).
Running intersection is automatic for two adjacent bags.\qedhere
\end{enumerate}
\end{proof}

Let \(\mathcal E\) be the collection of sets of variables of the input
relations. For each \(e\in\mathcal E\), let \(\nu_e\) be the exponent in
the corresponding cardinality bound above.
Write \(X=K\cup O\) for the set \(\Attrs\) of all variables, and let \(\mathcal P_\nu\) be the polymatroids on \(X\) satisfying
\(h(e)\le\nu_e\) for every \(e\in\mathcal E\).

\begin{lemma}
\label{lem:acyclic-core-bag-bound}
For every \(h\in\mathcal P_\nu\) and \(i\in\{1,2,3\}\),
\[
 h(K\cup(O\setminus\{y_i\}))\le\frac{20}{3}.
\]
\end{lemma}
\begin{proof}
Subadditivity and the input bounds give
\[
 h(K\cup(O\setminus\{y_i\}))
 \le h(K)+\sum_{j\ne i}h(y_j)
 \le4+2\cdot\frac43=\frac{20}{3}.\qedhere
\]
\end{proof}

With \(\mathfrak T\) as in Section~\ref{sec:query-width}, write
\[
 W_\Gamma(Q)=\sup_{h\in\Gamma}w(h),
 \qquad
 w(h)\defeq\min_{\mathcal T\in\mathfrak T}\max_{B\in\mathcal T}h(B).
\]
For \(h\in\mathcal P_\nu\), put \(m(h)=\min_i h(F_i\cup O)\).
Lemma~\ref{lem:acyclic-unavoidable-bags}\textup{(1)} forces a bag of cost
at least \(m(h)\) in every decomposition.
For the upper bound, choose \(i\) minimizing \(h(F_i\cup O)\) and use
the two-bag decomposition in part~\textup{(2)}. Its bags cost at most
\(20/3\) and \(m(h)\), respectively, by
Lemma~\ref{lem:acyclic-core-bag-bound}. Hence
\begin{equation}
 m(h)\ \le\ w(h)\ \le\ \max\{20/3,m(h)\}.
 \label{eq:vamos-bags}
\end{equation}

\noindentparagraph*{Two linear programs.}
Let \(\Gamma_4\) consist of the polymatroids \(h\in\mathcal P_\nu\)
satisfying the output bound \(h(O)\le3\) and
\(\lambda_{\boldsymbol\sigma}(h)\le3\) for every nonempty finite sequence
\(\boldsymbol\sigma\) of body separations (Appendix~\ref{sec:words}).
The reduction below keeps only the core values:
\(p(S)=h(S)\) for \(S\subseteq K\).
It replaces the width optimization by maximizing
\(3+\min_i p(F_i)\), where \(3\) is the output bound.
Write \(\mathcal C=\{A\cup B,A\cup C,A\cup D,B\cup C,B\cup D\}\).
To maximize the minimum of the three arm values \(3+p(F_i)\), the linear
program maximizes a common lower bound \(t\) on all three. It chooses
\(t\in\mathbb R\) and a polymatroid \(p\) on \(K\) subject to
\[
\begin{aligned}
 p(K)&\le4 &&\text{(relation \(R\))},\\
 p(\{v\})&\le1 &&(v\in K),\\
 p(E)&\le3 &&(E\in\mathcal C),\\
 t&\le3+p(F_i) &&(1\le i\le3).
\end{aligned}
\]
For fixed \(p\), the last line bounds \(t\) by each of the three arm
values, so the largest allowed \(t\) is the smallest of those values.
Let \(\mathcal F\) be the set of all such pairs \((p,t)\).
For the ordered quadruple \((A,B,C,D)\), write the Zhang--Yeung
inequality as \(Z(p)\ge0\), where
\[
\begin{aligned}
 Z(p)={}&2I_p(A;B\mid C)+I_p(A;C\mid B)+I_p(B;C\mid A)\\
        &{}+I_p(A;B\mid D)+I_p(C;D)-I_p(A;B).
\end{aligned}
\]
Let \(\Gamma_{4+\mathrm{ZY}}\) consist of the polymatroids \(h\in\Gamma_4\)
whose core values \(p\) satisfy \(Z(p)\ge0\). The two linear programs have optimal values
(Lemma~\ref{lem:vamos-lp-values})
\begin{equation}
\begin{aligned}
 L_4&=\max_{(p,t)\in\mathcal F}t=7,\\
 L_{4+\mathrm{ZY}}&=\max_{\substack{(p,t)\in\mathcal F\\ Z(p)\ge0}}t
   =76/11 .
\end{aligned}
 \label{eq:vamos-lps}
\end{equation}
Neither program requires \(p\) to be an entropy function.

\begin{lemma}
\label{lem:vamos-lp-values}
\(L_4=7\) and \(L_{4+\mathrm{ZY}}=76/11\).
\end{lemma}
\begin{proof}
\emph{Value of \(L_4\).}
The cap on \(R\) gives \(t\le3+p(K)\le7\). For equality take the
V\'amos rank \(r(S)=\min\{4,|S|\}\), except that \(r(E)=3\) for
\(E\in\mathcal C\). To check that this is a matroid rank, take the
remaining four-sets as bases. Two excluded four-sets share at most two
elements, so at most one extension of any triple is excluded, which gives
basis exchange. Each \(F_i\) has rank \(4\), so \((r,7)\in\mathcal F\).
Here \(Z(r)=-1\): \(I_r(A;B)=1\) and all five positive terms of \(Z\)
vanish.

\stepskip
\noindent\emph{Upper bound for \(L_{4+\mathrm{ZY}}\).}
Expanding \(Z(p)\ge0\) and using the caps on \(\mathcal C\) gives
\[
\begin{aligned}
 &2p(A)+2p(B)+p(C)+p(C\cup D)
  +4p(A\cup B\cup C)+p(A\cup B\cup D)\\
 &\qquad\le 3p(A\cup B)+3p(A\cup C)+3p(B\cup C)+p(A\cup D)+p(B\cup D)\le33 .
\end{aligned}
\]
Enlarging \(A,B,C\) to \(F_2,F_3,F_1\), respectively, costs at most
two singleton units each. Also \(F_2\subseteq A\cup B\cup C\),
\(F_3\subseteq A\cup B\cup D\), and \(F_1=C\cup D\).
Substituting these bounds on the left gives
\(6p(F_2)+3p(F_3)+2p(F_1)\le33+2(2+2+1)=43\), so
\(t\le3+\min_i p(F_i)\le3+43/11=76/11\).

\stepskip
\noindent\emph{Attainment of \(L_{4+\mathrm{ZY}}\).}
Let \(p_j\) be the entropy function, in bits, of row \(j\) of the
following table. In each row, \(u,v,w,z\) are independent fair bits and
\(s=u+v\) modulo two; the pair in each column gives the two variables of
that column, so entropies are ranks over \(\mathbb F_2\).
\[
\begin{array}{c|cccc|c|c}
 j&A&B&C&D&(p_j(F_i))_{i=1}^3&Z(p_j)\\ \hline
 1 &(v,u)&(w,u)&(z,z)&(v+z,u)&(3,4,4)&1\\
 2 &(s,s)&(v,w)&(w,u)&(z,v)&(4,3,4)&5\\
 3 &(v,w)&(s,s)&(z,v)&(w,u)&(4,4,3)&2
\end{array}
\]
Each \(p_j\) has rank \(4\) on \(K\), \(3\) on each \(E\in\mathcal C\),
and \(1\) on each singleton. So the convex combination
\(p=(8r+p_1+p_2+p_3)/11\) is a polymatroid that meets the caps, with
\(Z(p)=(-8+1+5+2)/11=0\) and \(p(F_i)=(8\cdot4+11)/11=43/11\) for every
\(i\). Thus \((p,76/11)\) is feasible.
\end{proof}

\begin{theorem}
\label{thm:acyclic-shannon-barrier}
For the defined query \(Q\) with the input
and output cardinality bounds in Table~\ref{tab:acyclic-cardinality-bounds},
\[
 W_{\Gamma_4}(Q)=7,\qquad W_{\Gamma_{4+\mathrm{ZY}}}(Q)=76/11.
\]
\end{theorem}
\begin{proof}
Let \(\Gamma\) be either family and \(L\) the optimum of its linear
program. By Lemma~\ref{lem:vamos-lp-values}, \(L>20/3\) in both cases.
By definition, \(W_\Gamma(Q)=\sup_{h\in\Gamma}w(h)\).

Fix \(h\in\Gamma\). We will find a decomposition whose two bags both
have value at most \(L\). The core values of \(h\) satisfy the program's
core constraints, so at least one arm \(i\) has \(h(F_i)\le L-3\):
otherwise all three numbers \(3+h(F_i)\) would exceed \(L\), and even
the smallest of them would be a feasible value of \(t\) larger than \(L\).

Use this arm in the two-bag decomposition of
Lemma~\ref{lem:acyclic-unavoidable-bags}\textup{(2)}. The bag \(F_i\cup O\)
has value at most \(h(F_i)+h(O)\le (L-3)+3=L\). The other bag has value
at most \(20/3<L\) by Lemma~\ref{lem:acyclic-core-bag-bound}.
Thus \(w(h)\le L\) for every \(h\in\Gamma\), so \(W_\Gamma(Q)\le L\).

For the reverse bound, take an optimal core polymatroid \(p\).
Extend it to all variables by adding one for each output in the set:
\[
 h(S)=p(S\cap K)+|S\cap O|.
\]
Then \(m(h)=\min_i(p(F_i)+3)=L\), since \(p\) attains the optimal
minimum arm value.

It remains to check that this polymatroid belongs to \(\Gamma\).
The core is unchanged, each output has value \(1\le4/3\), and each arm
has value \(p(F_i)+1\le p(K)+1\le5\).
Finally, consider a separation \(U,V\) as defined in Section~\ref{sec:separator-ineq}. To keep \(h\)
unchanged in this recoupling step, we need
\(h(U)+h(V)=h(U\cup V)+h(U\cap V)\).
One side, say \(U\), contains \(K\) because it must be possible to place
the atom \(R\) on one side. The core terms on each side of the equality
are therefore \(p(K)+p(V\cap K)\). The output terms agree because both
sides count a shared output twice and every other output once.
Thus \(h\) can be kept unchanged through any sequence of separations,
giving \(\lambda_{\boldsymbol\sigma}(h)\le h(O)=3\).
For this \(h\in\Gamma\), the lower bound in~\eqref{eq:vamos-bags} gives
\(W_\Gamma(Q)\ge w(h)\ge m(h)=L\), proving equality.
\end{proof}

Every entropy function \(h\) of a distribution supported on an admissible
join satisfies Zhang--Yeung and the level~4 constraints
(Theorem~\ref{thm:word-validity}), with bounds
\(h(e)\le\nu_e\log n\) and
\(\lambda_{\boldsymbol\sigma}(h)\le3\log n\).
Scaling the LP bounds by \(\log n\) gives
\[
 w(h)\le\frac{76}{11}\log n.
\]
By~\eqref{eq:query-width} and Lemma~\ref{lem:packing}, every width rule
has a model of size at most \(n^{76/11}\) on every admissible instance.
Thus level~4 is strictly weaker
than level~5 for this query.

%% file: figures/vamos-hypergraph.tex
\begin{figure}[t]
\centering
\scalebox{.8}{%
\begin{tikzpicture}[
  xscale=1.49,yscale=1.10,
  unary/.style={rounded corners=5pt,draw=FigInk,fill=white,
    line width=.45pt,inner xsep=2.8pt,inner ysep=2.7pt,font=\small},
  arm/.style={draw=#1!80,fill=#1,fill opacity=.13,line width=.9pt},
  guard/.style={draw=#1,line width=.7pt,line join=round}
]
  \fill[FigGrayFill!35,rounded corners=16pt] (-3.81,-2.61) rectangle (3.81,2.61);

  \coordinate (D) at (-2.70,-1.56);
  \coordinate (tip) at (3.74,2.56);
  \pgfmathsetmacro{\rise}{atan(4.12/6.44)}
  \draw[arm=FigGreen]
    ($(D)+({\rise+90}:.78)$) -- ($(tip)+({\rise+90}:.78)$)
    arc ({\rise+90}:{\rise-90}:.78) -- ($(D)+({\rise-90}:.78)$)
    arc ({\rise-90}:{\rise-270}:.78) -- cycle;
  \foreach \turn/\ink in {0/FigBlue,180/FigGold} {
    \begin{scope}[rotate=\turn]
      \draw[arm=\ink] (-3.41,1.73)
        .. controls (-3.40,2.63) and (-1.53,3.56) .. (0,3.62)
        .. controls (1.16,3.65) and (1.73,2.08) .. (2.48,1.72)
        .. controls (2.90,1.52) and (2.98,.97) .. (2.92,.47)
        -- (2.79,-1.28) .. controls (2.76,-1.65) and (2.42,-1.70) .. (2.09,-1.55)
        .. controls (1.16,-1.09) and (-1.61,.62) .. (-2.77,.99)
        .. controls (-3.20,1.12) and (-3.42,1.29) .. (-3.41,1.73) -- cycle;
    \end{scope}
  }
  \draw[FigLine!80,line width=.65pt,rounded corners=16pt]
    (-3.81,-2.61) rectangle (3.81,2.61);

  \foreach \turn in {0,180} {
    \begin{scope}[rotate=\turn]
      \draw[guard=CutInk!64!FigLine,rounded corners=10pt]
        (-3.47,.84) rectangle (3.47,2.19);
      \draw[guard=FigGold!75!black,rounded corners=10pt]
        (-3.58,-2.36) rectangle (-1.97,2.36);
    \end{scope}
  }
  \coordinate (A) at (-2.68,1.54);
  \coordinate (B) at (2.68,-1.54);
  \pgfmathsetmacro{\fall}{-atan(1.54/2.68)}
  \draw[guard=HubInk]
    ($(A)+({\fall+90}:.76)$) -- ($(B)+({\fall+90}:.76)$)
    arc ({\fall+90}:{\fall-90}:.76) -- ($(A)+({\fall-90}:.76)$)
    arc ({\fall-90}:{\fall-270}:.76) -- cycle;

  \foreach \v/\x/\y in {a_1/-2.42/1.26,a_2/-2.94/1.82,b_1/2.42/-1.26,b_2/2.94/-1.82,
      c_1/2.38/1.30,c_2/3.02/1.83,d_1/-2.38/-1.30,d_2/-3.02/-1.83}
    \node[unary] at (\x,\y) {$\bullet\,\v$};
  \foreach \i/\x/\y/\ink in {1/3.97/2.92/FigGreen,2/0/3.16/FigBlue,3/0/-3.16/FigGold}
    \node[unary,draw=\ink,fill=\ink,text=white] at (\x,\y) {$y_{\i}$};
\end{tikzpicture}}
\caption{The acyclic query of Appendix~\ref{app:acyclic-tightness}.
The outer box is \(R\) on the core \(K\), whose eight variables sit in
the four corners as the pairs \(A,B,C,D\). Outlined bands are the pair
relations \(R_{AB},R_{AC},R_{AD},R_{BC},R_{BD}\) (there is no
\(R_{CD}\)). Shaded regions are the three arms \(S_i\), each ending at
its output \(y_i\) (filled), drawn in the colour of its arm.}
\label{fig:vamos-hypergraph}
\end{figure}

%% file: sections/appendix-circuits.tex
\section{Width and Semiring Circuits}
\label{app:circuits}

Fan, Koutris, and Zhao~\cite{FanKZ24} showed that a semiring circuit
for a conjunctive query contains a model of every disjunctive rule that chooses one
bag from each tree decomposition.
We state here the connection for the width of
Sec.~\ref{sec:query-width} (App.~\ref{app:circuits-width}), and list what our results imply for circuits (App.~\ref{app:circuits-consequences}).

\subsection{Semiring Circuits for a Query}
\label{app:circuits-model}

We use the circuit model of~\cite{FanKZ24}.
A \emph{circuit} over a commutative semiring
\((\mathbb S,\oplus,\otimes,\mathbf 0,\mathbf 1)\) is a directed acyclic
graph whose inputs are variables and the constants \(\mathbf 0,\mathbf 1\),
and whose other gates are \(\oplus\)- or \(\otimes\)-gates of fan-in two.
Its \emph{size} is its number of gates. A circuit \emph{computes} a
polynomial if the two agree as functions over \(\mathbb S\).
We consider the tropical semiring
\(\mathbb T=(\mathbb R\cup\{\infty\},\min,+,\infty,0)\) and the counting
semiring \(\mathbb C=(\mathbb N,+,\cdot,0,1)\).

Fix a query \(\varphi\) as in Sec.~\ref{sec:join-results} and an instance
\(\mathcal I\). There is one variable \(x^e_{\mathbf s}\) for each atom
\(e\in\Edges\) and each tuple \(\mathbf s\in R_e\).
Each output tuple \(\mathbf u\in J_{\OutputVars}\) has the polynomial
\[
  p_{\mathcal I}[\mathbf u]
    \defeq
  \bigoplus_{\mathbf t\in J:\ \mathbf t_{\OutputVars}=\mathbf u}\
  \bigotimes_{e\in\Edges}x^e_{\mathbf t_e}.
\]
Let \(\mathbb S_\varphi(\mathcal I)\) be the smallest size of a circuit
over \(\mathbb S\) with one output gate computing
\(p_{\mathcal I}[\mathbf u]\) for each \(\mathbf u\in J_{\OutputVars}\).
Circuits are built for one instance at a time, so a lower bound on
\(\mathbb S_\varphi(\mathcal I)\) holds even for algorithms that know
\(\mathcal I\) in advance but may only combine input values with
\(\oplus\) and \(\otimes\).

For a width rule \(\mathcal B\) (Sec.~\ref{sec:query-width}), let
\(m_{\mathcal B}(\mathcal I)\) be the smallest size of a model of
\(\mathcal B\) on \(\mathcal I\), and let
\[
  M(\mathcal I)\defeq\max_{\mathcal B\text{ a width rule}}m_{\mathcal B}(\mathcal I).
\]
There are finitely many width rules, and their number depends only on
\(\varphi\).

\subsection{Circuits and Width Rules}
\label{app:circuits-width}

The free-connex tree decompositions of \(\varphi\) are exactly the tree
decompositions of the hypergraph of the body with one extra hyperedge
\(\OutputVars\). Thus we can apply the results of~\cite{FanKZ24} for full
queries to the query \(\varphi_{\OutputVars}\) whose body is that of
\(\varphi\) together with an atom \(R_{\OutputVars}(x_{\OutputVars})\).
On the instance \(\mathcal I_{\OutputVars}\) that adds
\(R_{\OutputVars}\defeq J_{\OutputVars}\), the full join of
\(\varphi_{\OutputVars}\) is still \(J\), and its single polynomial is
\[
  p_{\mathcal I_{\OutputVars}}
    =
  \bigoplus_{\mathbf u\in J_{\OutputVars}}
    x^{\OutputVars}_{\mathbf u}\otimes p_{\mathcal I}[\mathbf u].
\]

\begin{proposition}[Circuits and models]
\label{prop:circuits-models}
\normalfont
For every instance \(\mathcal I\):
\begin{enumerate}
  \item[\((i)\)] \(\mathbb T_\varphi(\mathcal I)\ge M(\mathcal I)/3\) and
    \(\mathbb C_\varphi(\mathcal I)\ge M(\mathcal I)/3\);
  \item[\((ii)\)] \(\mathbb T_\varphi(\mathcal I)
    =O\bigl(\sum_{e\in\Edges}|R_e|+|J_{\OutputVars}|+M(\mathcal I)\bigr)\),
    where the constant depends only on \(\varphi\).
\end{enumerate}
\end{proposition}

\begin{proof}
We use the proofs of three results of~\cite{FanKZ24}. Each proof works
on one instance at a time.

\emph{Projections}~\cite[Thm.~6.1]{FanKZ24}. Multiplying each output gate
by \(x^{\OutputVars}_{\mathbf u}\) and adding the products turns a
circuit for the polynomials \(p_{\mathcal I}[\mathbf u]\) into one for
\(p_{\mathcal I_{\OutputVars}}\) with at most three times as many gates.
Conversely, the \(p_{\mathcal I}[\mathbf u]\) are the partial derivatives
of \(p_{\mathcal I_{\OutputVars}}\) with respect to the
\(x^{\OutputVars}_{\mathbf u}\). By the theorem of Baur and Strassen,
they cost at most four times as many gates as
\(p_{\mathcal I_{\OutputVars}}\). Thus, for \(\mathbb S\in\{\mathbb T,\mathbb C\}\),
if \(s\) is the smallest size of a circuit over \(\mathbb S\) for
\(p_{\mathcal I_{\OutputVars}}\), then
\(s/3\le\mathbb S_\varphi(\mathcal I)\le4s\).
It remains to compare \(s\) with \(M(\mathcal I)\).

\emph{Lower bound.} Let \(F\) be a circuit for
\(p_{\mathcal I_{\OutputVars}}\) over \(\mathbb C\). Over \(\mathbb T\),
we may take one, since \(p_{\mathcal I_{\OutputVars}}\) is multilinear and
homogeneous, so its smallest circuits over \(\mathbb T\) and \(\mathbb C\)
have the same size~\cite{Jukna15}.
The proof of the lower bound of~\cite{FanKZ24} takes the free-connex tree
decompositions given by the parse trees of \(F\), and a rule choosing a
bag \(\beta(\mathcal T)\) from each of them. It builds from the gates of
\(F\) a model of this rule with at most \(|F|\) tuples in total.
Given a width rule
\(\mathcal B=\{B_{\mathcal T}:\mathcal T\in\mathfrak T\}\), choose
\(\beta(\mathcal T)\defeq B_{\mathrm{red}(\mathcal T)}\), where
\(\mathrm{red}(\mathcal T)\in\mathfrak T\) is obtained by repeatedly
merging a bag into a neighbor that contains it. A bag contained in another
bag is contained in the neighbor on the path between them, so
\(\mathrm{red}(\mathcal T)\) uses only bags of \(\mathcal T\). Every head
of \(\beta\) is then a head of \(\mathcal B\), and adding empty relations
for the other heads gives a model of \(\mathcal B\). Hence
\(m_{\mathcal B}(\mathcal I)\le|F|\), which proves~\((i)\).

\emph{Upper bound.} The circuit construction of~\cite{FanKZ24} takes a
model of every rule that chooses one bag from each nonredundant tree
decomposition. For \(\varphi_{\OutputVars}\), these rules are exactly the
width rules of \(\varphi\). Over an idempotent semiring, the construction
gives a circuit for \(p_{\mathcal I_{\OutputVars}}\) with
\(O(\sum_e|R_e|+|J_{\OutputVars}|)\) gates plus a constant times the
largest model. The constant counts the rules and decompositions.
Taking models of size \(M(\mathcal I)\) proves~\((ii)\).
\end{proof}

Prop.~\ref{prop:circuits-models} cannot be read off the statement
of~\cite[Thm.~6.1]{FanKZ24}. That statement compares worst cases over the
instances that satisfy given degree constraints, and it constrains
\(R_{\OutputVars}\) only by its size.
Combining Prop.~\ref{prop:circuits-models} with Thm.~\ref{thm:realizable}, which
determines the worst case of \(m_{\mathcal B}\), yields the circuit
complexity of output-aware evaluation.
For \(\N\ge2\) and \(\OUT\ge1\), let \(\mathbb S_\varphi(\N,\OUT)\) be
the largest \(\mathbb S_\varphi(\mathcal I)\) over the instances with
\(|R_e|\le\N\) for every \(e\in\Edges\) and \(|J_{\OutputVars}|\le\OUT\).

\begin{theorem}[Circuit complexity and width]
\label{thm:circuits-width}
\normalfont
Let \(W_{\Gamma_{\mathcal M}}(\varphi)\) be the width~\eqref{eq:query-width}
with \(\Gamma=\Gamma_{\mathcal M}\) as in Thm.~\ref{thm:realizable}.
\((i)\) For \(\mathbb S\in\{\mathbb T,\mathbb C\}\)
and every fixed \(\theta\ge0\), with \(\OUT=\N^\theta\),
\[
  \log\mathbb S_\varphi(\N,\OUT)
    \ \ge\
  W_{\Gamma_{\mathcal M}}(\varphi)-o(\log\N)
  \qquad(\N\to\infty).
\]
\((ii)\) Over the tropical semiring,
\[
  \mathbb T_\varphi(\N,\OUT)
    =
  O\bigl(\N+\OUT+2^{W_{\Gamma_{\mathcal M}}(\varphi)}\bigr).
\]
\end{theorem}

\begin{proof}
\((i)\) Let \(\mathcal B\) be a width rule with
\(\omega(\mathcal B,\Gamma_{\mathcal M})=W_{\Gamma_{\mathcal M}}(\varphi)\).
Thm.~\ref{thm:realizable}\((ii)\) gives an instance with
\(m_{\mathcal B}(\mathcal I)\ge2^{W_{\Gamma_{\mathcal M}}(\varphi)-o(\log\N)}\).
There are finitely many width rules, so the \(o(\log\N)\) term holds
uniformly even though \(\mathcal B\) may depend on \(\N\).
Apply Prop.~\ref{prop:circuits-models}\((i)\).
\((ii)\) By Thm.~\ref{thm:realizable}\((i)\), every instance has
\(M(\mathcal I)\le2^{W_{\Gamma_{\mathcal M}}(\varphi)}\).
Apply Prop.~\ref{prop:circuits-models}\((ii)\).
\end{proof}

Thus, for tropical circuits, the
output-aware width is exactly the exponent of the worst-case circuit
size. For counting circuits, it is a lower bound.
With \(\OutputVars=\varnothing\), a single polynomial sums over all
witnesses, every tree decomposition is free-connex, and the theorem
recovers the characterization of~\cite{FanKZ24} by the entropic width
under cardinality constraints.

\subsection{Consequences of Our Results}
\label{app:circuits-consequences}

By Prop.~\ref{prop:circuits-models}, every
bound on model sizes of width rules in this paper is a bound on
circuits. Lower bounds hold over \(\mathbb T\) and \(\mathbb C\); upper
bounds hold over \(\mathbb T\).

\noindentparagraph*{Output inequalities give smaller circuits.}
If \(\Gamma\) contains the entropy function of every distribution
supported on \(J\), then Lemma~\ref{lem:packing} gives
\(M(\mathcal I)\le2^{W_\Gamma(\varphi)}\). Hence every level of
Fig.~\ref{fig:hierarchy} gives tropical circuits of size
\(O(\N+\OUT+2^{W_\Gamma(\varphi)})\).
On the three-path with \(\OUT^2\le\N\) (Ex.~\ref{ex:three-path}), the
worst-case circuit size is \(\Theta(\N\cdot\OUT^{1/2})\): the instance of
the example gives the lower bound, and the next paragraph, with
\(\ell=2\), the upper bound.

\noindentparagraph*{Acyclic queries with equal sizes.}
By Thm.~\ref{cor:equal-width}, every width rule of an acyclic query has a
model with \(O(\N\cdot\OUT^{1-1/\ell})\) tuples per head. Thus there are
tropical circuits of size \(O(\N\cdot\OUT^{1-1/\ell}+\OUT)\).
For a single component, Prop.~\ref{prop:circuits-models} applied to the
lower-bound instance in the proof of Thm.~\ref{cor:equal-width} gives a
matching lower bound for tropical and counting circuits.

\noindentparagraph*{Endpoint paths with arbitrary sizes.}
For the path \(P_k\) and every cardinality profile \((\nu,\mu)\)
(Thm.~\ref{thm:path-evaluation}), the worst-case circuit size is
\(n^{W(\nu,\mu)\pm o(1)}\) over \(\mathbb T\), up to the additive \(\N+\OUT\), and at least
\(n^{W(\nu,\mu)-o(1)}\) over \(\mathbb C\).

\noindentparagraph*{Non-Shannon inequalities.}
For the acyclic query of App.~\ref{app:acyclic-tightness}, the
Zhang--Yeung inequality gives tropical circuits of size
\(n^{76/11}\), up to the additive \(\N+\OUT\)
(Thm.~\ref{thm:acyclic-shannon-barrier} and Lemma~\ref{lem:packing}).
Level~4, the strongest level of Fig.~\ref{fig:hierarchy} defined by
Shannon inequalities, certifies only \(n^{7}\).
Thus proving upper bounds on circuit size for acyclic queries can require
non-Shannon inequalities. The exact exponent of this query remains open.

\noindentparagraph*{Scope.}
These bounds concern circuits over the two semirings above, and the
lower bounds do not apply to RAM algorithms that use other operations,
such as subtraction in fast matrix multiplication.
The circuits of Prop.~\ref{prop:circuits-models}\((ii)\) are built for each
instance from models whose existence Thm.~\ref{thm:realizable}
guarantees. The algorithm of Sec.~\ref{sec:algorithm} is a separate,
uniform construction, and its running time is compared with the width
in Sec.~\ref{sec:applications}.